\PassOptionsToPackage{prologue,usenames,dvipsnames,table}{xcolor}
\PassOptionsToPackage{bookmarks,unicode,colorlinks=true}{hyperref}

\documentclass[acmsmall,screen,nonacm]{acmart}
\setcopyright{none}

\usepackage{mathtools} 
\usepackage{stmaryrd}
\usepackage{nicefrac}

\DeclareFontFamily{U}{stmry}{}
\DeclareFontShape{U}{stmry}{m}{n}{%
  <-5.5>     stmary5
  <5.5-6.5>  stmary6
  <6.5-7.5>  stmary7
  <7.5-8.5>  stmary8
  <8.5-9.5>  stmary9
  <9.5->     stmary10
}{}
\SetSymbolFont{stmry}{bold}{U}{stmry}{m}{n}

\usepackage{amsthm}
\usepackage{thm-restate}
\usepackage{tablefootnote}

\makeatletter
\@ifundefined{newcounteralias}{}{%
  \renewcommand\thmt@autorefsetup{%
    \@xa\def\csname\thmt@envname autorefname\@xa\endcsname
      \@xa{\thmt@thmname}%
  }%
}
\makeatother

\usepackage{array,booktabs,multirow}
\usepackage{siunitx}
\usepackage{pifont}
\usepackage{tensor}

\usepackage[disable]{todonotes}
\usepackage{xspace}

\usepackage{scalerel} 

\usepackage{xcolor,graphicx}
\usepackage{float,caption,wrapstuff}

\usepackage{tikz}
\usetikzlibrary{arrows.meta,calc,backgrounds,patterns,decorations.pathmorphing}
\usetikzlibrary{matrix}

\usepackage{pgfplots}
\pgfplotsset{compat=1.18}

\usepackage{circledsteps}

\usepackage[ruled,vlined,linesnumbered]{algorithm2e}
\SetKw{syncontinue}{continue}

\usepackage{enumitem}

\usepackage[capitalise]{cleveref}
\crefname{figure}{Fig.}{Figs.}
\Crefname{figure}{Fig.}{Figs.}
\Crefname{appendix}{Appx.}{Appx.}

\crefdefaultlabelformat{#2\textup{#1}#3}
\DeclarePairedDelimiter\abs{\lvert}{\rvert}
\newcommand{\zvec}{\ensuremath{\vec{0}}}
\newcommand{\disc}{\ensuremath{\mathcal{D}}}
\newcommand{\npdisc}{\ensuremath{\mathcal{D}^n}}
\newcommand{\kpdisc}{\ensuremath{\mathcal{D}^k}}
\newcommand{\iu}{{\mathrm{i}\mkern1mu}}
\newcommand{\circled}[1]{\textcircled{\raisebox{-.87pt}{\texttt{#1}}}}

\providecommand{\N}{\mathbb{N}}
\providecommand{\R}{\mathbb{R}}
\providecommand{\X}{\mathbf{X}}

\providecommand{\GF}{\mathcal{G}}
\providecommand{\ReDiP}{\textsf{ReDiP}}
\providecommand{\clReDiP}{\textsf{clReDiP}}
\providecommand{\FTV}{\ell^1(\States)}
\providecommand{\tvnorm}[1]{\lVert #1\rVert_{\mathrm{TV}}}

\newcommand{\normshorter}[1]{\big\lVert#1\big\rVert_{\mathrm{TV}}}

\newcommand{\xmark}{\textcolor{Maroon}{\ding{55}}}%
\providecommand{\kw}[1]{\mathsf{#1}}
\providecommand{\pwhile}[2]{\kw{while}\,(#1)\,\{#2\}}

\providecommand{\pifthen}[2]{%
  \kw{if}\,(#1)\,\{#2\}}

\providecommand{\OM}{\operatorname{OM}}

\newcommand{\pmsymbol}{\sfsymbol{pm}}
\newcommand{\pmsem}[1]{%
  \pmsymbol\llbracket #1\rrbracket}
\newcommand{\pmapply}[2]{%
  \pmsem{#1}\left(#2\right)}

\newcommand{\pmhatsymbol}{\widehat{\pmsymbol}}
\newcommand{\pmhat}[1]{%
  \pmhatsymbol\llbracket #1\rrbracket}
\newcommand{\pmhatapply}[2]{%
  \pmhat{#1}\left(#2\right)}

\newcommand{\kozensymbol}{\mathcal{K}}
\newcommand{\kozensem}[1]{%
  \kozensymbol\llbracket #1\rrbracket}
\newcommand{\kozenapply}[2]{%
  \kozensem{#1}\left(#2\right)}

\newcommand{\toolname}{\textsc{Epsum}}

\newcommand{\examplename}{\textsc{SampleMatching}}

\definecolor{exDisc}{HTML}{527F98}
\definecolor{exPass}{HTML}{34776D}
\definecolor{exFail}{HTML}{AE6354}

\newcommand{\sfsymbol}[1]{\textsf{\upshape {#1}}}

\newcommand{\ttsymbol}[1]{\texttt{\upshape {#1}}}

\newcommand{\lfp}{\ensuremath{\textnormal{\sfsymbol{lfp}}~}}

\newcommand{\iverson}[1]{\left[ {#1} \right]}

\newcommand{\subst}[2]{\left[ {#1} \middle/ {#2}\right]}

\newcommand{\charfunaked}[1]{\Phi_{#1}}

\newcommand{\vars}{\mathtt{Vars}}
\newcommand{\pstate}{\ensuremath{\sigma}\xspace}
\newcommand{\States}{\mathit{\Sigma}}

\newcommand{\Nats}{\ensuremath{\mathbb{N}}\xspace}

\newcommand{\PosNats}{\ensuremath{\mathbb{N}_{>0}}\xspace}

\newcommand{\Rats}{\ensuremath{\mathbb{Q}}\xspace}
\newcommand{\Reals}{\mathbb{R}}
\newcommand{\PosReals}{\mathbb{R}_{\geq 0}}

\newcommand{\PosRealsInf}{\mathbb{R}_{\geq 0}^\infty}

\newcommand{\primed}[1]{\ensuremath{{#1}^{\prime}}}

\newcommand{\codify}[1]{\textup{\texttt{#1}}}
\newcommand{\pgcl}{\codify{pGCL}\xspace}

\newcommand{\SKIP}{\ttsymbol{skip}}

\newcommand{\DIVERGE}{\ensuremath{\textnormal{\texttt{diverge}}}}

\newcommand{\AssignSymbol}{\mathrel{\textnormal{$\mathtt{\coloneqq}$}}}
\newcommand{\ASSIGN}[2]{\ensuremath{#1 \AssignSymbol #2}}

\newcommand{\AVAILLOC}[1]{\PosNats}
\usepackage{actuarialangle}

\newcommand{\AppAssignSymbol}{\mathrel{\textnormal{\texttt{:}}\hspace{-.1em}{\approx}}}
\newcommand{\PASSIGN}[2]{\ensuremath{#1 \AppAssignSymbol\hspace{.1em} #2}}

\newcommand{\COMPOSE}[2]{\ensuremath{{#1}{\,\fatsemi}~ {#2}}}
\newcommand{\PCHOICE}[3]{\ensuremath{\left\{\, {#1} \,\right\}\mathrel{\left[\,#2\,\right]}\left\{\, {#3} \,\right\}}}

\newcommand{\IFSYMBOL}{\ensuremath{\textnormal{\texttt{if}}}}
\newcommand{\IF}[1]{\ensuremath{\IFSYMBOL\,\left(\, {#1} \,\right)\,\{}}
\newcommand{\ELSESYMBOL}{\ensuremath{\textnormal{\texttt{else}}}}

\newcommand{\ITE}[3]{\ensuremath{\IFSYMBOL\,\left(\, {#1} \,\right)\,\left\{\, {#2} \,\right\}\,\ELSESYMBOL\,\left\{\, {#3} \,\right\}}}

\newcommand{\WHILESYMBOL}{\ensuremath{\textnormal{\texttt{while}}}}
\newcommand{\WHILE}[1]{\ensuremath{\WHILESYMBOL \left(\, {#1} \,\right)\left\{\right.}}

\newcommand{\WHILEDO}[2]{\ensuremath{\WHILESYMBOL \left(\, {#1} \,\right)\left\{\, {#2} \,\right\}}}

\newcommand{\annocolor}[1]{\textcolor{blue!50!green}{#1}}
\newcommand{\progcommentcolor}[1]{\textcolor{gray!90}{#1}}
\newcommand{\annotate}[1]{{\annocolor{\!\!{\fatslash}\!\!{\fatslash}\ \ \,{#1}}}}
\newcommand{\progcomment}[1]{{\progcommentcolor{\texttt{\footnotesize{(*\;#1\;*)}}}}}

\newcommand{\bb}{\ensuremath{\varphi}\xspace}
\newcommand{\cc}{\ensuremath{C}} 

\newcommand{\probabilityof}[1]{\ensuremath{\textup{Pr}(#1)}\xspace}
\newcommand{\guard}{\bb} 

\newcommand{\mydot}{\text{{\Large\textbf{.}}~}}

\newcommand{\defeq}{{}\triangleq{}}
\newcommand{\ddefeq}{~{}\defeq{}~}
\newcommand{\eeq}{~{}={}~}
\newcommand{\mmmapsto}{~{}\mapsto{}~}

\newcommand{\mmid}{~{}\mid{}~}

\newcommand{\tto}{~{}\to{}~}
\newcommand{\nneq}{~{}\neq{}~}

\newcommand{\lleq}{~{}\leq{}~}

\newcommand{\wwedge}{~{}\wedge{}~}

\def\triangleforqed{\hbox{$\lhd$}}
\makeatletter
\DeclareRobustCommand{\qedT}{%
	\ifmmode
	\eqno \def\@badmath{$$}
	\let\eqno\relax \let\leqno\relax \let\veqno\relax
	\hbox{\triangleforqed}%
	\else
	\leavevmode\unskip\penalty9999 \hbox{}\nobreak\hfill
	\quad\hbox{\triangleforqed}%
	\fi
}
\makeatother

\theoremstyle{plain}
\newtheorem*{thm*}{Theorem}
\newtheorem*{exmp*}{Example}
\newtheorem*{counterexmp*}{Counterexample}

\newtheoremstyle{ourstyle}{}{}{\itshape}{}{\bfseries}{.}{ }{\thmname{#1}\thmnumber{ #2}\thmnote{ (#3)}}
\theoremstyle{ourstyle}

\newtheorem{theorem}{Theorem}
\newtheorem{definition}[theorem]{Definition}
\newtheorem{lemma}[theorem]{Lemma}
\newtheorem{proposition}[theorem]{Proposition}
\newtheorem{corollary}[theorem]{Corollary}

\newtheoremstyle{exmpstyle}{}{}{}{}{\bfseries}{.}{ }{\thmname{#1}\thmnumber{ #2}\thmnote{ (#3)}}
\theoremstyle{exmpstyle}

\newtheorem{example}[theorem]{Example}

\newtheoremstyle{rmkstyle}{}{}{}{}{\bfseries}{.}{ }{\thmname{#1}\thmnote{ (#3)}}
\theoremstyle{rmkstyle}

\newtheorem{remark}{Remark}

\AtBeginDocument{%
  }

\begin{document}

\title[Exact Inference Without Positivity]{Exact Inference Without Positivity: Certifying Signed Fixed Points for Probabilistic Loops}


\author{Mingqi Yang}
\orcid{0009-0004-5304-6763}
\affiliation{%
  \department{College of Computer Science and Technology}
  \institution{Zhejiang University}
  \city{Hangzhou}
  \country{China}}
\email{mingqiyang@zju.edu.cn}

\author{Bohan Ma}
\orcid{0009-0007-7036-997X}
\affiliation{%
  \department{College of Computer Science and Technology}
  \institution{Zhejiang University}
  \city{Hangzhou}
  \country{China}}
\email{bohanma@zju.edu.cn}

\author{Jianwei Yin}
\orcid{0000-0003-4703-7348}
\affiliation{%
  \department{College of Computer Science and Technology}
  \institution{Zhejiang University}
  \city{Hangzhou}
  \country{China}}
\email{zjuyjw@zju.edu.cn}

\author{Mingshuai Chen}
\correspondingauthor
\orcid{0000-0001-9663-7441}
\affiliation{%
  \department{College of Computer Science and Technology}
  \institution{Zhejiang University}
  \city{Hangzhou}
  \country{China}}
\email{m.chen@zju.edu.cn}

\renewcommand{\shortauthors}{M.~Yang, B.~Ma, J.~Yin, and M.~Chen}

\begin{abstract}

 We present a method for exact posterior inference for discrete probabilistic programs with unbounded loops. Existing occupation-invariant approaches must establish \emph{positivity}: all coefficients of a rational candidate's power-series expansion are nonnegative. Deciding this property subsumes the longstanding Positivity Problem for linear recurrence sequences, whose decidability remains open; implementations therefore resort to incomplete heuristics. We instead extend occupation-measure semantics to \emph{signed} power series of \emph{finite total variation}, i.e., with absolutely summable coefficients. We prove that a fixed point in this space exists precisely when the loop terminates with finite expected runtime, and that all such fixed points---nonnegative or not---agree on exit states, where they yield the \emph{exact} posterior measure. For rational candidates, finite total variation is certified by a decidable zero-freeness test on the reduced denominator over the closed unit polydisc. This yields a \emph{sound} and \emph{relatively complete} proof rule for exact posterior inference via rational candidates. Experiments on benchmarks from the literature show that our method certifies exact posteriors beyond the reach of the positivity-based baseline---including programs that admit no nonnegative rational fixed point.



\end{abstract}



\maketitle

\section{Introduction}
\label{sec:introduction}

Probabilistic programs combine ordinary control flow with random sampling
and probabilistic choice to describe randomized algorithms and models of
uncertainty \cite{gordon2014probabilistic,DBLP:journals/jcss/Kozen81,saheb1978probabilistic}.
By expressing stochastic models as executable code, they provide a
natural way to specify random quantities and their
dependencies.
This modeling approach supports applications ranging from statistical
inference \cite{gehr2016psi} and probabilistic machine learning \cite{van2018introduction} to autonomous
systems~\cite{shamsi2020probabilistic}.

A central task in reasoning about probabilistic programs is \emph{probabilistic inference}: determining the
probability law described by a program and answering quantitative
queries about its behavior.
Kozen's measure-transformer semantics \cite{DBLP:journals/jcss/Kozen81} gives this task a precise meaning:
a program maps an initial measure over input states to a posterior measure over terminal states.
An exact posterior retains dependencies between program variables and
provides a common basis for queries about event probabilities, expected
values, and tail behavior~\cite{chen2022does}.
Computing this measure exactly, however, is challenging in general,
especially in the presence of \emph{unbounded loops}.
The difficulty already arises for programs over nonnegative integer
variables, the setting of this paper: even a loop that terminates with
probability one can execute arbitrarily many iterations and produce
a distribution with infinite
support~\cite{chen2022does,klinkenberg2024exact}.
Finite unrolling therefore need not capture the full output measure.
Exact loop inference requires both a finite representation of such
distributions and a way to summarize unbounded execution.

\clearpage
\begin{wrapstuff}[
  r,
  type=figure,
  top=2,
  width=.46\linewidth,
  leftsep=0.6em,
  rightsep=0pt,
  abovesep=0pt,
  belowsep=3pt,
  voffset=4.43pt
]
\centering
\begingroup
\definecolor{gfInk}{HTML}{39434D}
\definecolor{gfAxis}{HTML}{7B858D}
\definecolor{gfGrid}{HTML}{E7EBEE}
\definecolor{gfBar}{HTML}{ABCBC5}
\definecolor{gfBarFocus}{HTML}{4F8D82}
\definecolor{gfLabel}{HTML}{165F56}
\definecolor{gfShade}{HTML}{EDF2F1}
\resizebox{\linewidth}{!}{%
\begin{tikzpicture}[
  x=.84cm,y=.84cm,
  font=\normalfont\small,
  text=gfInk,
  line cap=round,line join=round,
  every node/.style={inner sep=1.5pt},
  gf tick/.style={font=\normalfont\footnotesize},
  gf link/.style={line width=.55pt,-{Stealth[length=3.3pt,width=2.7pt]}},
  gf emphasis/.style={
    fill=gfShade,rounded corners=4pt,
    inner xsep=2.4pt,inner ysep=2pt
  }
]
  \foreach \p in {.125,.25,.375,.5}
    \draw[gfGrid,line width=.35pt] (0,{6*\p}) -- (6.90,{6*\p});

  \foreach \n/\denom in {
    0/2,1/4,2/8,3/16,4/32,5/64,6/128
  }{
    \pgfmathsetmacro{\cx}{.48+.9*\n}
    \pgfmathsetmacro{\h}{6/\denom}
    \ifnum\n=2
      \fill[gfBarFocus] ({\cx-.35},0) rectangle ({\cx+.35},\h);
      \node[text=gfLabel,anchor=south,fill=white] (gfEighth)
        at (\cx,{\h+.07}) {$\nicefrac{1}{\denom}$};
    \else
      \fill[gfBar] ({\cx-.35},0) rectangle ({\cx+.35},\h);
      \node[text=gfLabel,anchor=south,fill=white]
        at (\cx,{\h+.07}) {$\nicefrac{1}{\denom}$};
    \fi
  }

  \draw[gfAxis,line width=.5pt] (0,3.3) -- (0,0) -- (6.90,0);
  \foreach \yy/\lab in {0/0,1.5/\nicefrac{1}{4},3/\nicefrac{1}{2}}{
    \draw[gfAxis,line width=.45pt] (-.055,\yy) -- (0,\yy);
    \node[gf tick,anchor=east] at (-.12,\yy) {$\lab$};
  }
  \node[rotate=90] at (-.70,1.65) {$\Pr(\mathtt{x}=n)$};
  \foreach \n in {0,...,6}{
    \pgfmathsetmacro{\cx}{.48+.9*\n}
    \draw[gfAxis,line width=.4pt] (\cx,0) -- (\cx,-.055);
    \ifnum\n=2
      \node[gf tick,anchor=north] (gfTwo) at (\cx,-.105) {$\n$};
    \else
      \node[gf tick,anchor=north] at (\cx,-.105) {$\n$};
    \fi
  }
  \node[anchor=base] at (6.65,0 |- gfTwo.base) {$n$};
  \node at (6.65,.09) {$\cdots$};

  \matrix (gfSeries) [
    matrix of math nodes,
    anchor=west,inner sep=0pt,outer sep=0pt,
    xshift=-\nulldelimiterspace,
    nodes={anchor=base,inner sep=0pt,outer sep=0pt,
           font=\normalfont\normalsize},
    column sep=2.3pt,
    ampersand replacement=\&
  ] at (1.38,2.65) {
    \frac1{2-X} \& = \& \frac12 \& + \& \frac14X \& + \&
    |[gf emphasis,name=gfCoefficient,text=gfLabel]| \frac18 \&[-2pt]
    |[gf emphasis,name=gfPower]| X^2 \& + \& \cdots \\
  };

  \draw[gf link,draw=gfLabel!72!white]
    ([yshift=-2pt]gfCoefficient.south)
      to[bend right=14]
    ([xshift=1pt]gfEighth.east);

  \draw[gf link,draw=gfAxis]
    ([yshift=-2pt]gfPower.south)
      to[bend left=9]
    ([xshift=1.5pt,yshift=-.5pt]gfTwo.east);
\end{tikzpicture}%
}%
\endgroup
\setlength{\abovecaptionskip}{3pt}
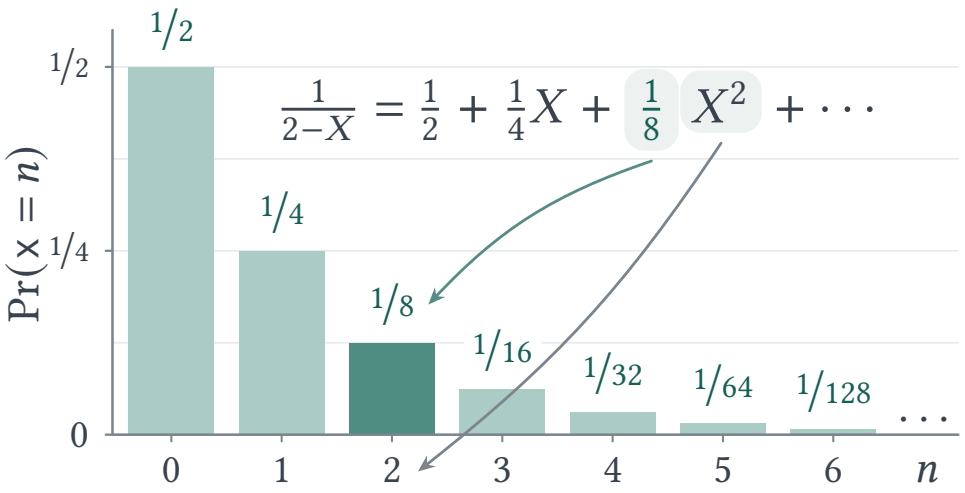
\caption{Generating-function representation.}
\label{fig:intro-pgf}
\end{wrapstuff}

\emph{Generating functions} (GFs)~\cite{klinkenberg2020generating,chen2022does,zaiser2023exact,klinkenberg2024exact}
provide such a representation: a discrete measure is encoded as a
formal power series whose monomials represent program states and whose
coefficients record the masses of those states.
Many measures with infinite support admit GFs in finite closed form.
For example, \cref{fig:intro-pgf} depicts a geometric distribution
encoded by $\nicefrac{1}{(2-X)}$: its Taylor expansion at~$0$ is
$\sum_{n\ge0}2^{-(n+1)}X^n$, so the coefficient of~$X^n$ is the
probability that $x=n$.
Such closed forms support symbolic computation: marginals and moments
can be extracted without enumerating the support.

\paragraph{Generating-function semantics}
\leavevmode\citet{klinkenberg2020generating} develop a GF-transformer semantics
for probabilistic $\WHILESYMBOL$-programs and use it for
invariant-based reasoning.
Building on this semantics, \citet{chen2022does} check whether a loop
agrees, on all initial distributions, with a \emph{loop-free
specification}, i.e., a straightline program that summarizes
arbitrarily many loop iterations.
\citet{klinkenberg2024exact} extend this approach to conditioning and
parameterized specifications.
However, such a specification must be supplied by the user, which
limits automation.
This requirement stems from the underlying fixed-point
characterization, which, as in Kozen's
semantics~\cite{DBLP:journals/jcss/Kozen81}, is \emph{higher-order}: the
semantics of a loop is the least fixed point of a functional that maps
GF transformers to GF transformers.
Hence, inference from a single initial measure requires constructing
an entire transformer, even though only its output on that measure is
of interest.

\par\wrapstuffclear

\paragraph{Occupation-measure semantics}
\citet{haase2026generating} address this by giving an equivalent
denotational semantics $\pmsem{\cdot}$ via \emph{occupation
measures}~\cite{Pitman_1977,DBLP:journals/siamcomp/SharirPH84}, which
reduces the fixed point from a transformer to \emph{a single measure
for the given input}.
For a loop $L=\WHILEDO{\guard}{\cc}$ with loop-free body $\cc$ and
initial measure $g$, they define the \emph{characteristic function}
\[
  \charfunaked{g,L}(I)
    \ddefeq g+\pmapply{\cc}{\iverson{\guard}\cdot I}~,
\]
which propagates the guard-satisfying part of measure $I$ through one loop
iteration and adds the initial measure~$g$.
Its least fixed point is the \emph{occupation measure}~$\OM_{g,L}$,
which assigns to each
state its expected number of visits at the loop head, so its total
mass is the expected number of guard evaluations.
Since the loop terminates upon reaching an \emph{exit state}, i.e., a
state violating~$\guard$, each exit state is visited at most once,
and its expected number of visits equals the probability of
terminating in it.
Restricting the occupation measure to exit states therefore yields the
posterior measure:
\[
  \pmapply{L}{g}
    \eeq \iverson{\neg\guard}\cdot
      \OM_{g,L}~.
\]

Their proof rule for exact posterior
inference~\cite[Theorem~6]{haase2026generating} relies on a
nonnegative \emph{occupation superinvariant}, i.e., a measure~$I$ with
$\charfunaked{g,L}(I)\leq I$.
If $I$ has finite total mass and its exit component
$\iverson{\neg\guard}\cdot I$ has the same mass as~$g$, then this exit
component is the exact posterior.
To automate the search, they look for an \emph{occupation invariant},
i.e., a fixed point of~$\charfunaked{g,L}$, for the class of rectangular discrete probabilistic programs (\ReDiP) \cite{chen2022does}.
They use rational templates $I_\theta=\nicefrac{N_\theta}{D_\theta}$
with unknown coefficients~$\theta$ and translate the fixed-point
identity $\charfunaked{g,L}(I_\theta)=I_\theta$ into polynomial
constraints on~$\theta$; each solution yields a candidate invariant.

\paragraph{The main challenge: checking nonnegativity}
Solving these algebraic constraints does not establish that a candidate
represents a nonnegative measure.
The proof rule additionally requires \emph{coefficientwise
nonnegativity}: every coefficient of the candidate's power-series
expansion must be nonnegative.
Already in one variable, this subsumes the classical Positivity
Problem for linear recurrence sequences (LRS), whose decidability
remains open in general and whose unresolved cases are tied to
difficult questions in Diophantine
approximation~\cite{ouaknine2014positivity}.
For LRS over multivariate integer polynomials, where positivity means
that every term has only nonnegative coefficients, the problem has
recently been shown to be undecidable~\cite{DELESCOVES2025255}.
\citet[Section~7.2]{haase2026generating} therefore use a \emph{structural
heuristic}.
After normalizing $N/D$ so that $D(\zvec)>0$, their test applies
the following sufficient condition:
\begin{quote}
  \centering\itshape
  If all coefficients of $N$ are nonnegative and all nonconstant
  coefficients of $D$ are nonpositive, then $N/D$ has a nonnegative
  power-series expansion.
  \par
\end{quote}
This condition is often too restrictive.
For example, the occupation measure of the random walk in
\cref{sec:overview} is nonnegative, yet its reduced numerator contains
a negative coefficient, so the heuristic fails to certify it.
Our experiments show that such failures are common
(\cref{sec:experimental-results}).

\paragraph{Our approach.}
Rather than seeking a stronger positivity heuristic, we show that exact
posterior inference does not necessarily require positivity checking.
Our key observation is that the measure transformers of
occupation-measure semantics remain well defined on \emph{signed} formal
power series whose coefficients are absolutely summable, since the
marginals of such series still converge.
We say that these series have \emph{finite total variation} and extend
the semantics to their space~$\FTV$.
For a loop $L=\WHILEDO{\guard}{\cc}$ with loop-free body $\cc$ and a given
nonnegative initial measure $g\in\FTV$, the extended characteristic
function $\widehat\Phi_{g,L}$ has a fixed point in $\FTV$ if and only
if $L$ is \emph{positively almost-surely terminating} (PAST) on~$g$,
i.e., its expected runtime on~$g$ is finite
(\cref{thm:ftv-existence}).
Moreover, all such fixed points agree on exit states, where they
yield the exact posterior (\cref{thm:ftv-uniqueness}).
A fixed point therefore need not coincide with the occupation measure,
or even be nonnegative, to determine the posterior.
For a rational candidate, membership in $\FTV$ follows from an
algebraic condition: its reduced denominator has no zeros on the
\emph{closed unit polydisc} (\cref{thm:rational-ftv}).
Unlike positivity, this condition is decidable for rational or
effectively represented real algebraic
coefficients~\cite{basu2006algorithms}.
Together with the fixed-point identity, it yields a sound proof rule
for exact posterior inference (\cref{thm:rational-proof-rule}).
The rule is also \emph{relatively complete}: the reduced form of every
nonnegative rational fixed point of $\widehat\Phi_{g,L}$ in $\FTV$ satisfies the premises
of the rule (\cref{thm:rational-relative-completeness}); in
particular, so does the occupation measure whenever $L$ is PAST on~$g$
and $\OM_{g,L}$ is rational.
Beyond such nonnegative fixed points, the rule also accepts signed
candidates and thus applies even to loops without any nonnegative
rational fixed point (\cref{ex:coded-matching}).

\paragraph{\bf Contributions}
The main contributions of this paper are as follows.
\begin{itemize}
  \item \emph{Signed fixed-point theory}
    (\cref{sec:signed-fixed-points}): An extension of
    occupation-measure semantics to~$\FTV$ and a characterization of
    the fixed points of $\widehat\Phi_{g,L}$ in this space, comprising
    existence, exit uniqueness, and, under universal almost-sure
    termination (UAST), uniqueness.
  \item \emph{Proof rule} (\cref{sec:rational-proof-rule}): A
    proof rule for rational candidates with proofs of its soundness
    and relative completeness, a decision procedure for zero-freeness on the
    closed unit polydisc, and efficient lightweight checks that often make this
    procedure unnecessary.
  \item \emph{Automation and evaluation}
    (\cref{sec:exact-posterior-inference,sec:implementation-evaluation}):
    An end-to-end inference procedure for \ReDiP\ loops that combines
    rational-template synthesis with our certification, implemented
    in a tool called \toolname{}.
    On 50 benchmarks, \toolname{} certifies 44 exact posteriors,
    including all 18 certified by a positivity-based baseline that
    uses the same synthesis engine.
\end{itemize}

\paragraph{Paper structure}
\Cref{sec:overview} illustrates our approach, and
\cref{sec:preliminaries} reviews the background.
\Cref{sec:signed-fixed-points} extends occupation-measure semantics
to~$\FTV$ and studies the fixed points of~$\widehat\Phi_{g,L}$.
\Cref{sec:rational-proof-rule} reduces finite total variation of
rational closed forms to zero-freeness on the closed unit polydisc and
derives the proof rule for rational candidates.
\Cref{sec:exact-posterior-inference} automates inference for \ReDiP\
loops via template-based synthesis, and
\cref{sec:implementation-evaluation} evaluates our implementation on
benchmarks from the literature.
\Cref{sec:related-work} discusses related work, and
\cref{sec:conclusion} concludes with limitations and future work.
The appendix contains omitted proofs and further details.
\input{figs/overview-ftv}

\section{Overview of Our Approach}
\label{sec:overview}

\cref{overview} illustrates the principle behind our approach.
Consider a $\kw{while}$-loop $L=\pwhile{\varphi}{C}$ and an input
distribution $g$.
\emph{Exact posterior inference} (top left) asks for the posterior
measure $\pmsem{L}(g)$ of $L$ on $g$.
Let $\widehat\Phi_{g,L}$ denote the characteristic
function of $L$ w.r.t.\ $g$, extended to
\emph{signed} power series.
The three panels on the lower left show how we certify a fixed point
of $\widehat\Phi_{g,L}$.
We start with a rational occupation-invariant candidate
$I=\nicefrac{N}{D}$ in reduced form (i.e., $N$ and $D$ are coprime
polynomials); we make no assumption about its
positivity.
Zero-freeness of $D$ on the closed unit polydisc certifies
$I\in\FTV$, the space of signed power series of finite
total variation, without any positivity check.
It then remains to verify the fixed-point identity
$\widehat\Phi_{g,L}(I)=I$.
Our key results concern the fixed points of $\widehat\Phi_{g,L}$
in $\FTV$ and comprise \emph{existence}, \emph{exit uniqueness},
and \emph{uniqueness},
illustrated by the three panels in the frame on the right.
\emph{Existence}:
$\widehat\Phi_{g,L}$ has a fixed point in $\FTV$
if and only if $L$ is PAST on $g$;
hence a valid certificate also establishes PAST.
\emph{Exit uniqueness}:
all fixed points in $\FTV$ agree on exit states, even
when their guard-state coefficients differ or are negative.
Thus the depicted fixed points $I$ and $J$ yield the same exact
posterior measure, i.e.,
$[\neg\varphi] \cdot I=[\neg\varphi] \cdot J=\pmsem{L}(g)$,
which answers the inference question;
the candidate need not coincide with the occupation measure
to determine the posterior exactly.
\emph{Uniqueness}:
if $L$ is additionally UAST,
all fixed points in $\FTV$ coincide with the occupation measure,
yielding $I=J=\mathrm{OM}_{g,L}$.

We illustrate our approach using a variant of the asymmetric random walk
in \cite{zaiser2025guaranteed}:\footnote{The program in \cite[Example~4.11]{zaiser2025guaranteed}
counts loop iterations; we count downward transitions below $x=2$.}
\begin{equation*}
\label{eq:overview-walk}
L \eeq
\pwhile{x>0}{\,
  \{x:=x-1\,\fatsemi\,\pifthen{x<2}{y:=y+1}\}
  \,\left[\nicefrac{2}{3}\right]\,
  \{x:=x+1\}
\,}~.
\end{equation*}
Starting from $(x,y)=(1,0)$, the walk steps down in $x$ with 
probability $\nicefrac{2}{3}$ and up with probability $\nicefrac{1}{3}$, 
until $x$ reaches zero. 
The variable $y$ counts downward transitions below $x=2$. 
We seek the exact distribution of $y$ upon termination.
With formal generating variables $X$ and $Y$ (for $x$ and $y$, respectively), the initial distribution is $g=1 \cdot X^1 Y^0 = X$, i.e., $(x,y)=(1,0)$ with probability 1.


\paragraph{Invariant candidates}
Consider the following reduced rational occupation-invariant candidates, which are obtained via template-based synthesis \`a la~\citet{haase2026generating} by \emph{syntactically} constructing and solving the unsigned fixed-point constraint\footnote{Satisfying this \emph{syntactic} constraint does \emph{not} imply that $I$ is a valid fixed point, as in \cite{haase2026generating}, $\Phi_{g,L}$ applies to \emph{nonnegative} measures and thus a posterior positivity check of $I$ is necessary.} $\Phi_{g,L}(I)=I$:
\begin{equation*}
\label{eq:overview-candidates}
  I_1 \eeq \frac{3X+2Y-2XY}{(1-X)(3-2Y)}\,,
  \qquad
  I_2 \eeq \frac{6X+4Y-2XY}{(2-X)(3-Y)}~.
\end{equation*}

Note that the exit components of $I_1$ and $I_2$ differ:
$\iverson{x=0}\cdot I_1=2Y/(3-2Y)
\ne2Y/(3-Y)=\iverson{x=0}\cdot I_2$; hence they cannot both induce the exact posterior measure.
To identify the exact posterior $\pmsem{L}(g)$, the proof rule
of~\citet[Theorem~6]{haase2026generating} requires, among other
conditions, that the candidate be \emph{nonnegative}.
However, their structural positivity heuristic fails on both
candidates, since each numerator contains a term with a negative
coefficient, namely $-2XY$. 

\paragraph{Certifying finite total variation.}
Rather than checking positivity, we certify membership in $\FTV$.
For a reduced rational form, it suffices to validate that the denominator
has no zeros on the closed unit polydisc, here
$\{(z,w)\in\mathbb C^2 \mid \abs{z}\le1,\ \abs{w}\le1\}$.
The denominator of $I_1$ vanishes at $(1,0)$, so this candidate
fails the test.
In contrast, the denominator of $I_2$ is zero-free on this domain,
since $\abs{2-z}\ge1$ and $\abs{3-w}\ge2$ for any $\abs{z}\le1$ and $\abs{w}\le1$;
hence $I_2\in\FTV$.

\paragraph{Fixed-point identity.}
Since $I_2\in\FTV$, the extended characteristic function
$\widehat\Phi_{g,L}$ is well defined at $I_2$.
Moreover, $I_2$ satisfies the syntactic fixed-point constraint by
construction, and hence $\widehat\Phi_{g,L}(I_2)=I_2$.
Note that this identity check is (i) \emph{necessary}, if the
candidate is not obtained by solving the fixed-point constraint, and
(ii) \emph{nontrivial}, particularly in the presence of constant
assignments in the loop body, where marginalization raises convergence
issues; see \cref{ex:applying-proof-rule} for details.

\paragraph{Inferring the posterior.}
By our existence result, the fixed point $I_2\in\FTV$ establishes
that $L$ is PAST on $g$.
Exit uniqueness then yields the \emph{exact posterior}
\begin{equation}
\label{eq:overview-posterior}
  \pmsem{L}(g) \eeq [x=0] \cdot I_2 \eeq \frac{2Y}{3-Y} \eeq \sum\nolimits_{n=1}^{\infty} \frac{2}{3^n} \cdot Y^n~,
\end{equation}%
i.e., upon termination, $\probabilityof{y = n} = \nicefrac{2}{3^n}$ for $n \geq 1$. Moreover, since $L$ is UAST---as can be established by, e.g.,
supermartingale-based techniques \cite{DBLP:conf/cav/ChakarovS13,chatterjeeFOPP20,DBLP:journals/pacmpl/McIverMKK18}---our uniqueness
result identifies $I_2$ as the \emph{exact occupation measure} $\OM_{g,L}$.

We will further demonstrate in \cref{sec:proof-rule} that \emph{our method
goes fundamentally beyond positivity-based inference with rational
candidates:}
There are loops for which \emph{no} nonnegative rational fixed point
exists---every rational fixed point has negative coefficients in its
power-series expansion.
Nevertheless, our polydisc test certifies such a rational fixed
point as belonging to $\FTV$, and exit uniqueness guarantees
that its restriction to exit states yields the exact posterior
measure.
\section{Preliminaries}
\label{sec:preliminaries}

This section introduces the probabilistic programming language $\pgcl$~\cite{mciver2005abstraction} and its denotational semantics captured by occupation measures~\cite{haase2026generating} operated on the domain of generating functions \cite{klinkenberg2020generating,chen2022does,klinkenberg2024exact}.

\subsection{Probabilistic Programs}
\label{sec:programs}

We fix a finite set $\vars=\{x_1,\ldots,x_k\}$ of program
variables.
A \emph{program state} maps each variable to a natural number.
We write
$\States\defeq\{\pstate\mid\pstate\colon\vars\to\Nats\}$
for the countable set of program states.
$\Nats$-valued programs are standard in generating
functions-based analyses~\cite{klinkenberg2020generating,chen2022does,klinkenberg2024exact}, since they allow states
to be encoded as exponents of monomials
(\cref{sec:generating-functions}).

We consider probabilistic programs described by McIver and Morgan's imperative
\emph{probabilistic guarded command language}
(\pgcl)~\cite{mciver2005abstraction}, without nondeterministic choice.

\paragraph{Syntax}
The syntax of a \pgcl\ program $\cc$ adheres to the grammar
\begin{align*}
	\cc \quad \Coloneqq \quad & \SKIP \mmid \DIVERGE \mmid \ASSIGN{x}{E} \mmid \PASSIGN{x}{\mu} \mmid \COMPOSE{\cc}{\cc} \mmid \!{\PCHOICE{\cc}{p}{\cc}} \!\mmid\\
	& {\ITE{\guard}{\cc}{\cc}} \!\mmid \WHILEDO{\guard}{\cc}
\end{align*}%
where $x\in\vars$ is a program variable,
$E\colon\States\to\Nats$ is an arithmetic expression,
$\mu$ maps each state $\pstate$ to a probability distribution
$\mu(\pstate)$ over $\Nats$,
$p\in[0,1]\cap\Rats$ is a constant probability, and
$\guard$ is a \emph{guard}, i.e., a Boolean predicate over $\vars$.
We write $\pstate\models\guard$ if state $\pstate$ satisfies $\guard$.

The constructs have their standard meaning.
The statement $\SKIP$ leaves the state unchanged, whereas
$\DIVERGE$ never terminates.
In state $\pstate$, the assignment $\ASSIGN{x}{E}$ sets $x$ to
$E(\pstate)$, and the random assignment $\PASSIGN{x}{\mu}$ sets $x$ to a
value sampled from $\mu(\pstate)$.
The sequential composition $\COMPOSE{\cc_1}{\cc_2}$ executes $\cc_2$
after $\cc_1$ terminates, and the probabilistic choice
$\PCHOICE{\cc_1}{p}{\cc_2}$ executes $\cc_1$ with probability $p$ and
$\cc_2$ with probability $1-p$.
The conditional $\ITE{\guard}{\cc_1}{\cc_2}$ executes $\cc_1$ if the
current state satisfies $\guard$ and $\cc_2$ otherwise, and the loop
$\WHILEDO{\guard}{\cc}$ repeatedly executes its body $\cc$ as long as
the current state satisfies $\guard$.
A program is \emph{loop-free} if it contains neither
$\WHILESYMBOL$ nor $\DIVERGE$.

\subsection{Generating Functions}
\label{sec:generating-functions}

\paragraph{Formal power series.}
We associate each program variable $x_i$ with an \emph{indeterminate} $X_i$
and write $\X=(X_1,\ldots,X_k)$.
A state $\pstate\in\States$ is encoded as the monomial
$\X^{\pstate} = X_1^{\pstate(x_1)}\cdots X_k^{\pstate(x_k)}$.
A \emph{formal power series} (FPS) is an expression
$F=\sum_{\pstate\in\States}[\pstate]_F \cdot \X^{\pstate}$, where
$[\pstate]_F$ is the coefficient of $\X^{\pstate}$ in $F$.
We write $\mathbf{0}$ for the zero FPS.
FPSs with real coefficients form the commutative ring $\Reals[[\X]]$
under coefficientwise addition and the Cauchy product:
\begin{align*}
  F + H \ddefeq \sum_{\pstate\in\States}([\pstate]_F + [\pstate]_H) \cdot \X^{\pstate}\,,\qquad
  F \cdot H \ddefeq \sum_{\pstate\in\States}\Big(\sum_{\tau+\rho=\pstate} [\tau]_F \cdot [\rho]_H\Big) \cdot\X^{\pstate}~.
\end{align*}%
Here, $\tau+\rho$ denotes the pointwise sum of states, i.e.,
$(\tau+\rho)(x)=\tau(x)+\rho(x)$ for every $x\in\vars$.
For a guard $\guard$, the \emph{restriction} of $F$ to the states
satisfying $\guard$ is
$\iverson{\guard} \cdot F = \sum_{\pstate\models\guard}[\pstate]_F\cdot\X^{\pstate}$.

An FPS $F$ is \emph{nonnegative} if $[\pstate]_F\ge0$ for every
$\pstate\in\States$; the nonnegative FPSs form the subsemiring
$\PosReals[[\X]]$ of $\Reals[[\X]]$.
We refer to nonnegative FPSs as \emph{generating functions} (GFs) and view
a GF $F$ as the measure on $\States$ that assigns mass $[\pstate]_F$ to
each state $\pstate$.
The \emph{total mass} of $F$ is
$\abs{F}=\sum_{\pstate\in\States}[\pstate]_F$, which may be infinite.
A GF $F$ with $\abs{F}\le1$ is a \emph{probability generating function}
(PGF) representing a subprobability distribution on $\States$; it
represents a (full) probability distribution if
$\abs{F}=1$.

\paragraph{Closed forms.}
A \emph{closed form} of an FPS $F$ is a finitely represented function
whose Taylor series developed at the zero vector~$\zvec$ coincides with $F$.
A \emph{rational closed form} of $F\in\Reals[[\X]]$ is a fraction
$\nicefrac{N}{D}$ of polynomials $N,D\in\Reals[\X]$ with
$D(\zvec)\ne 0$ such that $F=N \cdot D^{-1} \in \Reals[[\X]]$; the
condition $D(\zvec)\ne 0$ ensures that $D$ is invertible in
$\Reals[[\X]]$. A rational closed form is \emph{reduced} if $N$ and $D$ are coprime, i.e., $\gcd(N,D)=1$.
For example, $\nicefrac{1}{(2-X)}$ is a reduced rational closed form of
$\sum_{n\ge0}\nicefrac{1}{2^{n+1}} \cdot X^n$, the PGF of a geometric
distribution on $\Nats$.
Note that the identity $F=\nicefrac{N}{D}$ is \emph{formal}: it holds in $\Reals[[\X]]$
and does not presuppose that the series converges when $\X$ is
instantiated with numbers.
A rational closed form is \emph{nonnegative} if the FPS it represents is
nonnegative.
For more details on GFs and their closed forms,
see~\cite{klinkenberg2020generating,chen2022does,klinkenberg2024exact}.

\subsection{Occupation-Measure Semantics}
\label{sec:om-semantics}

\citet{haase2026generating} propose a denotational semantics of \pgcl\
based on \emph{occupation measures}, which capture the expected number of
visits to each program state when executed from a given initial
distribution.
We present this semantics directly on GFs, admitting infinite
coefficients to account for possibly infinite expected visit counts:
the semantic domain is $\GF=\PosRealsInf[[\X]]$, where
$\PosRealsInf=[0,\infty]$ with $0\cdot\infty=0$.
Under the coefficientwise order, i.e., $F\preceq H$ iff
$[\pstate]_F\le[\pstate]_H$ for every $\pstate\in\States$,
$\GF$ forms a complete lattice, i.e., every subset of $\GF$ has a least upper bound and a greatest lower bound.
\Cref{tab:pgcl-pm} defines, by structural induction on $\cc$, the
transformer $\pmsem{\cc}\colon\GF\to\GF$, which maps an input measure to
its \emph{posterior measure}.
For an input probability distribution, the posterior measure is a
subdistribution whose missing mass is the probability of nontermination.

\begin{table}[!t]
\caption{The occupation-measure semantics of
  \pgcl~\cite{haase2026generating} operated on generating functions.}
\label{tab:pgcl-pm}
\centering
\small
\setlength{\tabcolsep}{5pt}
\renewcommand{\arraystretch}{1.3}
\begin{tabular}{@{}l l@{}}
\toprule
$\cc$ & $\pmapply{\cc}{g}$\\
\midrule
$\SKIP$ & $g$\\
$\DIVERGE$ & $\mathbf{0}$\\
$\ASSIGN{x_i}{E}$ &
 $\displaystyle\sum\nolimits_{\pstate\in\States}
  [\pstate]_g\cdot
  X_1^{\pstate(x_1)}\cdots X_i^{E(\pstate)}
  \cdots X_k^{\pstate(x_k)}$\\
$\PASSIGN{x_i}{\mu}$ &
 $\displaystyle\sum\nolimits_{\pstate\in\States}\sum\nolimits_{n\in\Nats}
  [\pstate]_g\,\mu(\pstate)(n)\cdot
  X_1^{\pstate(x_1)}\cdots X_i^{n}
  \cdots X_k^{\pstate(x_k)}$\\
$\PCHOICE{\cc_1}{p}{\cc_2}$ &
 $p\cdot\pmapply{\cc_1}{g}
  +(1-p)\cdot\pmapply{\cc_2}{g}$\\
$\COMPOSE{\cc_1}{\cc_2}$ &
 $\pmapply{\cc_2}{\pmapply{\cc_1}{g}}$\\
$\ITE{\guard}{\cc_1}{\cc_2}$ &
 $\pmapply{\cc_1}{\iverson{\guard} \cdot g}
  +\pmapply{\cc_2}{\iverson{\neg\guard} \cdot g}$\\
$\WHILEDO{\guard}{\cc_0}$ &
 $\iverson{\neg\guard} \cdot
  \bigl({\lfp} \lambda {F}\mydot
    (g+\pmapply{\cc_0}{\iverson{\guard} \cdot F})\bigr)$\\
\bottomrule
\end{tabular}
\end{table}

\begin{definition}[Characteristic function~\textnormal{\cite{haase2026generating}}]
\label{def:characteristic}
The \emph{characteristic function} of a loop $L=\WHILEDO{\guard}{\cc}$
with respect to an initial measure $g\in\GF$ is
\[
  \charfunaked{g,L}~\colon~\,\GF\tto\GF\,,
  \qquad
  F\mmmapsto g+\pmapply{\cc}{\iverson{\guard} \cdot F}~.
\]
\end{definition}

A \emph{fixed point} of $\charfunaked{g,L}$ is an $I\in\GF$ with
$\charfunaked{g,L}(I)=I$; \citet{haase2026generating} also call it an
\emph{occupation invariant} of $L$ on $g$.
Since $\charfunaked{g,L}$ is monotone on the complete lattice $\GF$, by
the Knaster--Tarski
theorem~\cite{knaster1928theoreme,tarski1955lattice,LASSEZ1982112}, it admits a complete lattice of (possibly infinitely many) fixed points.
In particular, $\charfunaked{g,L}$ has a least fixed point, the
\emph{occupation measure} $\OM_{g,L}\defeq\lfp\charfunaked{g,L}$ of $L$
on $g$.
Its coefficient at $\pstate$ is the \emph{expected number of visits to
$\pstate$ at the loop head}.
Restricting it to the exit states, i.e., those violating $\guard$,
yields the posterior measure of the loop, in accordance with the loop
rule in \cref{tab:pgcl-pm}:
$\pmapply{L}{g}=\iverson{\neg\guard}\cdot\OM_{g,L}$.

\paragraph{Termination}
We use the following notions of termination: A loop $L$ is
\begin{itemize}
  \item \emph{almost-surely terminating} (AST) on initial measure $g \in \GF$
    if it terminates with probability~1 from every state in the support
    of~$g$, i.e., from every $\pstate$ with $[\pstate]_g>0$;
  \item \emph{universally AST} (UAST)
    if it is AST on \emph{all} initial measures $g\in\GF$;
  \item \emph{positively almost-surely terminating} (PAST) on $g \in \GF$
    if its expected runtime on $g$ is finite.
\end{itemize}
\noindent
If $\abs{g}<\infty$, then $L$ is AST on $g$ iff
$\abs{\pmapply{L}{g}}=\abs{g}$, i.e.,
no probability mass is lost to nontermination.
If, moreover, the body is loop-free, then $L$ is PAST on $g$ iff
$\abs{\OM_{g,L}}<\infty$, because the total occupation mass is the
expected number of loop-head visits and each execution of a loop-free
body takes a bounded number of steps.
Various techniques and tools have been developed for proving (positive)
almost-sure termination of (\emph{subclasses} of) probabilistic
programs~\cite{DBLP:conf/cav/ChakarovS13,chatterjeeFOPP20,DBLP:journals/pacmpl/McIverMKK18,DBLP:conf/fm/MoosbruggerBKK21,DBLP:conf/cav/NovozhilovYCLY25}.
Our goal is different: we infer exact posterior while
certifying PAST on $g$ as a by-product (\cref{thm:rational-proof-rule}).
\section{Signed Semantics and Fixed Points}
\label{sec:signed-fixed-points}

As illustrated in \cref{sec:overview}, establishing the nonnegativity
of an FPS---from its closed form---is a necessary yet difficult step when
inferring exact posteriors with the occupation-invariant approach of
\citet{haase2026generating}.
To bypass this step, we extend the $\pmsymbol$-semantics to \emph{signed} FPSs and study the resulting
transformer on $\FTV$---the space of FPSs with absolutely summable
coefficients.
We then establish existence and uniqueness results for fixed points
of the extended characteristic function in this space.
Throughout the remainder of the paper, let
$L=\WHILEDO{\guard}{\cc}$ be a \pgcl\ loop with a
loop-free\footnote{%
We impose this restriction for
simplicity as per \cite{haase2026generating}: allowing inner loops or $\DIVERGE$ in the body would
require accounting for possible nontermination of the body.
\Cref{sec:rational-proof-rule} discusses how sequential and nested
loops are handled.}
body $\cc$, and let $g$ be a nonnegative\footnote{As in \citet{haase2026generating}, initial measures are
\emph{nonnegative}; only the fixed-point candidates may have negative
coefficients.} initial measure in $\FTV$.

\subsection{The Extended Measure Transformer}
\label{sec:signed-measure-transformer}

The $\pmsymbol$-semantics in \cref{tab:pgcl-pm}---even its loop-free
fragment---need not be well defined on arbitrary signed FPSs.
For instance, applying the assignment $\ASSIGN{x}{n}$, for a constant
$n\in\Nats$, to the signed FPS $F=\sum_{k\ge0}(-1)^k \cdot X^k$ would
require evaluating the divergent sum $\sum_{k\ge0}(-1)^k$ to determine
the coefficient of $X^n$.
Moreover, even a convergent sum of this kind may converge only
conditionally, in which case its value depends on the order in which
states are enumerated.
We avoid both problems by working with FPSs of \emph{finite total
variation}, i.e., with absolutely summable coefficients.

\begin{definition}[Total variation]
\label{def:total-variation}
The \emph{total variation} of signed FPS $F\in\R[[\X]]$ is
$\tvnorm{F}\defeq\sum_{\sigma\in\States}\abs{[\sigma]_F}$.
We write
$\FTV\defeq\{F\in\R[[\X]]\mid\tvnorm{F}<\infty\}$
for the space of FPSs of finite total variation.
\end{definition}

The total variation $\tvnorm{\cdot}$ is the standard
$\ell^1$-norm on $\FTV$~\cite[Example~6.34]{axler2020measure}. In particular,
for all $F,H\in\FTV$ and $a\in\Reals$,
\begin{align*}
  \tvnorm{F}=0 \iff F={\mathbf 0}\,,
  \quad
  \tvnorm{a \cdot F} \eeq \abs{a} \cdot \tvnorm{F}\,,
  \quad
  \tvnorm{F+H}\lleq\tvnorm{F}+\tvnorm{H}~.
\end{align*}%
As for $\GF$, we equip $\FTV$ with the
coefficientwise order: $F\preceq H$ iff
$[\sigma]_F\le[\sigma]_H$ for every $\sigma\in\States$.
The \emph{Jordan decomposition}%
~\cite[Theorem~B]{halmos1950measure} of $F\in\FTV$ is
$F=F_+-F_-$, where the positive part $F_+$ and the negative part $F_-$
are defined coefficientwise by
$[\sigma]_{F_+}=\max\{[\sigma]_F,0\}$ and
$[\sigma]_{F_-}=\max\{-[\sigma]_F,0\}$.
Both parts are nonnegative, belong to $\FTV$, and satisfy
$\tvnorm{F}=\abs{F_+}+\abs{F_-}$.
We use this decomposition to extend the $\pmsymbol$-semantics.

\begin{definition}[Signed extension]
\label{def:signed-extension}
For a \pgcl\ program $P$, the \emph{extended measure transformer} of $P$ is
\begin{align*}
  \pmhat{P}~\colon~\,\FTV\tto\FTV\,, \qquad F \mmmapsto \pmapply{P}{F_+}-\pmapply{P}{F_-}~.
\end{align*}%
\end{definition}

The extended transformer is well defined in the sense that it
preserves finite total variation:
\begin{lemma}[Well-definedness]
\label{lem:signed-extension-well-defined}
For every \pgcl\ program $P$ and every $F\in\FTV$,
$\pmhatapply{P}{F}\in\FTV$.
\end{lemma}
\begin{proof}
Let $F\in\FTV$.
Since $\tvnorm{F}=\abs{F_+}+\abs{F_-}$, both parts have finite total
mass.
Feasibility of $\pmsymbol$~\citep[Theorem~1]{haase2026generating}
gives $\abs{\pmapply{P}{F_\pm}}\le\abs{F_\pm}<\infty$ for each
${\pm}\in\{+,-\}$.
Hence both outputs are nonnegative FPSs of finite total mass, i.e.,
in $\FTV$, and so is their difference.
\end{proof}

Note that $\FTV$ does not contain $\GF=\PosRealsInf[[\X]]$, since
elements of $\GF$ may have infinite total mass;
hence $\pmhat{P}$ is not an extension of $\pmsem{P}$ in the strict
sense.
Nevertheless, the two transformers agree on their common domain
$\FTV\cap\GF$, consisting of the nonnegative FPSs of finite total
mass.

\begin{lemma}[Conservativity]
\label{lem:signed-conservativity}
For every \pgcl\ program $P$ and every $F\in\FTV \cap \GF$,
$\pmhatapply{P}{F}=\pmapply{P}{F}$.
\end{lemma}
\begin{proof}
Let $F\in\FTV\cap\GF$.
Since $F$ is nonnegative, $F_+=F$ and $F_-=\mathbf{0}$.
Hence, by \cref{def:signed-extension},
$\pmhatapply{P}{F} = \pmapply{P}{F}-\pmapply{P}{\mathbf{0}}
= \pmapply{P}{F}$, where $\pmapply{P}{\mathbf{0}} = \mathbf{0}$
follows from \cref{tab:pgcl-pm} by structural induction on $P$.
\end{proof}

Although \cref{def:signed-extension} is stated via the Jordan
decomposition, all rules in \cref{tab:pgcl-pm} except the loop rule
retain their form on $\FTV$ (see \cref{app:syntactic-consistency} for
the proof):

\begin{restatable}[Syntactic consistency]{theorem}{restateSyntacticConsistency}
\label{thm:syntactic-consistency}
All the syntactic rules (but the $\WHILESYMBOL$-loop rule) in \cref{tab:pgcl-pm}---with $\pmsymbol$ replaced by $\pmhatsymbol$ and $g$ by $F$---coincide with \cref{def:signed-extension} over $\FTV$.
\end{restatable}%

In these rules, coefficient sums are interpreted as limits of finite
partial sums; on $\FTV$, absolute summability guarantees that these
limits exist and are independent of the summation order.
Consequently, for loop-free programs such as the body $\cc$,
$\pmhat{\cc}$ can be computed inductively by these rules, without
explicitly computing Jordan decompositions.

\paragraph{Relation to Kozen's semantics.}
The measure-transformer semantics of
\citet{DBLP:journals/jcss/Kozen81} interprets programs as linear operators on the space of signed measures with finite norm.
For our countable state space $\States$, this space is precisely $\FTV$
when measures are represented as FPSs, with the total variation norm
of measures corresponding to $\tvnorm{\cdot}$.
We write $\kozensem{P}$ for the operator that Kozen's semantics assigns
to $P$ on this space.
\citet[Theorem~2]{haase2026generating} establish the equivalence
of their $\pmsymbol$-semantics and Kozen's semantics
on 
\emph{nonnegative} measures.
We now show that our extended transformer $\pmhat{P}$ coincides
with $\kozensem{P}$ on all of $\FTV$.

\begin{theorem}[Semantic equivalence]
\label{thm:signed-semantic-equivalence}
For every \pgcl\ program $P$ and every $F\in\FTV$,
\[
  \pmhatapply{P}{F} \eeq \kozenapply{P}{F}~.
\]
\end{theorem}
\begin{proof}
Since $F_+$ and $F_-$ are nonnegative,
the
equivalence of \citet[Theorem~2]{haase2026generating} applies to both.
Together with \cref{def:signed-extension} and the linearity of
$\kozensem{P}$, this yields
\begin{align*}
  \pmhatapply{P}{F}
  &\eeq\pmapply{P}{F_+} - \pmapply{P}{F_-} \\
  &\eeq \kozenapply{P}{F_+}
    - \kozenapply{P}{F_-} \\
  &\eeq \kozenapply{P}{F_+ - F_-} \\
  & \eeq \kozenapply{P}{F}~. \qedhere
\end{align*}
\end{proof}

As a linear extension, $\pmhatsymbol$ inherits the algebraic, order, and norm
properties of $\pmsymbol$-semantics:
\begin{lemma}[Properties of the signed transformer]
\label{thm:signed-transformer-properties}
For every \pgcl\ program $P$, $\pmhat{P}$ is
\begin{enumerate}
  \item[(1)] \emph{monotone}, i.e., $\forall F,H\in\FTV\colon F\preceq H
    \implies
    \pmhatapply{P}{F}\preceq\pmhatapply{P}{H}$;

  \item[(2)] \emph{linear}, i.e., $\forall F,H\in\FTV.\,\forall a,b\in\Reals\colon \pmhatapply{P}{a \cdot F+b \cdot H}
    =a \cdot \pmhatapply{P}{F}+b \cdot \pmhatapply{P}{H}$;

  \item[(3)] \emph{feasible}, i.e., $\forall F\in\FTV\colon \tvnorm{\pmhatapply{P}{F}}
    \le\tvnorm{F}$.
\end{enumerate}
\end{lemma}
\begin{proof}
Monotonicity and linearity follow directly from
\cref{def:signed-extension} and the corresponding properties of
$\pmsymbol$~\citep[Theorem~1]{haase2026generating}. The triangle inequality and feasibility of
$\pmsymbol$ give
\begin{align*}
  \tvnorm{\pmhatapply{P}{F}}
  &\eeq \tvnorm{\pmapply{P}{F_+}-\pmapply{P}{F_-}} \\
  &\lleq\abs{\pmapply{P}{F_+}}+\abs{\pmapply{P}{F_-}} \\
  &\lleq\abs{F_+}+\abs{F_-}
   \eeq\tvnorm{F}~. \qedhere
\end{align*}
\end{proof}

Analogously, we extend the characteristic function of loop $L=\WHILEDO{\guard}{\cc}$
(cf.\ \cref{def:characteristic}) to signed FPSs of finite total
variation:
\begin{align*}
  \widehat\Phi_{g,L}~\colon~\,\FTV\tto\FTV\,, \qquad
  F \mmmapsto g+\pmhatapply{\cc}{\iverson{\guard} \cdot F}~,
\end{align*}%
where $\widehat T_L(F)\defeq\pmhatapply{\cc}{\iverson{\guard} \cdot F}$, termed the \emph{continuation operator}
of $L$, performs one guarded iteration of the loop body.
The map $\widehat\Phi_{g,L}$ is well defined: $g\in\FTV$, restriction
to $\guard$ does not increase total variation, and $\pmhat{\cc}$
preserves $\FTV$ by
\cref{lem:signed-extension-well-defined}.

A signed FPS $I\in\FTV$ is a \emph{fixed point} of
$\widehat\Phi_{g,L}$ if $\widehat\Phi_{g,L}(I)=I$.
By analogy with occupation invariants in the nonnegative domain $\GF$
(\cref{sec:om-semantics}), we also call such a signed fixed point an
\emph{invariant} of $L$ on $g$.
%
%
%
To analyze the fixed points of $\widehat\Phi_{g,L}$, we use the
following properties of $\widehat T_L$.

\begin{restatable}[Properties of the continuation operator]{lemma}{restateContinuationProperties}
\label{thm:continuation-properties}
The continuation operator $\widehat T_L$ is
\begin{enumerate}
  \item[(1)] \emph{monotone}, i.e., $\forall F,H\in\FTV\colon F\preceq H
    \implies
    \widehat T_L(F)\preceq\widehat T_L(H)$;

  \item[(2)] \emph{linear}, i.e., $\forall F,H\in\FTV.\,\forall a,b\in\Reals\colon \widehat T_L(a \cdot F+b \cdot H)
    =a \cdot \widehat T_L(F)+b \cdot \widehat T_L(H)$;

  \item[(3)] \emph{feasible}, i.e., $\forall F\in\FTV\colon \tvnorm{\widehat T_L(F)}
    \le\tvnorm{\iverson{\guard}\cdot F}$;

  \item[(4)] if $L$ is UAST, \emph{strongly stable}, i.e.,
    $\forall F\in\FTV\colon \lim_{n\to\infty}\tvnorm{\widehat T_L^{\,n}(F)}=0$.
\end{enumerate}
\end{restatable}
\begin{proof}[Proof (sketch)]
Since restriction to $\guard$ is linear and monotone, (1) and~(2)
follow from \cref{thm:signed-transformer-properties}(1) and~(2), and
(3) follows from \cref{thm:signed-transformer-properties}(3) applied to
$\iverson{\guard}\cdot F$.

For~(4), assume that $L$ is UAST and let
$q_n(\sigma)\defeq\tvnorm{\widehat T_L^{\,n}(\X^\sigma)}$.
By \cref{lem:signed-conservativity}, this is the probability
that an execution from $\sigma$ completes at least $n$ loop
iterations. Hence $0\le q_n(\sigma)\le1$ and
$\lim_{n\to\infty}q_n(\sigma)=0$ for every $\sigma\in\States$.
By~(2) and~(3), the iterations of $\widehat T_L$ are continuous in
total variation~\cite[Theorem~6.48]{axler2020measure}.
Continuity and linearity allow termwise application to the
absolutely convergent monomial expansion of any $F\in\FTV$,
and the triangle inequality yields
\[
  \normshorter{\widehat T_L^{\,n}(F)}
  \lleq\sum\nolimits_{\sigma\in\States}
    \abs{[\sigma]_F}\cdot q_n(\sigma).
\]
Each summand tends to zero as $n\to\infty$ and is dominated by
$\abs{[\sigma]_F}$, which is summable since $\tvnorm{F}<\infty$.
Hence the right-hand side tends to zero by dominated convergence.
%
\end{proof}

\subsection{Existence and Uniqueness of Fixed Points}
\label{sec:ftv-existence-uniqueness}
Signed fixed points of $\widehat\Phi_{g,L}$ allow us to infer exact
posterior measures without resorting to positivity checking.
To justify this use, we study their existence and uniqueness in $\FTV$.
We show that such a fixed point exists exactly when $L$ is PAST on $g$
(\cref{thm:ftv-existence}).
Moreover, all such fixed points agree on exit states, so the exact
posterior can be recovered from any of them; if $L$ is
additionally UAST, the fixed point is unique and thus coincides with the
occupation measure $\OM_{g,L}$
(\cref{thm:ftv-uniqueness}).

\begin{theorem}[Existence]
\label{thm:ftv-existence}
$\widehat\Phi_{g,L}$ has a fixed point in $\FTV$
if and only if $L$ is PAST on $g$.
\end{theorem}
\begin{proof}
Suppose first that $L$ is PAST on $g$.
Since the body of $L$ is loop-free, its occupation measure then has
finite total mass (\cref{sec:om-semantics}).
As $\OM_{g,L}$ is nonnegative, this gives
$\tvnorm{\OM_{g,L}}=\abs{\OM_{g,L}}<\infty$, i.e.,
$\OM_{g,L}\in\FTV$.
By \cref{lem:signed-conservativity}, the signed extension agrees with
the original semantics on the nonnegative FPS
$\iverson{\guard}\cdot\OM_{g,L}$; hence
$\widehat\Phi_{g,L}(\OM_{g,L})
=\Phi_{g,L}(\OM_{g,L})=\OM_{g,L}$.

Conversely, suppose that $I\in\FTV$ satisfies
$I=g+\widehat T_L(I)$.
Unfolding this identity $n\ge1$ times, using linearity of
$\widehat T_L$ (\cref{thm:continuation-properties}(2)), gives
\[
  M_n \ddefeq I-\widehat T_L^{\,n}(I)
  \eeq \sum\nolimits_{k=0}^{n-1}\widehat T_L^{\,k}(g)~,
\]
which is nonnegative since $g$ is nonnegative and $\widehat T_L$ is
monotone (\cref{thm:continuation-properties}(1)) with
$\widehat T_L(\mathbf{0})=\mathbf{0}$.
The triangle inequality and repeated application of
\cref{thm:continuation-properties}(3) yield
\[
  \abs{M_n} \eeq \tvnorm{M_n}
  \lleq\tvnorm{I}+\tvnorm{\widehat T_L^{\,n}(I)}
  \lleq\tvnorm{I}+\tvnorm{\iverson{\guard}\cdot I}~.
\]
By \cref{lem:signed-conservativity}, $M_n$ coincides with the $n$-th
Kleene iteration $\Phi_{g,L}^{\,n}(\mathbf{0})$ of the original
characteristic function, and these iterations increase coefficientwise
to $\OM_{g,L}$~\citep[proof of Theorem~3]{DBLP:journals/corr/abs-2601-13991}.
As the coefficients of $M_n$ are nonnegative and increase with $n$,
the total mass of their limit is the limit of their total masses by the
monotone convergence theorem~\citep[Theorem~3.11]{axler2020measure}.
Thus,
\[
  \abs{\OM_{g,L}}
  \eeq \lim_{n\to\infty}\abs{M_n}
  \lleq\tvnorm{I}+\tvnorm{\iverson{\guard}\cdot I}<\infty~,
\]
and $L$ is PAST on $g$ (\cref{sec:om-semantics}).
\end{proof}

\begin{remark}
\cref{thm:ftv-existence} can alternatively be derived from the
general $L^1$ solvability criterion of
\citet[Theorem~7]{lin1983ergodic}, applied to $\widehat T_L$, together
with the relation between occupation mass and expected
runtime~\cite{haase2026generating}.
We opt for the direct proof above, as it is self-contained.
\qedT
\end{remark}

For an FPS $F$, we call the restriction $\iverson{\neg\guard}\cdot F$
the \emph{exit component} of $F$: it retains only the coefficients of
$F$ at exit states, i.e., states violating~$\guard$.
The following theorem distinguishes uniqueness of the exit component
from uniqueness of the full fixed point.

\begin{theorem}[Fixed-point uniqueness]
\label{thm:ftv-uniqueness}
Let $I,J\in\FTV$ be fixed points of
$\widehat\Phi_{g,L}$. Then,
\begin{enumerate}
  \item[(1)] \emph{Exit uniqueness:}
  $\iverson{\neg\guard}\cdot I=\iverson{\neg\guard}\cdot J$;
  \item[(2)] \emph{Uniqueness:}
  if $L$ is UAST, then $I=J$.
\end{enumerate}
\end{theorem}
\begin{proof}
Let $H = I-J$.
Since $I = g + \widehat T_L(I)$ and $J = g + \widehat T_L(J)$, the
initial measure $g$ cancels, and linearity of $\widehat T_L$
(\cref{thm:continuation-properties}(2)) gives
$H=\widehat T_L(I)-\widehat T_L(J)=\widehat T_L(H)$.

For~(1), note that $H=\iverson{\guard}\cdot H+\iverson{\neg\guard}\cdot H$,
where the two summands have disjoint supports.
Together with $H=\widehat T_L(H)$ and feasibility
(\cref{thm:continuation-properties}(3)), this gives
\[
  \tvnorm{\iverson{\guard}\cdot H}+\tvnorm{\iverson{\neg\guard}\cdot H}
  \eeq\tvnorm{H}
  \eeq\tvnorm{\widehat T_L(H)}
  \lleq\tvnorm{\iverson{\guard}\cdot H}~.
\]
Since all norms are finite, subtracting
$\tvnorm{\iverson{\guard}\cdot H}$ yields
$\tvnorm{\iverson{\neg\guard}\cdot H}=0$, i.e.,
$\iverson{\neg\guard}\cdot I=\iverson{\neg\guard}\cdot J$.

For~(2), assume that $L$ is UAST.
Iterating $H=\widehat T_L(H)$ gives $H=\widehat T_L^{\,n}(H)$ for every
$n\ge1$, so strong stability (\cref{thm:continuation-properties}(4))
yields
$\tvnorm{H}=\lim_{n\to\infty}\tvnorm{\widehat T_L^{\,n}(H)}=0$,
i.e., $I=J$.
\end{proof}

Given any fixed point $I\in\FTV$ of $\widehat\Phi_{g,L}$,
the proof of \cref{thm:ftv-existence} (on the existence of fixed points)
shows that $\OM_{g,L}$ is also a fixed point of
$\widehat\Phi_{g,L}$ in $\FTV$.
Applying \cref{thm:ftv-uniqueness} to $I$ and $\OM_{g,L}$ yields
$\iverson{\neg\guard}\cdot I
=\iverson{\neg\guard}\cdot\OM_{g,L}=\pmapply{L}{g}$
and, if $L$ is UAST, $I=\OM_{g,L}$.
In particular, $I$ yields the exact posterior measure even if it has negative
coefficients.

\begin{example}[Uniqueness]
\label{ex:exit-uniqueness}

\begin{wrapstuff}[
  r,
  type=figure,
  width=.37\linewidth,
  top=0,
  leftsep=0.4em,
  rightsep=0pt,
  abovesep=0pt,
  belowsep=3pt,
  voffset=0pt
]
  \centering
  \noindent

\begingroup
\definecolor{euBlue}{HTML}{477E9C}
\definecolor{euOchre}{HTML}{BD873C}
\definecolor{euPurple}{HTML}{896C9B}
\definecolor{euExit}{HTML}{F0F5F6}

\pgfmathsetlengthmacro{\euXunit}{(\linewidth-27pt)/6}

\begin{tikzpicture}[
  x=\euXunit,
  y=25pt,
  font=\fontsize{7.4}{8.4}\selectfont,
  line cap=round,
  eu0/.style={
    draw=euBlue,
    fill=euBlue!60,
    line width=.35pt
  },
  eu1/.style={
    draw=euOchre,
    fill=euOchre!18,
    line width=.35pt
  },
  eu2/.style={
    draw=euPurple,
    fill=euPurple!30,
    line width=.35pt
  }
]

  \path[use as bounding box]
    ([xshift=-26pt]0,-1.12) rectangle (6,1.88);

  \fill[euExit]
    (0,-.57) rectangle (3,1.08);

  \foreach \y/\lab in {
    -.5/{-0.5},
       0/{0},
      .5/{0.5},
       1/{1}
  } {
    \draw[black!12,line width=.25pt]
      (0,\y)--(6,\y);
    \node[
      anchor=east,
      inner sep=0pt,
      text=black!75
    ] at ([xshift=-3pt]0,\y) {$\lab$};
  }

  \draw[black!45,line width=.35pt]
    (0,-.57)--(0,1.08);

  \draw[
    black!45,
    dash pattern=on 2pt off 2pt,
    line width=.35pt
  ] (3,-.57)--(3,1.08);

  \node[
    font=\sffamily\fontsize{7.1}{8}\selectfont,
    text=black!75
  ] at (1.5,1.29) {exit: $\neg\varphi$};

  \node[
    font=\sffamily\fontsize{7.1}{8}\selectfont,
    text=black!75
  ] at (4.5,1.29) {guard: $\varphi$};

  \foreach \s/\v in {
    0/.25,1/.5,2/.25,3/1
  } {
    \path[eu0]
      (\s+.19,0) rectangle (\s+.38,\v);
  }

  \foreach \s/\v in {
    0/.25,1/.5,2/.25,3/1,4/.75,5/.25
  } {
    \path[eu1]
      (\s+.405,0) rectangle (\s+.595,\v);
    \path[
      pattern=north east lines,
      pattern color=euOchre!80
    ]
      (\s+.405,0) rectangle (\s+.595,\v);
  }

  \foreach \s/\v in {
    0/.25,1/.5,2/.25,3/1,4/-.5,5/.75
  } {
    \path[eu2]
      (\s+.62,0) rectangle (\s+.81,\v);
  }

  \draw[black!75,line width=.45pt]
    (0,0)--(6,0);

  \foreach \s in {0,1,2,3,4,5} {
    \node[
      anchor=north,
      inner sep=0pt,
      text=black!80
    ] at (\s+.5,-.63) {$\s$};
  }

  \node[
    font=\sffamily\fontsize{7.2}{8.2}\selectfont
  ] at (3,-1.00) {state $x$};

  \node[
    rotate=90,
    font=\sffamily\fontsize{7.2}{8.2}\selectfont
  ] at ([xshift=-22pt]0,.25) {coefficient};

  \foreach \s/\sty/\lab in {
    .491/eu0/{I_{0,0}},
    2.347/eu1/{I_{\nicefrac{3}{4},\nicefrac{1}{4}}},
    4.491/eu2/{I_{\scaleto{-}{1.3pt}\nicefrac{1}{2},\nicefrac{3}{4}}}
  } {
    \path[\sty]
      (\s-.20,1.66) rectangle (\s+.13,1.78);
    \node[
      anchor=base west,
      inner sep=0pt
    ] at ([xshift=3pt]\s+.13,1.64) {$\lab$};
  }

  \path[
    pattern=north east lines,
    pattern color=euOchre!80
  ]
    (2.147,1.66) rectangle (2.477,1.78);
\end{tikzpicture}%
\endgroup%
\unskip\par

  \captionsetup{
    position=bottom,
    skip=2pt,
    hypcap=false
  }
  \caption{Exit uniqueness.}
  \label{fig:exit-uniqueness}

  \Description{Three signed fixed points have identical coefficients
  at exit states 0, 1 and 2. Their guard-state coefficients may differ,
  and the third fixed point has a negative coefficient at state 4.}
\end{wrapstuff}

\noindent
Consider the input $g=X^3$ and $L=\WHILEDO{x>2}{\IF{x=3}{\left.\PASSIGN{x}{\mathrm{Binomial}(2,\nicefrac{1}{2})}\right\}}}$.
Let $h=(1+2X+X^2)/4$.
For all $a,b\in\Reals$, $I_{a,b}=h+X^3+aX^4+bX^5$ is a fixed point
of $\widehat\Phi_{g,L}$ in $\FTV$: states~$4$ and~$5$ are unreachable
from $g$ and
thus their coefficients are
unconstrained.
\Cref{fig:exit-uniqueness} shows three such fixed points.
Their guard-state coefficients may differ or be negative,
but their exit components coincide, i.e.,
$\iverson{\neg\guard}\cdot I_{a,b}
=\iverson{x\le2}\cdot I_{a,b}=h$, which is
the exact posterior.
\par
Removing the test $x=3$ yields
$\primed{L}=\WHILEDO{x>2}{
  \PASSIGN{x}{\mathrm{Binomial}(2,\nicefrac{1}{2})}}$,
which terminates after at most one iteration from \emph{every} state.
Hence $\primed{L}$ is UAST and PAST on $g$, so
$h+X^3=\OM_{g,\primed{L}}$ is the unique fixed point of
$\widehat\Phi_{g,\primed{L}}$ in $\FTV$ (\cref{thm:ftv-uniqueness}).
\qedT
\end{example}
\wrapstuffclear

\section{Proof Rule for Exact Posterior Inference}
\label{sec:rational-proof-rule}

We now turn the fixed-point results of
\cref{sec:ftv-existence-uniqueness} into a sound and relatively complete
proof rule for rational invariant candidates.
The key step is to certify finite total variation: a reduced rational
closed form lies in $\FTV$ whenever its denominator is zero-free on the
closed unit polydisc.
Unlike positivity check, whose decidability is open in general, this condition is decidable.

\subsection{Finite Total Variation of Rational Closed Forms}
\label{sec:rational-summability}


We certify finite total variation of a rational closed form by checking
whether its denominator has zeros in a certain region.
To this end, we consider \emph{reduced} rational closed forms, i.e.,
fractions $\nicefrac{N}{D}$ with $D(\zvec)\ne0$ and $\gcd(N,D)=1$,
since cancelling common factors preserves the represented FPS but can
remove spurious denominator zeros.
For instance, $\nicefrac{(1-X)}{(1-X)}$ represents the constant FPS~$\mathbf{1}$, and its
denominator zero at $X=1$ disappears upon reduction.
The region in question is:

\begin{definition}[Closed unit polydisc]
\label{def:unit-polydisc}
The \emph{closed unit disc} is
$\disc \defeq \{z\in\mathbb C\mid \abs{z}\leq 1\}$; For $n \geq 1$, the 
\emph{$n$-dimensional closed unit polydisc} is its $n$-fold Cartesian product
$\npdisc$.
An $n$-dimensional polynomial $Q$
is \emph{zero-free} on
$\npdisc$ if $Q(\vec{z})\ne0$ for every
$\vec{z}=(z_1,\ldots,z_n)\in\npdisc$.
\end{definition}%
\noindent
Since our FPSs in $\Reals[[\X]]$ have one indeterminate per program variable, the
relevant region is the $k$-dimensional closed unit polydisc $\kpdisc$,
where $k$ is the number of program variables.

The following theorem connects the denominator condition to finite
total variation.

\begin{restatable}[Finite total variation]{theorem}{restateRationalFTV}
\label{thm:rational-ftv}
Given a reduced rational closed form $F=\nicefrac{N}{D}\in\Reals[[\X]]$,
\begin{enumerate}
  \item if $D$ is zero-free on $\kpdisc$, then $F\in\FTV$;
  \item if $F$ is nonnegative and $F\in\FTV$,
    then $D$ is zero-free on $\kpdisc$.
\end{enumerate}
\end{restatable}

Note that, in the univariate case ($k=1$), the converse of \cref{thm:rational-ftv}(1)
holds even \emph{without nonnegativity}; see \cref{prop:univariate-ftv} in
\cref{app:rational-ftv}.

The two implications in \cref{thm:rational-ftv} serve different purposes.
Implication~(1) underlies \emph{soundness} of our proof rule: it certifies
finite total variation without inspecting the signs of a candidate's
coefficients (\cref{thm:rational-proof-rule}).
Implication~(2) underlies \emph{relative completeness}: the reduced
denominator of every nonnegative rational FPS in $\FTV$ passes the
zero-freeness test (\cref{thm:rational-relative-completeness}).

In what follows, we illustrate the theorem with an example, show how to
decide zero-freeness, and then present the proof rule
(\cref{sec:proof-rule}).

\begin{example}[Zero-freeness test]
\label{ex:off-axis-zero-freeness}

\begin{wrapstuff}[
  r,
  type=figure,
  width=.33\linewidth,
  top=0,
  leftsep=.6em,
  hoffset=-.6em,
  rightsep=0pt,
  abovesep=0pt,
  belowsep=3pt,
  voffset=0pt
]
  \centering
  \noindent\begin{tikzpicture}[
  x=.270\linewidth,
  y=.270\linewidth,
  font=\scriptsize,
  every node/.style={
    inner sep=1pt,
    outer sep=0pt
  },
  axis/.style={
    draw=black!48,
    line width=.4pt,
    -{Stealth[length=3pt,width=2.4pt]}
  },
  root mark/.style={
    inner sep=0pt
  }
]
  \path[use as bounding box]
    (-1.58,-1.32) rectangle (1.66,1.46);

  \filldraw[
    fill=exDisc!10,
    draw=exDisc,
    line width=.65pt
  ]
    (0,0) circle[radius=1];

  \draw[axis] (-1.46,0) -- (1.45,0);
  \draw[axis] (0,-1.29) -- (0,1.35);

  \node[anchor=north east] at (1.47,-.13)
    {$\operatorname{Re}z$};
  \node[anchor=west] at (.10,1.30)
    {$\operatorname{Im}z$};
  \node[anchor=north east] at (-.05,-.06)
    {$0$};

  \node[text=exDisc!80!black] at (-.43,.36)
    {$|z|\le1$};

  \foreach \yy in {-1,1}{
    \filldraw[
      fill=exPass,
      draw=white,
      line width=.4pt
    ]
      (-1,\yy) circle[radius=2.4pt];
  }

  \foreach \sgn in {-1,1}{
    \node[root mark] at (.5,{\sgn*sqrt(3)/2}) {\xmark};
  }

  \node[text=exPass,anchor=south east]
    at (-1.06,1.06) {$F$};
  \node[text=exPass,anchor=north east]
    at (-1.06,-1.06) {$F$};

  \node[text=Maroon,anchor=south west]
    at (.58,.94) {$G$};
  \node[text=Maroon,anchor=north west]
    at (.58,-.94) {$G$};

\end{tikzpicture}\unskip\par

  \captionsetup{
    position=bottom,
    skip=2pt,
    hypcap=false
  }
  \caption{Denominator zeros.}
  \label{fig:off-axis-zero-freeness}

  \Description{
    The shaded region is the closed unit disc in the complex plane.
    Filled dots at minus one plus or minus i mark the zeros of
    the denominator of F, outside the disc.
    Crosses at one half plus or minus square root of three over two
    times i mark the zeros of the denominator of G, on the boundary.
  }
\end{wrapstuff}
\noindent
Let $F=1/(X^2+2X+2)$.
Its denominator vanishes only at $-1\pm \iu$,
both of modulus $\sqrt2>1$.
Thus \mbox{\cref{thm:rational-ftv}(1)} gives
$F\in\FTV$, even though $F$ is not nonnegative: its coefficient of $X$
is $-\nicefrac{1}{2}$.
In contrast, the denominator of $G=1/(X^2-X+1)$ has zeros
$(1\pm \iu\sqrt3)/2$ on the unit circle, so $G$ fails the zero-freeness
test.
Here, $G$ indeed lies outside $\FTV$: it represents the FPS
$\sum_{n\ge0}(-1)^n \cdot (X^{3n}+X^{3n+1})$, whose nonzero coefficients all
have absolute value one.
\mbox{\cref{fig:off-axis-zero-freeness}} shows these zeros on the closed unit disc $\disc$ (the shaded region), where dots mark the denominator zeros of $F$, and crosses those of $G$.
\qedT
\end{example}
\par\wrapstuffclear

\paragraph{Deciding zero-freeness.}
Let $D\in\Reals[\X]$ be the denominator of a reduced rational closed
form, and assume that its coefficients lie in a computable ordered field
with decidable sign, such as $\Rats$ or the real algebraic numbers.\footnote{This holds in our setting, as candidates are synthesized from programs
with rational probabilities.}
Write a potential zero as $\vec{z}=\vec{u}+\iu\vec{v}$ with
$\vec{u}=(u_1,\ldots,u_k)$ and
$\vec{v}=(v_1,\ldots,v_k)$.
Separating real and imaginary parts gives
$D(\vec{u}+\iu\vec{v})
=D_{\mathrm{re}}(\vec{u},\vec{v})
+\iu D_{\mathrm{im}}(\vec{u},\vec{v})$
for polynomials $D_{\mathrm{re}},D_{\mathrm{im}}\in\Reals[\vec{u},\vec{v}]$.
Hence $D$ has a zero in $\kpdisc$ exactly when the existential sentence
\begin{equation*}
\label{eq:polydisc-query}
  \exists\,\vec{u},\vec{v}\in\Reals^k\colon\quad
  D_{\mathrm{re}}\left(\vec{u},\vec{v}\right) = 0
  \wwedge
  D_{\mathrm{im}}\left(\vec{u},\vec{v}\right) = 0
  \wwedge
  \bigwedge\nolimits_{j=1}^{k}\left(u_j^2+v_j^2\le1\right)~,
\end{equation*}
holds; that is, $D$ is zero-free on $\kpdisc$ if and only if this sentence
is false.
This is a sentence of the \emph{existential theory of the reals},
which is decidable~\cite{basu2006algorithms}; complete SMT procedures
such as NLSAT~\cite{jovanovic2012solving} decide it.
Indeterminates that do not occur in $D$ can be dropped from the query.
In practice, this often shrinks the query considerably, as denominators
typically involve fewer indeterminates than program variables.

\paragraph{Lightweight zero-freeness check.}
Although the existential theory of the reals is decidable in time
singly exponential in the number of variables~\cite{basu2006algorithms},
complete solvers such as NLSAT rely on projection operators from
cylindrical algebraic decomposition~\cite{DBLP:conf/automata/Collins75},
whose worst-case complexity is doubly exponential~\cite{davenport1988real}.
For zero-freeness on the closed unit polydisc, however, algebraic
reductions and specialized criteria can simplify the queries or avoid
the solver call altogether:
\begin{itemize}
  \item \emph{Factorization.}
  If $D=D_1 \cdots D_m$, then $D$ is zero-free on $\kpdisc$ exactly
  when every factor $D_j$ is.
  A nontrivial factorization yields factors of lower total degree
  and may also reduce the number of indeterminates in each query.
  A similar factorwise strategy is used for real-root isolation
  by~\citet[Remark~2]{gan2015decidability}.

  \item \emph{Indeterminate substitutions.}
  If an indeterminate $X_i$ occurs in $D$ only with exponents divisible
  by an integer $r>1$, we write
  $D(\X)=Q(X_1,\ldots,X',\ldots,X_k)$ with $X' = X_i^r$ and check $Q$
  instead.
  This reduces the degree in $X_i$ by a factor of $r$ and preserves
  zero-freeness.

  \item \emph{Coefficient dominance.}
  Let $D(\X)=\sum_{\alpha}d_{\alpha} \cdot \X^{\alpha}$.
  If its constant coefficient dominates, i.e.,
  $\abs{d_{\zvec}}>\sum_{\alpha\ne\zvec}\abs{d_{\alpha}}$,
  then $D$ is zero-free on $\kpdisc$: every $\vec{z}\in\kpdisc$
  satisfies $\abs{\vec{z}^\alpha}\le1$, and hence
  $\abs{D(\vec{z})}
  \ge \abs{d_{\zvec}}
    - \sum_{\alpha\ne\zvec}\abs{d_{\alpha}}\cdot\abs{\vec{z}^\alpha}
  \ge \abs{d_{\zvec}}
    - \sum_{\alpha\ne\zvec}\abs{d_{\alpha}}
  > 0$.

  \item \emph{Schur--Cohn test.}
  For univariate $D$ of degree $n$ with $D(0)\ne0$,
  zero-freeness on $\disc$ is equivalent to all zeros
  of the reciprocal polynomial $D^\sharp(Z)=Z^n \cdot D(\nicefrac{1}{Z})$ lying in
  the open unit disc.
  The Schur--Cohn test \cite{DBLP:journals/jsc/Picart98} decides this
  property via degree-reducing operations and exact comparisons
  on the coefficients, in $O(n^2)$ arithmetic operations.
\end{itemize}
Our checker combines these reductions and criteria with a
\emph{quick rejection} step, which evaluates $D$ in exact arithmetic
at a few boundary points of $\kpdisc$, such as $X=\pm 1$ in the
univariate case, and rejects the candidate if $D$ vanishes at any of
them.
Queries that remain unresolved are passed to an SMT solver.
In our experiments, the lightweight check settles \emph{all} zero-freeness
queries, mostly via coefficient dominance, so the solver
fallback is never invoked (see \cref{sec:implementation-evaluation}).

\subsection{The Proof Rule}
\label{sec:proof-rule}

Combining \cref{thm:rational-ftv} with our fixed-point results yields a proof rule that certifies
the exact posterior measure---and, under UAST, the occupation
measure---of a loop from a rational candidate:

\begin{theorem}[Proof rule for posterior and occupation measures]
\label{thm:rational-proof-rule}
Let $I=\nicefrac{N}{D}\in\Reals[[\X]]$ be a reduced rational closed form
such that
\begin{enumerate}
  \item $D$ is zero-free on $\kpdisc$, and
  \item $I=\widehat\Phi_{g,L}(I)$.\footnote{Condition~(1) must be established first: it ensures
$I\in\FTV$, which makes $\widehat\Phi_{g,L}(I)$ in Condition~(2) well
defined.}
\end{enumerate}
Then $L$ is PAST on $g$, and
$\iverson{\neg\guard}\cdot I=\pmapply{L}{g}$ is the exact posterior
measure of $L$ on $g$.
If, moreover, $L$ is UAST, then $I=\OM_{g,L}$, i.e., $I$ is the
occupation measure of $L$ on $g$.
\end{theorem}
\begin{proof}
By Condition~(1) and \cref{thm:rational-ftv}(1), $I\in\FTV$; by
Condition~(2), $I$ is a fixed point of $\widehat\Phi_{g,L}$ in
$\FTV$.
Hence \cref{thm:ftv-existence} implies that $L$ is PAST on $g$, and, as
shown in its proof, $\OM_{g,L}$ is then also a fixed point of
$\widehat\Phi_{g,L}$ in $\FTV$.
Applying \cref{thm:ftv-uniqueness}(1) to $I$ and $\OM_{g,L}$ yields
$\iverson{\neg\guard}\cdot I=\iverson{\neg\guard}\cdot\OM_{g,L}=\pmapply{L}{g}$.
If $L$ is UAST, \cref{thm:ftv-uniqueness}(2) further gives
$I=\OM_{g,L}$.
\end{proof}

\begin{example}[Applying the proof rule]
\label{ex:applying-proof-rule}
Consider a two-coupon instance of the coupon-collector model, adapted
from~\cite{jansen2016bounded}, with initial distribution
$g=X^0Y^0=1$:
\[
  L \eeq
  \WHILEDO{x=0\lor y=0}{
    \PCHOICE{\ASSIGN{x}{1}}{\nicefrac{1}{2}}{\ASSIGN{y}{y+1}}
  }~.
\]
The loop draws coupons \circled{A} and \circled{B} with equal
probability until both have appeared, where $x=1$ indicates that
\circled{A} has appeared and $y$ counts the draws of \circled{B}.
Consider the reduced rational candidate
\[
  I \eeq \frac{XY-XY^2+4X+4}{4-2Y}~.
\]
Condition~(1) of \cref{thm:rational-proof-rule} holds by coefficient
dominance, since the denominator is $D=4-2Y$ and $4>2$.
For Condition~(2), note that Condition~(1) gives $I\in\FTV$ (\cref{thm:rational-ftv}(1)), so
$\widehat\Phi_{g,L}(I)$ is well defined.
Restricting $I$ to the guard yields
\[
  H \ddefeq \iverson{x=0\lor y=0}\cdot I
  \eeq \frac{2X-XY+2}{2-Y} \tag{$\star$}~,
\]
and hence
\begin{align*}
  \widehat\Phi_{g,L}(I) &\eeq 1 + \pmhatapply{\PCHOICE{\ASSIGN{x}{1}}{\nicefrac{1}{2}}{\ASSIGN{y}{y+1}}}{H} \\
  &\eeq 1 + \nicefrac{1}{2} \cdot \pmhatapply{\ASSIGN{x}{1}}{H} + \nicefrac{1}{2} \cdot \pmhatapply{\ASSIGN{y}{y+1}}{H}\\
  &\eeq 1
    + \nicefrac{1}{2} \cdot \left(X \cdot H(1,Y)\right)
    + \nicefrac{1}{2} \cdot \left(Y \cdot H(X,Y)\right)
    \tag{$\star$}\\
  &\eeq 1
    + \frac{X(4-Y)}{2(2-Y)}
    + \frac{Y(2X-XY+2)}{2(2-Y)}\\
  &\eeq \frac{XY-XY^2+4X+4}{4-2Y}
  \eeq I~.
\end{align*}


Hence, our proof rule in \cref{thm:rational-proof-rule} asserts that $L$ is PAST on $g$, and its
exact posterior is
\[
  \pmapply{L}{g}
  \eeq \iverson{x\neq0\land y\neq0}\cdot I
  \eeq \frac{3XY-XY^2}{4-2Y}~, \tag{$\star$}
\]
obtained without checking the nonnegativity of $I$.
Moreover, the ranking supermartingale
$V(x,y)=2(\iverson{x=0}+\iverson{y=0})$ witnesses UAST of $L$
\cite{DBLP:conf/cav/ChakarovS13,chatterjeeFOPP20}.
Thus, our proof rule further identifies $I$ as the
occupation measure: $I=\OM_{g,L}$.

The rules in \cref{tab:pgcl-pm}, which carry over to $\pmhatsymbol$ by
\cref{thm:syntactic-consistency}, are formulated coefficientwise rather
than on rational closed forms.
The steps marked $(\star)$ therefore use the transformations
of \cref{sec:redip-fragment}, which operate
directly on rational closed forms without expanding the 
series.
\qedT
\end{example}

As an immediate consequence of \cref{thm:rational-ftv}(2), our proof rule is also \emph{relatively complete}:

\begin{theorem}[Relative completeness]
\label{thm:rational-relative-completeness}
If there exists a nonnegative rational fixed point $I\in\FTV$ of
$\widehat\Phi_{g,L}$, then the reduced rational closed form of $I$
satisfies both conditions of \cref{thm:rational-proof-rule}.
\end{theorem}


Consequently, every rational case handled by the positivity-based proof rule of
\citet{haase2026generating} is also handled by ours (see
\cref{app:rule-comparison} for details).
Moreover, our rule replaces the nonnegativity requirement with the
decidable zero-freeness test, which does not inspect the signs of a
candidate's coefficients, and thereby also accepts signed candidates
(\cref{ex:coded-matching}).

In particular, relative completeness covers the rational occupation
measures of PAST loops.

\begin{corollary}[Relative completeness w.r.t.\ $\OM_{g,L}$]
\label{thm:rational-relative-completeness-OM}
If $L$ is PAST on $g$ and $\OM_{g,L}$ admits a rational closed form,
then $\OM_{g,L}$ satisfies both conditions of \cref{thm:rational-proof-rule}.
\end{corollary}
\begin{proof}
The occupation measure is nonnegative and, since $L$ is PAST on $g$,
has finite total mass (\cref{sec:om-semantics}); hence
$\OM_{g,L}\in\FTV$.
By \cref{lem:signed-conservativity},
$\widehat\Phi_{g,L}(\OM_{g,L})=\charfunaked{g,L}(\OM_{g,L})=\OM_{g,L}$.
Thus $\OM_{g,L}$ is a nonnegative rational fixed point of
$\widehat\Phi_{g,L}$ in $\FTV$, and
\cref{thm:rational-relative-completeness} applies.
\end{proof}


\par\wrapstuffclear

\begin{wrapstuff}[
  r,
  type=figure,
  width=.30\linewidth,
  top=0,
  leftsep=.6em,
  hoffset=0pt,
  rightsep=0pt,
  abovesep=0pt,
  belowsep=3pt,
  voffset=-1pt
]
  \centering
  \noindent
  \makebox[\linewidth][c]{%
    \resizebox{.90\linewidth}{!}{
\begingroup%
\definecolor{fpsInk}{HTML}{303840}%
\definecolor{fpsFrame}{HTML}{B2BAC0}%
\definecolor{fpsNonnegative}{HTML}{F1F6F4}%
\definecolor{fpsDivider}{HTML}{98ADA5}%
\definecolor{fpsSummable}{HTML}{ECF2F6}%
\definecolor{fpsSummableEdge}{HTML}{7693A5}%
\definecolor{fpsCertified}{HTML}{E1D9ED}%
\definecolor{fpsCertifiedEdge}{HTML}{88749F}%
\definecolor{fpsCertifiedText}{HTML}{655377}%
\definecolor{fpsSummableText}{HTML}{4F7086}%
\definecolor{fpsWitness}{HTML}{8B4A62}%
\definecolor{fpsFixed}{HTML}{2D806B}%
\definecolor{fpsFixedText}{HTML}{1F6855}%
\def\fpsExtraHeight{10.70pt}%
\pgfmathsetmacro{\fpsExtraCm}{\fpsExtraHeight/1cm}%
\pgfmathsetmacro{\fpsPreviousExtraCm}{5.35pt/1cm}%
\pgfmathsetmacro{\fpsContentDy}{-0.5*\fpsPreviousExtraCm}%
\begin{tikzpicture}[
  x=1cm,y=1cm,
  font=\normalfont\fontsize{10.4}{12.2}\selectfont,
  text=fpsInk,
  line cap=round,line join=round,
  every node/.style={inner sep=1.1pt},
  frame/.style={
    draw=fpsFrame,line width=.48pt,rounded corners=3pt
  },
  summable/.style={
    draw=fpsSummableEdge,line width=.68pt
  },
  certified/.style={
    draw=fpsCertifiedEdge,line width=.74pt
  },
  partition/.style={
    draw=fpsDivider,line width=.44pt
  },
  fixed/.style={
    draw=fpsFixed,line width=.72pt,
    dash pattern=on 2.6pt off 1.8pt
  },
  region/.style={
    font=\normalfont\fontsize{11.0}{12.9}\selectfont
  },
  universe/.style={
    font=\normalfont\fontsize{11.0}{13.3}\selectfont,
    fill=white,inner xsep=3.5pt,inner ysep=1pt
  }
]

\path[use as bounding box]
  (-.015,{-0.015-\fpsExtraCm}) rectangle (8.015,4.67);

\def\fpsPartition{(5.35,-\fpsExtraCm)
  .. controls (4.81,{1.42-(1-1.42/4.50)*\fpsExtraCm})
         and (4.81,{3.08-(1-3.08/4.50)*\fpsExtraCm}) .. (5.35,4.50)}
\def\fpsNonnegativePart{\fpsPartition
  -- (8,4.50) -- (8,-\fpsExtraCm) -- cycle}

\begin{scope}
  \clip[rounded corners=3pt] (0,-\fpsExtraCm) rectangle (8,4.50);
  \fill[fpsNonnegative] \fpsNonnegativePart;
\end{scope}

\def\fpsL{(4,{1.79+\fpsContentDy}) ellipse[x radius=3.66,y radius=1.65]}
\def\fpsC{(4,{3.44+\fpsContentDy})
  arc[start angle=90,end angle=-90,x radius=3.66,y radius=1.65]
  arc[start angle=270,end angle=90,x radius=2.30,y radius=1.65]
  -- cycle}
\def\fpsF{(4.10,{1.45+\fpsContentDy}) ellipse[x radius=3.30,y radius=.72]}

\path[fill=fpsSummable] \fpsL;
\path[fill=fpsCertified] \fpsC;

\begin{scope}[overlay]
  \clip[rounded corners=3pt] (0,-\fpsExtraCm) rectangle (8,4.50);
  \clip \fpsNonnegativePart;
  \foreach \j in {0,...,58} {
    \draw[draw=fpsDivider!60!white,line width=.20pt]
      ({.22*\j+\fpsExtraCm},-\fpsExtraCm)
      -- ({.22*\j-4.50},4.50);
  }
\end{scope}

\draw[summable] \fpsL;
\draw[certified] \fpsC;

\draw[fixed] \fpsF;

\node[region,text=fpsSummableText]
  at (1.18,{2.21+\fpsContentDy}) {$\ell^1(\States)$};
\node[text=fpsCertifiedText,
     font=\normalfont\fontsize{10.4}{12.2}\selectfont]
  at (3.55,{2.62+\fpsContentDy}) {zero-freeness};
\node[region,text=fpsFixedText,anchor=center,
      font=\normalfont\fontsize{10.6}{12.5}\selectfont]
  at (3.37,{1.45+\fpsContentDy}) {fixed points of $\widehat\Phi_{g,L}$};

\fill[fpsWitness] (5.64,{1.48+\fpsContentDy}) circle[radius=2pt];
\node[
  text=fpsWitness,anchor=west,
  font=\normalfont\fontsize{10.4}{12.2}\selectfont,
  inner sep=.8pt
]
  at (5.86,{1.42+\fpsContentDy}) {$\OM_{g,L}$};

\draw[partition] \fpsPartition;
\draw[frame] (0,-\fpsExtraCm) rectangle (8,4.50);

\node at (2.58,3.84) {not nonnegative};
\node[fill=fpsNonnegative,inner xsep=2pt]
  at (6.56,3.84) {nonnegative};
\node[universe] at (4,4.50) {Signed Rational FPSs};

\end{tikzpicture}%
\endgroup%
}%
  }\unskip\par

  \captionsetup{
    position=bottom,
    skip=8pt,
    hypcap=false
  }
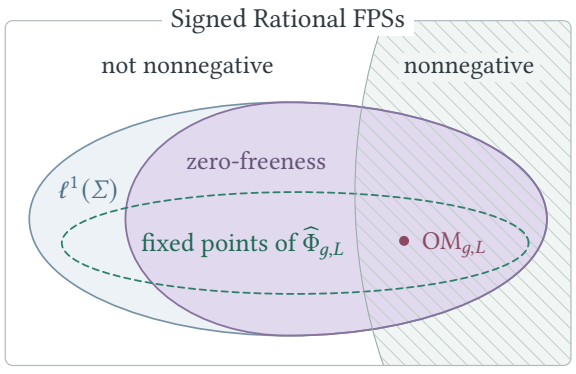
  \caption{Rational FPS classes.}
  \label{fig:polydisc-classes}

  \Description{
    Within signed rational formal power series, the class certified
    by the zero-freeness test is contained in the finite-total-variation
    class, covers its entire nonnegative part, and extends into
    the part with negative coefficients.
  }
\end{wrapstuff}
\Cref{fig:polydisc-classes} illustrates the resulting classification of
rational FPSs.
By \cref{thm:rational-ftv}, every rational series that passes the
zero-freeness test lies in $\FTV$, even if it has negative coefficients,
and every nonnegative rational series in $\FTV$ passes the test.
For a given loop $L$ and input measure $g$, the dashed ellipse
illustrates one possible configuration of the rational fixed points
of $\widehat\Phi_{g,L}$ in $\FTV$.
Its intersection with the zero-freeness region consists precisely of
the certificates for our proof rule
(\cref{thm:rational-proof-rule}).
In the univariate case ($k=1$), the series passing the test are
\emph{exactly} the rational series in $\FTV$
(\cref{prop:univariate-ftv} in \cref{app:rational-ftv}), even though
deciding nonnegativity remains open there~\cite{ouaknine2014positivity}.
In this case, every rational fixed point in $\FTV$, nonnegative or not,
is a certificate for our proof rule.
For $k>1$, by contrast, $\FTV$ also contains rational series that fail
the test:
for example, the series $(1-X)^8(1-Y)^8/(2-X-Y)$ from 2-D filter
theory~\citep[Lemma~2]{1084322} lies in $\FTV$, although its
denominator vanishes at $(1,1)$.
Finally, the marked point represents $\OM_{g,L}$ when $L$ is PAST
on $g$ and $\OM_{g,L}$ is rational.
This measure is a certificate
(\cref{thm:rational-relative-completeness-OM}), as is, more generally,
every nonnegative rational fixed point in $\FTV$
(\cref{thm:rational-relative-completeness}).

\par\wrapstuffclear

\begin{example}[Beyond nonnegative candidates]
\label{ex:coded-matching}


\begin{wrapstuff}[
  r,
  type=figure,
  width=\dimexpr .5\linewidth-1.25em\relax,
  top=0,
  voffset=-2pt,
  leftsep=0em,
  rightsep=0pt,
  abovesep=0pt,
  belowsep=2pt
]
  \centering
  \begingroup
  \normalfont\fontsize{9}{10.75}\selectfont
  \color{black}

  \newcommand{\cmi}{\hspace{1.2em}}
  \newcommand{\cmii}{\hspace{2.4em}}
  \renewcommand{\arraystretch}{1.02}
  \setlength{\arraycolsep}{0pt}

  $\begin{array}{@{}l@{}}

    \annotate{g = \frac{2X}{3-X}}\ \ \ \progcomment{$x\sim1+\operatorname{Geom}(\nicefrac{2}{3}), y = a = 0$}
    \\[4pt]

    \WHILE{y>0\lor a=0} \\

    \cmi \ASSIGN{a}{0}\,\fatsemi \\

    \cmi a\mathrel{+{=}}\operatorname{iid}(\operatorname{Unif}(\{0,3\}),x)\,\fatsemi \\

    \cmi a\mathrel{+{=}}\operatorname{iid}(\operatorname{Unif}(\{0,4\}),y)\,\fatsemi
    \\[1pt]

    \cmi \{ \\

    \cmii \IF{0<a<9}\,
      \COMPOSE{\ASSIGN{x}{x+1}}{\ASSIGN{y}{y+1}}\,\} \\

    \cmi \}\mathrel{\left[\,\nicefrac{1}{19}\,\right]}\{ \\

    \cmii \IF{a=7}\,
      \COMPOSE{\ASSIGN{x}{x-1}}{\ASSIGN{y}{y-1}}\,\} \\

    \cmi \}\,\fatsemi
    \\[1pt]

    \cmi \ASSIGN{a}{1} \\

    \}
  \end{array}$\par

  \endgroup

  \captionsetup{skip=1.5pt,hypcap=false}
  \caption{The \examplename{} program.}
  \label{fig:coded-matching}

  \Description{A probabilistic loop with x initially distributed as one
    plus a geometric random variable with parameter two thirds, and y
    and a initially zero. While y is positive or a is zero, the loop
    resets a to zero and adds iid sums from D3 and D4, with sample counts
    x and y. With probability one nineteenth, it increments x and y when
    a is strictly between zero and nine. Otherwise, it decrements x and y
    when a equals seven. It then assigns one to a.}
\end{wrapstuff}
\noindent
The program \examplename{} in \cref{fig:coded-matching}
exhibits a stronger separation between our proof rule and
positivity-based certification.
Here, $\operatorname{Geom}(p)$ stands for the geometric distribution
on $\Nats$ with success probability $p$,
$\operatorname{Unif}(s)$ the uniform distribution on a finite set $s$,
and $\operatorname{iid}(\mu,n)$ the sum of $n$ independent samples
from $\mu$.
Each iteration thus sets $a$ to the sum of $x$ samples from
$\operatorname{Unif}(\{0,3\})$ and $y$ samples from
$\operatorname{Unif}(\{0,4\})$.
With probability $\nicefrac{1}{19}$, the loop then increments both
counters if $0<a<9$ (one or two nonzero samples); otherwise, it
decrements both if $a=7$ (exactly one nonzero sample from each
distribution). Using $X,Y,A$ as the indeterminates for $x,y,a$, consider the reduced
rational candidate:
%
\par\wrapstuffclear
\vspace{\dimexpr\prevdepth-\baselineskip\relax}%
\begingroup
\abovedisplayshortskip=\abovedisplayskip
\belowdisplayshortskip=\belowdisplayskip
\begin{equation*}
\label{eq:coded-matching-certificate}
  I
  \eeq \frac{2X(3-X-Y)+2A(X-Y)(3-X)}{(3-X)(3-X-Y)}~.
\end{equation*}\endgroup%
This series is \emph{not} nonnegative:
$[(x \mapsto 0, y \mapsto 1, a \mapsto 1)]_I=-\nicefrac{2}{3}$.
Nevertheless, it satisfies both conditions of
\cref{thm:rational-proof-rule}.
For Condition~(1), both denominator factors $3-X$ and $3-X-Y$
satisfy coefficient dominance, so their product is zero-free on
$\disc^{3}$.
For Condition~(2), a direct calculation with the syntactic rules of the
signed semantics (\cref{thm:syntactic-consistency}) verifies
$I = \widehat\Phi_{g,L}(I)$~.
The proof rule therefore yields the exact posterior:
\begin{equation*}
\label{eq:coded-matching-posterior}
  \iverson{\neg\guard}\cdot I
  \eeq \frac{2AX}{3-X}~.
\end{equation*}
By contrast, the occupation measure $M$ of $L$ on $g$ is algebraic but
\emph{not} rational:
\begin{equation*}
\label{eq:coded-matching-occupation}
  M
  \eeq \frac{2X}{3-X}
   +\frac{4AX}{3+3\sqrt{1-4XY/9}-2X}~.
\end{equation*}
In fact, neither $\widehat\Phi_{g,L}$ nor $\Phi_{g,L}$ has a
nonnegative rational fixed point
(\cref{app:absence-nonnegative-fixed-points}), so no nonnegative
rational certificate exists.
Our rule nevertheless recovers the exact posterior from the
signed rational fixed point $I$ and, as a by-product, certifies PAST of
$L$ on $g$ without a ranking supermartingale.
\qedT
\end{example}

\paragraph{Sequential and nested loops.}
The fixed-point results of \cref{sec:ftv-existence-uniqueness}
and the proof rule above extend to sequential and nested loops via
composition and flattening, respectively.
Sequential loops are handled in execution order: the exact posterior
of each loop serves as the initial measure of the next, and any
intervening loop-free code is handled by its measure transformer.
A nested loop is first rewritten into a single loop with a loop-free
body by a semantics-preserving transformation~\cite{rabehaja2009refinement}.
We then apply these results to the flattened loop and recover the
original program's posterior by marginalizing out the auxiliary
variables introduced by flattening.
\section{Automating Exact Posterior Inference}
\label{sec:exact-posterior-inference}

In this section, we combine our proof rule with the template-based
synthesis approach of \citet{haase2026generating} to obtain an
end-to-end procedure for exact inference of \ReDiP\ programs---a fragment of \pgcl\ whose loop-free constructs preserve
rational closed forms under the $\pmhatsymbol$-semantics.

\subsection{The \ReDiP\ Fragment}
\label{sec:redip-fragment}

The syntax of \emph{rectangular discrete probabilistic
programs} (\ReDiP)~\cite{chen2022does} is 
%
\begin{align*}
  P \quad \Coloneqq \quad {}&
  \ASSIGN{x_i}{n}
  \mmid x_i\mathord{-}\mathord{-}
  \mmid x_i\mathrel{+{=}}\ttsymbol{iid}(\mu,x_j)
  \mmid \COMPOSE{P}{P}
  \mmid {}\\
  & \ITE{x_i<n}{P}{P}
  \mmid \WHILEDO{x_i<n}{P}
\end{align*}%
where $x_i,x_j\in\vars$, $n\in\Nats$, and $\mu$ is a probability
distribution on $\Nats$ whose PGF admits a rational closed form.
%
Assignments, conditionals, sequential composition, and loops have the
same meaning as in \pgcl\ (\cref{sec:programs}).
The decrement $x_i\mathord{-}\mathord{-}$ is shorthand for
$\ASSIGN{x_i}{\max\{x_i-1,0\}}$.
The statement $x_i\mathrel{+{=}}\ttsymbol{iid}(\mu,x_j)$ reads the
current value $m$ of $x_j$, draws $m$ independent samples from $\mu$,
and increments $x_i$ by their sum (leaving $x_i$ unchanged if $m=0$).
We write $\llbracket \mu\rrbracket$ for a reduced rational closed form of the
PGF of $\mu$ in a fresh indeterminate~$T$.

The term \emph{rectangular} refers to the restriction that guards
describe only \emph{axis-aligned hyper-rectangles} in $\Nats^k$.
Such guards have the fundamental property of preserving
rational closed forms (see \cref{thm:redip-closed-form}).
Boolean combinations of such guards, as well as linear assignments,
can be expressed as derived
constructs; see \citep[Appx.~A]{DBLP:journals/corr/abs-2205-01449}.

\begin{table}[t]
\caption{Loop-free \ReDiP\ syntax and $\pmhatsymbol$-semantics
  for $F\in\FTV$.}
\label{tab:redip-pmhat}
\centering
\small
\setlength{\tabcolsep}{5pt}
\renewcommand{\arraystretch}{1.3}
\begin{tabular}{@{}l l@{}}
\toprule
$P$ & $\pmhatapply{P}{F}$\\
\midrule
$\ASSIGN{x_i}{n}$ &
  $F\subst{X_i}{1} \cdot X_i^n$\\

$x_i\mathord{-}\mathord{-}$ &
  $(\iverson{x_i\ge1} \cdot F) \cdot X_i^{-1}
   + F\subst{X_i}{0}$\\

$x_i\mathrel{+{=}}\ttsymbol{iid}(\mu,x_j)$ &
  $F\subst{X_j}{X_j \cdot
    \llbracket \mu\rrbracket\subst{T}{X_i}}$\\

$\COMPOSE{P_1}{P_2}$ &
  $\pmhatapply{P_2}{\pmhatapply{P_1}{F}}$\\

$\ITE{x_i<n}{P_1}{P_2}$ &
  $\pmhatapply{P_1}{\iverson{x_i<n} \cdot F}
   + \pmhatapply{P_2}{\iverson{x_i\ge n} \cdot F}$\\
\midrule
\multicolumn{2}{@{}l@{}}{%
  where $\displaystyle
  \iverson{x_i<n} \cdot F
  = \sum_{r=0}^{n-1}\frac{X_i^r}{r!}
    \bigl(\partial_{X_i}^{\,r}F\bigr)\subst{X_i}{0}$,
  \quad
  $\iverson{x_i\ge n} \cdot F
  = F-\iverson{x_i<n} \cdot F$.}\\
\bottomrule
\end{tabular}
\end{table}

\Cref{tab:redip-pmhat} gives the $\pmhatsymbol$-semantics of loop-free
\ReDiP\ programs.\footnote{Loop-free programs suffice: the fixed-point
equation of a loop with a loop-free body involves only transformer
of that body.}
A constant assignment $\ASSIGN{x_i}{n}$ first substitutes $X_i=1$,
which sums the coefficients over all values of~$x_i$ and thus
marginalizes $x_i$ out, and then multiplies by~$X_i^n$, which places
the resulting weight at $x_i=n$.
An increment $\ASSIGN{x_i}{x_i+n}$, which is a linear assignment and
hence a derived construct, shifts every exponent of~$X_i$ by~$n$ and
thus maps $F$ to $X_i^n\cdot F$.
A guard restriction $\iverson{x_i<n}\cdot F$ retains exactly the terms
of~$F$ whose exponent of~$X_i$ is below~$n$.
For rational~$F$, it is computed by finite Taylor extraction,
\[
  \iverson{x_i<n}\cdot F
  \eeq \sum\nolimits_{r=0}^{n-1}\frac{X_i^r}{r!}
    \bigl(\partial_{X_i}^{\,r}F\bigr)\subst{X_i}{0},
\]
and $\iverson{x_i\ge n}\cdot F=F-\iverson{x_i<n}\cdot F$.
Restrictions to Boolean combinations of guards follow, e.g.,
$\iverson{\varphi\lor\psi}\cdot F
 =\iverson{\varphi}\cdot F
  +\iverson{\psi}\cdot\bigl(F-\iverson{\varphi}\cdot F\bigr)$.
The steps marked~$(\star)$ in \cref{ex:applying-proof-rule} use
exactly these transformations:
the first and the last restrict $I$ to the loop guard $x=0\lor y=0$
(i.e., $x<1\lor y<1$) and to its negation, respectively;
the second applies the constant assignment $\ASSIGN{x}{1}$, which
maps $H$ to $X\cdot H(1,Y)$, and the increment $\ASSIGN{y}{y+1}$,
which maps $H$ to $Y\cdot H$.
The correctness of these rules is deferred to
\cref{app:correctness-ReDiP-Transformations}.
\Citet[Theorem~1]{chen2022does} showed that, for nonnegative series,
these transformations operate directly on rational closed forms
without expanding an infinite series.
The following theorem extends this property to signed rational
closed forms in~$\FTV$.

\begin{restatable}[Closed-form preservation]{theorem}{restateReDiPClosedForm}
\label{thm:redip-closed-form}
Let $P$ be a loop-free \ReDiP\ program, and let
$F=\nicefrac{N}{D}\in\FTV$ be given in reduced rational closed form.
Then a rational closed form of $\pmhatapply{P}{F}\in\FTV$ can be
computed by applying the transformations in
\cref{tab:redip-pmhat}.\footnote{%
Common polynomial factors are cancelled as needed when applying
these transformations.}
\end{restatable}

The key to the extension from $\pmsymbol$ to $\pmhatsymbol$ is absolute summability: For a reduced rational closed form
$F=N/D\in\FTV$, it ensures that substituting $X_i=1$ is
well-defined, since the denominator does not become zero,
and correct, since the resulting coefficients are exactly
the sums over all values of $x_i$, yielding the corresponding
marginal.

\subsection{Template-Based Synthesis and Certification}
\label{sec:synthesis-certification}

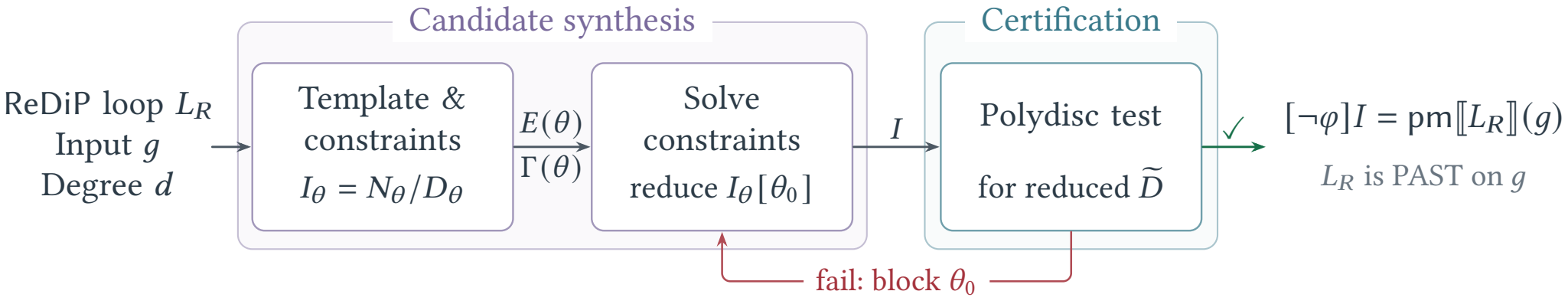
\begin{figure}[!t]
\centering
\begingroup
\definecolor{ovInk}{HTML}{2C3B47}
\definecolor{ovMuted}{HTML}{697580}
\definecolor{ovPurple}{HTML}{796A9C}
\definecolor{ovBlue}{HTML}{39798A}
\definecolor{ovPass}{RGB}{23,112,73}
\definecolor{ovFail}{RGB}{165,51,61}
\begin{tikzpicture}[
  x=.01\linewidth,
  y=.01\linewidth,
  line cap=round,
  line join=round,
  ov/base/.style={
    font=\normalfont\rmfamily\fontsize{8.4}{10.0}\selectfont,
    text=ovInk, align=center, inner sep=0pt, outer sep=0pt
  },
  ov/box/.style={
    ov/base, line width=.45pt, rounded corners=3pt,
    minimum width=.162\linewidth,
    minimum height=.104\linewidth,
    inner sep=0pt, outer sep=.3pt, fill=white
  },
  ov/title/.style={ov/base,text width=.148\linewidth},
  ov/detail/.style={
    ov/base, font=\normalfont\rmfamily\fontsize{8.0}{9.4}\selectfont,
    anchor=base
  },
  ov/small/.style={
    ov/base, font=\normalfont\rmfamily\fontsize{7.7}{9.0}\selectfont
  },
  ov/heading/.style={
    ov/base, font=\normalfont\rmfamily\fontsize{8.6}{10}\selectfont,
    fill=white, inner xsep=4pt, inner ysep=1pt,
    text height=6.1pt,text depth=1.8pt
  },
  ov/panel/.style={rounded corners=3.5pt,line width=.4pt},
  ov/arrow/.style={
    -{Stealth[length=3.6pt,width=2.6pt]},
    draw=ovInk!85, line width=.55pt
  },
  ov/retry/.style={
    ov/arrow, draw=ovFail!88, line width=.48pt,
    rounded corners=2pt
  },
  ov/base
]
  \path[use as bounding box] (0,-9.70) rectangle (100,9.0);

  \filldraw[ov/panel,fill=ovPurple!4,draw=ovPurple!43]
    (14.6,-6.35) rectangle (53.7,7.75);
  \filldraw[ov/panel,fill=ovBlue!3,draw=ovBlue!43]
    (57.3,-6.35) rectangle (75.5,7.75);
  \node[ov/heading,text=ovPurple] at (34.15,7.75)
    {Candidate synthesis};
  \node[ov/heading,text=ovBlue] at (66.4,7.75)
    {Certification};

  \node[ov/base,text width=.130\linewidth] (input) at (6.5,0)
    {\mbox{\ReDiP\ loop $L_R$}\\Input $g$\\Degree $d$};

  \node[ov/box,draw=ovPurple!70] (gen) at (23.6,0) {};
  \node[ov/box,draw=ovPurple!70] (solve) at (44.7,0) {};
  \node[ov/box,draw=ovBlue!72] (cert) at (66.4,0) {};

  \node[ov/title] at (23.6,1.8) {Template \&\\constraints};
  \node[ov/title] at (44.7,1.8) {Solve\\constraints};
  \node[ov/title] at (66.4,1.8) {Polydisc test};
  \node[ov/detail] at (23.6,-3.15) {$I_\theta=N_\theta/D_\theta$};
  \node[ov/detail] at (44.7,-3.15) {reduce $I_\theta[\theta_0]$};
  \node[ov/detail] at (66.4,-3.15) {for reduced $\widetilde D$};

  \node[ov/base,font=\normalfont\rmfamily\fontsize{8.6}{10.2}\selectfont]
    (results) at (88.3,0)
    {$[\neg\varphi]I=\pmsem{L_R}(g)$\\[4pt]
     {\normalfont\rmfamily\fontsize{7.7}{9.0}\selectfont
      \textcolor{ovMuted}{$L_R$ is PAST on $g$}}};

  \draw[ov/arrow] (input.east) -- (gen.west);
  \draw[ov/arrow] (gen.east) --
    node[ov/small,above=2pt] {$E(\theta)$}
    node[ov/small,below=2pt] {$\Gamma(\theta)$}
    (solve.west);
  \draw[ov/arrow] (solve.east) --
    node[ov/small,above=2pt] {$I$} (cert.west);
  \draw[ov/arrow,draw=ovPass] (cert.east) --
    node[ov/small,above=2pt,text=ovPass] {$\checkmark$}
    ([xshift=-4pt]results.west);

  \draw[ov/retry] (cert.south) -- (66.4,-8.35) --
    node[ov/small,text=ovFail,fill=white,inner xsep=3pt,inner ysep=1pt]
      {fail: block $\theta_0$}
    (44.7,-8.35) -- (solve.south);
\end{tikzpicture}%
\endgroup
\captionsetup{skip=6pt}
\caption{Overview of the exact inference procedure.}
\label{fig:workflow}
\Description{A ReDiP loop L subscript R, an input distribution, and a degree bound enter
candidate synthesis. A rational template and two constraint families, E and
Gamma, are constructed. Solving the constraints and reducing the instantiated
template produces a candidate I. Certification checks its reduced denominator
for zeros on the closed unit polydisc. If certification fails, the parameter
valuation theta zero is blocked and solving resumes within the same template.
A successful check certifies the exact posterior and PAST on the input.}
\end{figure}

Consider a \ReDiP\ loop
$L_{\mathrm R}=\WHILEDO{\guard}{\cc}$ with a loop-free body $\cc$
and an input probability distribution $g$ in rational closed form.
As illustrated in \cref{fig:workflow}, our inference procedure
has two components: \emph{candidate synthesis} and
\emph{certification}.
Candidate synthesis constructs fixed-point constraints $E(\theta)$
and validity constraints $\Gamma(\theta)$, and solves their
conjunction to generate rational candidates.
Certification applies our polydisc-based proof rule to recover
the exact posterior measure.
If certification fails, we block the parameter valuation
and resume solving within the same template.

\paragraph{Candidate synthesis.}
We follow the occupation-invariant synthesis procedure
of~\citet[Section~6.2]{haase2026generating}.\footnote{%
Their synthesis procedure is formulated for \clReDiP\ loop bodies,
which exclude constant assignments $\ASSIGN{x}{n}$.
Their \textsc{ProDiGy} implementation nevertheless supports
such assignments.}
Given per-variable degree-bound vectors
$d_N,d_D\in\N^k$ for the numerator and denominator,
respectively, we introduce a rational template
$I_\theta=N_\theta/D_\theta$, where
\begin{equation*}
  N_\theta \eeq \sum\nolimits_{\zvec\le\alpha\le d_N}a_\alpha\X^\alpha\,,
  \qquad
  D_\theta \eeq 1+\sum\nolimits_{\zvec<\beta\le d_D}b_\beta\X^\beta~.
\end{equation*}
Here $\alpha,\beta\in\N^k$; inequalities against $d_N$ and $d_D$
are interpreted componentwise, and $\theta$ collects
the unknown real coefficients.
The normalization $D_\theta(\zvec)=1$ removes scaling freedom
and makes every instantiation a well-defined FPS.
Using the algebraic transformations in \cref{tab:redip-pmhat},
we symbolically propagate $\iverson{\guard}\cdot I_\theta$
through $\cc$ and add $g$, obtaining the algebraic identity $\widehat\Phi^{\mathrm{alg}}_{g,L_{\mathrm R}}(I_\theta)=A_\theta/B_\theta$.
Clearing denominators and equating every coefficient of
$N_\theta B_\theta-D_\theta A_\theta$, viewed as a polynomial
in $\X$, to zero yields the fixed-point constraints $E(\theta)$.

To exclude spurious solutions arising from ill-defined
substitutions in constant assignments, we additionally collect
\emph{validity constraints} $\Gamma(\theta)$ during symbolic
execution.
Suppose symbolic execution reaches a constant assignment
$\ASSIGN{x_i}{n}$ with current expression $U_\theta/V_\theta$.
The assignment substitutes $X_i=1$ and multiplies by $X_i^n$,
yielding
$X_i^n\cdot
  U_\theta\subst{X_i}{1}/V_\theta\subst{X_i}{1}$.
Before cancelling common factors in the resulting expression,
we record the condition
\[
  V_\theta\subst{X_i}{1}(\zvec) \nneq 0.
\]
Here all remaining generating variables are set to zero,
while $\theta$ remains symbolic.
Writing $q_j(\theta)$ for the recorded constant coefficients,
we collect these conditions into
$\Gamma(\theta)=\bigwedge_j\bigl(q_j(\theta)\ne0\bigr)$.
These validity constraints ensure well-defined symbolic substitutions
without ruling out any valid reduced certificate
(\cref{app:validity-constraints}).
The combined constraints
$S(\theta)=E(\theta)\land\Gamma(\theta)$ form a finite system
of polynomial equations and nonzero conditions in $\theta$,
and hence fall within quantifier-free nonlinear real arithmetic.
For each solution $\theta_0$ of $S(\theta)$, we instantiate
$I_\theta$ and cancel common polynomial factors to obtain
a reduced rational candidate $I=N/D$.

\paragraph{Certification.}
A synthesized candidate need not belong to $\FTV$.
We therefore check whether its reduced denominator $D$ is zero-free
on the closed unit polydisc, combining the lightweight checks
from \cref{sec:rational-summability}.
A successful check establishes $I\in\FTV$.
On this space, the algebraic transformations agree with the signed
semantics by \cref{thm:redip-closed-form}, so the solved constraints
yield $\widehat\Phi_{g,L_{\mathrm R}}(I)=I$.
Our proof rule (\cref{thm:rational-proof-rule}) therefore identifies
$\iverson{\neg\guard}\cdot I$ as the exact posterior measure
of $L_{\mathrm R}$ on $g$ and establishes PAST on $g$.

For a concrete illustration of the complete synthesis-and-certification
workflow, see \cref{app:end-to-end-inference}.
\section{Implementation and Evaluation}
\label{sec:implementation-evaluation}

We have implemented the inference procedure from
\cref{sec:synthesis-certification} in a tool called \toolname{},
short for \emph{Exact Posteriors via absolutely SUMmable fixed points},
and evaluate it on a suite of benchmarks.

\subsection{Experimental Setup}
\label{sec:experimental-setup}

\toolname{} is implemented in C++, using FLINT~\cite{hart2010flint} for polynomial arithmetic and Z3~\cite{de2008z3} for constraint solving.
All experiments are conducted under Ubuntu~24.04 LTS in WSL~2 on a Windows~11 Pro host with an Intel Core~i9-13900HX processor and 32\,GB of RAM.

\paragraph{Benchmarks.}
Our benchmark suite comprises 50 \ReDiP\ programs:
7 from \textsc{Polar}~\cite{moosbrugger2022moment},
20 from \textsc{Diabolo}~\cite{zaiser2025guaranteed},
18 from \textsc{Prodigy}~\cite{haase2026generating,klinkenberg2024exact,chen2022does},
4 from \textsc{PSI}~\cite{gehr2016psi},
and our \examplename{} program (\cref{ex:coded-matching}).
All feature unbounded looping behavior, namely, the number of iterations has no
fixed finite bound.
For benchmarks from \textsc{PSI}, we restore unbounded loops
in place of the supplied bounded adaptations.
When no input distribution is specified, we supply an initialization
using Dirac or geometric distributions.
Where present, conditioning statements are removed to obtain
programs in our supported fragment.

\paragraph{Implementation details.}
In \toolname{}, the candidate-synthesis component applies standard
algebraic optimizations, including constant propagation and variable elimination by substitution, to simplify the generated constraints.
The certification component combines the lightweight checks of
\cref{sec:rational-summability}.
It first applies indeterminate substitutions, followed by
coefficient-dominance checks and quick rejection at simple boundary
points.
Univariate cases are handled by the Schur--Cohn test.
For unresolved rational polynomials of moderate size, we factor
them using FLINT and recursively check each factor.
Remaining zero-existence queries are encoded as quantifier-free
nonlinear real arithmetic (\texttt{QF\_NRA}) and passed to Z3.

\paragraph{Baseline.}
Our baseline combines the proof rule for exact posterior inference
of~\citet[Theorem~6]{haase2026generating} with their positivity
heuristic for certifying nonnegative occupation invariants:
(1)~Candidate synthesis constructs and solves the syntactically
generated fixed-point constraints to obtain a rational candidate
$I=\nicefrac{N}{D}$.
After reducing the fraction and normalizing its sign so that
$D(\zvec)>0$, the structural positivity test checks that all
coefficients of $N$ are nonnegative and all nonconstant
coefficients of $D$ are nonpositive.
(2)~Once nonnegativity is certified, we check $\abs{I}<\infty$.
Their proof rule then identifies $\iverson{\neg\guard}\cdot I$
as the exact posterior measure.\footnote{%
For the loops considered here, a nonnegative occupation invariant
of finite mass automatically has exit mass equal to the input mass;
see \cref{app:rule-comparison}.
The separate exit-mass check in
\citet[Theorem~6]{haase2026generating} is therefore unnecessary.}

The occupation-invariant synthesis routine implemented in their tool
\textsc{Prodigy} does not perform this additional finite-mass check
and hence does not by itself automate the full exact-posterior
certification procedure.
We therefore augment the baseline with an exact finite-mass
checker implemented in C++.
Specifically, we set $X_1=\cdots=X_k=t$ and reduce the resulting
univariate fraction to $I(t,\ldots,t)=p(t)/q(t)$.
Since $I$ has already been certified nonnegative, Pringsheim's
theorem~\cite[Theorem~IV.6]{flajolet2009analytic} implies that
$\abs{I}<\infty$ exactly when $q$ has no real root in $(0,1]$.
We decide this condition by exact real-root isolation using
Z3's algebraic-number API.
We extract the positivity-checking modules from
\textsc{Prodigy} unchanged\footnote{This includes Prodigy's auxiliary routines for nonnegativity
checking, such as coefficient enumeration.} and combine them with this finite-mass checker to obtain
the certification baseline.

The candidate-synthesis implementations in \textsc{Prodigy} and
\toolname{} are written in different languages and employ different
engineering optimizations; in particular, \textsc{Prodigy} does not
include the abovementioned optimizations used in our implementation.
On our 50-benchmark suite, its synthesis routine times out on
16 benchmarks under a 60\,s per-benchmark limit and encounters
recursion-depth errors on 5 others.
Since our primary goal is to compare certification methods rather
than synthesis implementations, these synthesis-stage failures would
obscure the comparison.
We therefore combine the certification baseline described above
with the synthesis engine of \toolname{} to obtain an end-to-end
baseline.
Using the same synthesis engine for both methods removes
synthesis-level implementation differences from the comparison,
enabling a controlled evaluation of positivity-based and
polydisc-based certification.

Other exact-inference systems support different classes of loops.
For example, \textsc{PSI}~\cite{gehr2016psi} analyzes loops with bounded number of iterations, whereas \textsc{SPPL}~\cite{saad2021sppl}
restricts loop bounds to constants or random variables with finite
support.
Given the substantial differences between the loop classes targeted
by these systems and those considered here, we do not include them
as experimental baselines; further comparisons are provided in
\cref{sec:related-work}.

\paragraph{Experimental configuration.}
For each benchmark, we choose per-variable degree bounds for the
numerator and denominator separately, increasing them until synthesis
succeeds or times out, or the bounds reach a prescribed limit.
These bounds are fixed before the comparison and shared by both
methods.
We run each method 3 times per benchmark, each run in a fresh process
with a 60\,s timeout.
For each benchmark and method, we report all phase timings and
statistics from the run with the median total inference time.

\subsection{Effectiveness and Efficiency}
\label{sec:experimental-results}

\cref{tab:experimental-results} summarizes the results on all
50 benchmarks, reporting synthesis and certification outcomes
for \toolname{} and certification outcomes for the
positivity-based baseline.
Since both methods use the same synthesis engine, the baseline's
synthesis outcomes are not repeated in the table.


\begin{table}[!t]
  \centering
  \begingroup
  \definecolor{EvalGreen}{HTML}{287A48}
  \definecolor{EvalRed}{HTML}{B64040}
  \newcommand{\EvalYes}{\textcolor{EvalGreen}{\ding{51}}}
  \newcommand{\EvalNo}{\textcolor{EvalRed}{\ding{55}}}
  \newcommand{\EvalTO}{\textcolor{EvalRed}{\textnormal{TO}}}
  \newcommand{\EvalDash}{\textnormal{\textendash}}
  \newcommand{\EvalInf}{%
    \EvalNo\rlap{\smash{\textsuperscript{$\dagger$}}}}

  \caption[Synthesis and certification results.]{%
    Synthesis and certification results.
    \EvalYes: success; \EvalNo: unsuccessful;
    \EvalTO: 60\,s timeout; \EvalDash: phase not reached or incomplete due to another phase.
    Syn.: synthesis; Cert.: certification.
    Pos.-based cert.: the positivity-based
    baseline, including the finite-mass check.
    $\dagger$: nonnegativity established, but the candidate has infinite mass.}
  \label{tab:experimental-results}

  \fontsize{7}{8.4}\selectfont
  \setlength{\tabcolsep}{2.2pt}
  \renewcommand{\arraystretch}{1.04}
  \setlength{\heavyrulewidth}{0.55pt}
  \setlength{\lightrulewidth}{0.3pt}
  \setlength{\cmidrulewidth}{0.3pt}

  \begin{minipage}[t]{.48\linewidth}
    \vspace{0pt}
    \begin{tabular*}{\linewidth}{%
      @{\extracolsep{\fill}\hspace{4pt}} l c c c
      @{\extracolsep{0pt}\hspace{4pt}}}
      \toprule
      \multirow{2.5}{*}{\textbf{Benchmark}}
        & \multicolumn{2}{c}{\textbf{\toolname{}}}
        & \multirow{2.5}{*}{%
            \shortstack[c]{%
              \textbf{Pos.-based}\\[-0.5pt]
              \textbf{cert. in}\\[-0.5pt]
              {\fontsize{5.5}{6.6}\selectfont
               \cite{haase2026generating}}}} \\
      \cmidrule(lr){2-3}
        & \makebox[2.5em][c]{\textbf{Syn.}}
        & \makebox[2.5em][c]{\textbf{Cert.}} & \\
      \midrule
      \texttt{polar/condand} & \EvalYes & \EvalYes & \EvalNo \\
      \texttt{polar/coupon\_collector} & \EvalYes & \EvalYes & \EvalNo \\
      \texttt{polar/duelling\_cowboys} & \EvalYes & \EvalYes & \EvalYes \\
      \texttt{polar/else\_transform} & \EvalYes & \EvalYes & \EvalYes \\
      \texttt{polar/geo} & \EvalYes & \EvalYes & \EvalYes \\
      \texttt{polar/geo\_power} & \EvalNo & \EvalDash & \EvalDash \\
      \texttt{polar/linear01} & \EvalYes & \EvalYes & \EvalYes \\
      \addlinespace[2pt]
      \texttt{prodigy/17\_die} & \EvalYes & \EvalYes & \EvalNo \\
      \texttt{prodigy/bit\_flip} & \EvalYes & \EvalYes & \EvalNo \\
      \texttt{prodigy/brp\_param} & \EvalYes & \EvalYes & \EvalYes \\
      \texttt{prodigy/condand} & \EvalYes & \EvalYes & \EvalNo \\
      \texttt{prodigy/dep\_bern} & \EvalYes & \EvalYes & \EvalNo \\
      \texttt{prodigy/endless} & \EvalYes & \EvalYes & \EvalYes \\
      \texttt{prodigy/geo} & \EvalYes & \EvalYes & \EvalYes \\
      \texttt{prodigy/geo\_2} & \EvalYes & \EvalYes & \EvalYes \\
      \texttt{prodigy/geo\_param} & \EvalYes & \EvalYes & \EvalYes \\
      \texttt{prodigy/geo\_shifted} & \EvalYes & \EvalYes & \EvalYes \\
      \texttt{prodigy/ky\_die} & \EvalYes & \EvalYes & \EvalYes \\
      \texttt{prodigy/ky\_die\_2} & \EvalYes & \EvalYes & \EvalYes \\
      \texttt{prodigy/n\_geo} & \EvalYes & \EvalYes & \EvalNo \\
      \texttt{prodigy/nonterm} & \EvalNo & \EvalDash & \EvalDash \\
      \texttt{prodigy/random\_walk} & \EvalYes & \EvalNo & \EvalInf \\
      \texttt{prodigy/seq\_loops} & \EvalYes & \EvalNo & \EvalNo \\
      \texttt{prodigy/skip\_geom} & \EvalYes & \EvalYes & \EvalYes \\
      \texttt{prodigy/trivial\_iid} & \EvalYes & \EvalYes & \EvalNo \\[2pt]
      \bottomrule
    \end{tabular*}
  \end{minipage}\hfill%
  \begin{minipage}[t]{.48\linewidth}
    \vspace{0pt}
    \begin{tabular*}{\linewidth}{%
      @{\extracolsep{\fill}\hspace{4pt}} l c c c
      @{\extracolsep{0pt}\hspace{4pt}}}
      \toprule
      \multirow{2.5}{*}{\textbf{Benchmark}}
        & \multicolumn{2}{c}{\textbf{\toolname{}}}
        & \multirow{2.5}{*}{%
            \shortstack[c]{%
              \textbf{Pos.-based}\\[-0.5pt]
              \textbf{cert. in}\\[-0.5pt]
              {\fontsize{5.5}{6.6}\selectfont
               \cite{haase2026generating}}}} \\
      \cmidrule(lr){2-3}
        & \makebox[2.5em][c]{\textbf{Syn.}}
        & \makebox[2.5em][c]{\textbf{Cert.}} & \\
      \midrule
      \texttt{diabolo/bit\_flip} & \EvalYes & \EvalYes & \EvalNo \\
      \texttt{diabolo/cav\_ex7} & \EvalYes & \EvalYes & \EvalNo \\
      \texttt{diabolo/cav\_ex7\_prob} & \EvalYes & \EvalYes & \EvalNo \\
      \texttt{diabolo/coupon5} & \EvalYes & \EvalYes & \EvalNo \\
      \texttt{diabolo/coupon5\_prob} & \EvalYes & \EvalYes & \EvalNo \\
      \texttt{diabolo/double\_geo} & \EvalYes & \EvalYes & \EvalNo \\
      \texttt{diabolo/geo} & \EvalYes & \EvalYes & \EvalYes \\
      \texttt{diabolo/geo\_pro} & \EvalYes & \EvalYes & \EvalNo \\
      \texttt{diabolo/geo\_pro\_prob} & \EvalYes & \EvalYes & \EvalNo \\
      \texttt{diabolo/grid} & \EvalYes & \EvalYes & \EvalNo \\
      \texttt{diabolo/herman} & \EvalYes & \EvalYes & \EvalNo \\
      \texttt{diabolo/herman3} & \EvalYes & \EvalYes & \EvalNo \\
      \texttt{diabolo/israeli3} & \EvalYes & \EvalYes & \EvalNo \\
      \texttt{diabolo/israeli3\_prob} & \EvalYes & \EvalYes & \EvalNo \\
      \texttt{diabolo/israeli4} & \EvalTO & \EvalDash & \EvalDash \\
      \texttt{diabolo/israeli4\_prob} & \EvalTO & \EvalDash & \EvalDash \\
      \texttt{diabolo/ky\_die\_prob} & \EvalYes & \EvalYes & \EvalYes \\
      \texttt{diabolo/n\_geo} & \EvalYes & \EvalYes & \EvalNo \\
      \texttt{diabolo/simple\_loop} & \EvalYes & \EvalYes & \EvalYes \\
      \texttt{diabolo/sum\_geos} & \EvalYes & \EvalYes & \EvalNo \\
      \addlinespace[2pt]
      \texttt{psi/die} & \EvalYes & \EvalYes & \EvalNo \\
      \texttt{psi/ex3} & \EvalYes & \EvalYes & \EvalYes \\
      \texttt{psi/ex4} & \EvalYes & \EvalYes & \EvalYes \\
      \texttt{psi/fourcards} & \EvalYes & \EvalYes & \EvalNo \\
      \addlinespace[2pt]
      \texttt{ours/sample\_matching} & \EvalYes & \EvalYes &
\EvalDash\tablefootnote{%
The baseline synthesizes the same candidate as \toolname{},
but its positivity check rejects it for having negative coefficients.
The baseline then blocks this candidate and resumes synthesis,
reaching the global timeout in the next solver call.%
} \\
\bottomrule
    \end{tabular*}
  \end{minipage}
  \par
  \endgroup
\end{table}

\paragraph{Effectiveness.}
\toolname{} certifies exact posterior measures for 44 of the
50 benchmarks (88\%), including \emph{all} 18 (36\%) certified by the
positivity-based baseline.
On each of the remaining 26 benchmarks, the baseline's positivity
heuristic fails to establish nonnegativity, whereas our polydisc-based
certification suffices without it.
This gap is consistent with our theoretical result that, for rational
certificates, our proof rule strictly subsumes that
of~\citet{haase2026generating} (\cref{app:rule-comparison}).

Of the 6 benchmarks not handled by \toolname{}, 4 never reach
certification.
Synthesis times out during symbolic transformation for
\texttt{diabolo/israeli4} and \texttt{diabolo/israeli4\_prob}.
No candidate is synthesized for \texttt{polar/geo\_power} and
\texttt{prodigy/nonterm}: the fixed-point equation of the former has
no rational solution, and the latter has the occupation measure
$\infty\!\cdot X+\nicefrac{1}{2}X^2$, whose fixed-point equation has
no solution with finite real coefficients.
For the remaining 2, \texttt{prodigy/random\_walk} and
\texttt{prodigy/seq\_loops}, rational candidates are synthesized but
rejected during certification.
This is expected: neither loop is PAST on its input, so its extended
characteristic function has no fixed point in $\FTV$
(\cref{thm:ftv-existence}).
The baseline fails on them too, since its proof rule requires an invariant of finite mass~\cite[Theorem~6]{haase2026generating};
for instance, the candidate $I=(1+X)/(1-X)$ for
\texttt{prodigy/random\_walk} passes the positivity heuristic but has
infinite mass.

\paragraph{Efficiency.}
\cref{fig:runtime-comparison} compares the total inference times
of \toolname{} and the positivity-based baseline.
Of the 44 benchmarks it certifies, \toolname{} completes 41 within
1\,s and all within 8.1\,s.
It is also faster than the baseline on all 18 benchmarks certified
by both methods.\footnote{%
The baseline retains \textsc{Prodigy}'s Python/SymPy positivity
checker, whereas our polydisc checker is implemented in C++.
Since the timings also include initialization and conversion
overheads, this comparison does not isolate algorithmic
efficiency.}
Certification is inexpensive, taking under 0.001\,s on 42 of these
benchmarks and under 0.012\,s on all 44.

Moreover, lightweight checks resolve every polydisc
query, so none reaches the \texttt{QF\_NRA} fallback.
Of the 47 candidates that reach certification, coefficient dominance
certifies 37 (28 directly and 9 after factorization), the Schur--Cohn
test certifies 8, and quick rejection discards the remaining 2.
This explains the low certification cost; synthesis dominates the
total time.

\begin{figure}[t]
  \centering

  \ifdefined\captionsetup
    \captionsetup{skip=4pt,hypcap=false}
  \fi

  \begin{minipage}[t]{.48\linewidth}
    \vspace{0pt}
    \centering
    \makebox[\linewidth][c]{%
    \scalebox{0.85}{%
\begingroup%
\definecolor{epPoint}{HTML}{2C8074}%
\definecolor{epInk}{HTML}{32383E}%
\definecolor{epGuide}{HTML}{A9AFB5}%
\definecolor{epEdge}{HTML}{ADB4BA}%
\begin{tikzpicture}
\begin{axis}[
  width=\dimexpr\linewidth-12pt\relax,
  height=\dimexpr\linewidth-12pt\relax,
  xmode=log, ymode=log,
  xmin=0.0003, ymin=0.0003,
  xmax=1000, ymax=1000,
  enlarge x limits=false, enlarge y limits=false,
  axis x line*=bottom, axis y line*=left,
  axis line style={draw=epInk,line width=.55pt,-stealth},
  tick align=outside,
  major tick length=2pt,
  tick style={draw=epGuide,line width=.4pt},
  minor tick num=0,
  minor tick style={draw=none},
  minor tick length=0pt,
  xtick={0.001,0.01,0.1,1,10,60}, ytick={0.001,0.01,0.1,1,10,60},
  xticklabels={$10^{-3}$,$10^{-2}$,$10^{-1}$,$1$,$10$,$60$},
  yticklabels={$10^{-3}$,$10^{-2}$,$10^{-1}$,$1$,$10$,$60$},
  scaled ticks=false,
  tick label style={font=\normalfont\fontsize{7}{8.4}\selectfont,text=epInk},
  xticklabel style={yshift=-1pt},
  yticklabel style={xshift=-1pt},
  extra x ticks={600}, extra y ticks={600},
  extra x tick labels={TO/fail},
  extra y tick labels={TO/fail},
  extra x tick style={major tick length=2pt,
    tick label style={font=\normalfont\fontsize{6.5}{7.8}\selectfont,
      text=epInk,yshift=-1pt}},
  extra y tick style={major tick length=2pt,
    tick label style={font=\normalfont\fontsize{6.5}{7.8}\selectfont,
      text=epInk,xshift=-1pt}},
  xlabel={\toolname{} total time (s)}, ylabel={Baseline total time (s)},
  xlabel style={font=\normalfont\fontsize{8}{9.6}\selectfont,text=epInk,yshift=0pt},
  ylabel style={font=\normalfont\fontsize{8}{9.6}\selectfont,text=epInk,yshift=0pt},
  clip=false,
]
\draw[epEdge,line width=.5pt,dash pattern=on 2.2pt off 1.6pt]
  (axis cs:0.0003,600) -- (axis cs:1000,600);
\draw[epEdge,line width=.5pt,dash pattern=on 2.2pt off 1.6pt]
  (axis cs:600,0.0003) -- (axis cs:600,1000);
\addplot[no marks,epGuide,line width=.42pt,densely dotted]
  coordinates {(0.003,0.0003) (60,6)};
\addplot[no marks,epGuide,line width=.42pt,densely dotted]
  coordinates {(0.0003,0.003) (6,60)};
\addplot[no marks,epGuide,line width=.42pt,densely dotted]
  coordinates {(0.0003,0.03) (0.6,60)};
\addplot[no marks,epGuide,line width=.42pt,densely dotted]
  coordinates {(0.0003,0.3) (0.06,60)};
\addplot[no marks,epInk,line width=.7pt]
  coordinates {(0.0003,0.0003) (600,600)};
\node[rotate=45,anchor=south,
  font=\normalfont\fontsize{6}{7.2}\selectfont,
  text=epGuide,inner sep=.7pt]
  at (axis cs:18.0,18.0) {$y=x$};
\node[rotate=45,anchor=south,
  font=\normalfont\fontsize{6}{7.2}\selectfont,
  text=epGuide,inner sep=.7pt]
  at (axis cs:1.8,18.0) {$10\!\times$};
\node[rotate=45,anchor=south,
  font=\normalfont\fontsize{6}{7.2}\selectfont,
  text=epGuide,inner sep=.7pt]
  at (axis cs:0.18,18.0) {$100\!\times$};
\node[rotate=45,anchor=south,
  font=\normalfont\fontsize{6}{7.2}\selectfont,
  text=epGuide,inner sep=.7pt]
  at (axis cs:0.018,18.0) {$1000\!\times$};
\addplot[only marks,mark=*,mark size=1.7pt,
  mark options={fill=epPoint,draw=white,line width=.22pt,fill opacity=.83}]
coordinates {
  (0.000565,2.119138) 
  (0.003805,2.202565) 
  (0.000529,2.112135) 
  (0.000689,2.072033) 
  (0.000584,2.084615) 
  (0.000769,2.099389) 
  (0.005768,2.117456) 
  (0.005844,2.093187) 
  (0.000497,2.075347) 
  (0.000778,2.072151) 
  (0.000661,2.094865) 
  (0.000702,2.119350) 
  (0.000705,2.083554) 
  (0.001644,2.102826) 
  (0.000638,2.091307) 
  (0.000680,2.075838) 
  (0.000553,2.062224) 
  (0.000508,2.080791) 
};
\addplot[only marks,mark=diamond,mark size=1.9pt,
  mark options={draw=epPoint,fill=white,line width=.65pt}]
coordinates {
  (0.002930,600) 
  (0.001493,600) 
  (0.001717,600) 
  (0.374495,600) 
  (1.315533,600) 
  (0.000881,600) 
  (0.000772,600) 
  (0.000736,600) 
  (0.105373,600) 
  (0.478404,600) 
  (3.587121,600) 
  (0.183633,600) 
  (0.257749,600) 
  (600,600) 
  (600,600) 
  (0.004349,600) 
  (0.000861,600) 
  (8.062000,600) 
  (0.003452,600) 
  (0.001704,600) 
  (600,600) 
  (0.000832,600) 
  (0.001658,600) 
  (0.011519,600) 
  (0.001234,600) 
  (0.000643,600) 
  (600,600) 
  (600,600) 
  (600,600) 
  (0.002128,600) 
  (0.000894,600) 
  (0.004242,600) 
};
\node[anchor=north east,font=\normalfont\fontsize{6.5}{7.8}\selectfont,
      text=epPoint,inner sep=1pt,xshift=-11pt,yshift=-2pt]
  at (axis cs:600,600) {$\times 6$};

\end{axis}
\end{tikzpicture}%
\endgroup%
}}%
    \par
    \caption{Total inference time on all 50 benchmarks.
  TO/fail denotes failure or the 60\,s timeout;
  $\times6$ counts overlaps. Lines mark equal time
  and fixed factors.}
    \label{fig:runtime-comparison}
  \end{minipage}\hfill%
  \begin{minipage}[t]{.48\linewidth}
    \vspace{0pt}
    \centering
    \makebox[\linewidth][c]{%
    \scalebox{0.85}{%
\begingroup%
\definecolor{epPoint}{HTML}{7762A1}%
\definecolor{epInk}{HTML}{32383E}%
\definecolor{epGuide}{HTML}{A9AFB5}%
\definecolor{epEdge}{HTML}{ADB4BA}%
\begin{tikzpicture}
\begin{axis}[
  width=\dimexpr\linewidth-12pt\relax,
  height=\dimexpr\linewidth-12pt\relax,
  xmode=log, ymode=log,
  xmin=5e-05, ymin=5e-05,
  xmax=1000, ymax=1000,
  enlarge x limits=false, enlarge y limits=false,
  axis x line*=bottom, axis y line*=left,
  axis line style={draw=epInk,line width=.55pt,-stealth},
  tick align=outside,
  major tick length=2pt,
  tick style={draw=epGuide,line width=.4pt},
  minor tick num=0,
  minor tick style={draw=none},
  minor tick length=0pt,
  xtick={0.0001,0.001,0.01,0.1,1,10,60},
  ytick={0.0001,0.001,0.01,0.1,1,10,60},
  xticklabels={$10^{-4}$,$10^{-3}$,$10^{-2}$,$10^{-1}$,$1$,$10$,$60$},
  yticklabels={$10^{-4}$,$10^{-3}$,$10^{-2}$,$10^{-1}$,$1$,$10$,$60$},
  scaled ticks=false,
  tick label style={font=\normalfont\fontsize{7}{8.4}\selectfont,text=epInk},
  xticklabel style={yshift=-1pt},
  yticklabel style={xshift=-1pt},
  extra x ticks={600}, extra y ticks={600},
  extra x tick labels={TO/fail},
  extra y tick labels={TO/fail},
  extra x tick style={major tick length=2pt,
    tick label style={font=\normalfont\fontsize{6.5}{7.8}\selectfont,
      text=epInk,yshift=-1pt}},
  extra y tick style={major tick length=2pt,
    tick label style={font=\normalfont\fontsize{6.5}{7.8}\selectfont,
      text=epInk,xshift=-1pt}},
  xlabel={Lightweight on (s)}, ylabel={Direct QF\_NRA (s)},
  xlabel style={font=\normalfont\fontsize{8}{9.6}\selectfont,text=epInk,yshift=0pt},
  ylabel style={font=\normalfont\fontsize{8}{9.6}\selectfont,text=epInk,yshift=0pt},
  clip=false,
]
\draw[epEdge,line width=.5pt,dash pattern=on 2.2pt off 1.6pt]
  (axis cs:5e-05,600) -- (axis cs:1000,600);
\draw[epEdge,line width=.5pt,dash pattern=on 2.2pt off 1.6pt]
  (axis cs:600,5e-05) -- (axis cs:600,1000);
\addplot[no marks,epGuide,line width=.42pt,densely dotted]
  coordinates {(0.0005,5e-05) (60,6)};
\addplot[no marks,epGuide,line width=.42pt,densely dotted]
  coordinates {(5e-05,0.0005) (6,60)};
\addplot[no marks,epGuide,line width=.42pt,densely dotted]
  coordinates {(5e-05,0.005) (0.6,60)};
\addplot[no marks,epGuide,line width=.42pt,densely dotted]
  coordinates {(5e-05,0.05) (0.06,60)};
\addplot[no marks,epInk,line width=.7pt]
  coordinates {(5e-05,5e-05) (600,600)};
\node[rotate=45,anchor=south,
  font=\normalfont\fontsize{6}{7.2}\selectfont,
  text=epGuide,inner sep=.7pt]
  at (axis cs:18.0,18.0) {$y=x$};
\node[rotate=45,anchor=south,
  font=\normalfont\fontsize{6}{7.2}\selectfont,
  text=epGuide,inner sep=.7pt]
  at (axis cs:0.1,1.0) {$10\!\times$};
\node[rotate=45,anchor=south,
  font=\normalfont\fontsize{6}{7.2}\selectfont,
  text=epGuide,inner sep=.7pt]
  at (axis cs:0.01,1.0) {$100\!\times$};
\node[rotate=45,anchor=south,
  font=\normalfont\fontsize{6}{7.2}\selectfont,
  text=epGuide,inner sep=.7pt]
  at (axis cs:0.001,1.0) {$1000\!\times$};
\addplot[only marks,mark=*,mark size=1.7pt,
  mark options={fill=epPoint,draw=white,line width=.22pt,fill opacity=.83}]
coordinates {
  (0.000169,0.003120) 
  (0.000243,0.008352) 
  (0.000258,0.008175) 
  (0.001266,0.008351) 
  (0.000913,0.007740) 
  (0.000181,0.009391) 
  (0.000099,0.003036) 
  (0.000112,0.004892) 
  (0.000123,0.004447) 
  (0.000349,0.008311) 
  (0.000429,0.003749) 
  (0.000663,0.003992) 
  (0.000368,0.004472) 
  (0.000392,0.004799) 
  (0.000106,0.003456) 
  (0.000349,0.007308) 
  (0.000063,0.002979) 
  (0.000204,14.186553) 
  (0.010764,0.020244) 
  (0.000228,0.005150) 
  (0.000148,0.003596) 
  (0.000075,0.003041) 
  (0.000107,0.003306) 
  (0.000106,0.002965) 
  (0.000584,0.000934) 
  (0.000107,0.003538) 
  (0.000136,0.004113) 
  (0.000657,0.001011) 
  (0.000270,0.007852) 
  (0.000199,0.004963) 
  (0.000072,0.003056) 
  (0.000106,0.003244) 
  (0.000103,0.003219) 
  (0.000106,0.003505) 
  (0.000105,0.003237) 
  (0.000092,0.003105) 
  (0.000084,0.002954) 
  (0.000138,0.004952) 
  (0.000108,0.003054) 
  (0.000120,0.003285) 
  (0.000078,0.002993) 
  (0.000073,0.003279) 
  (0.000286,0.006321) 
};
\addplot[only marks,mark=diamond,mark size=1.9pt,
  mark options={draw=epPoint,fill=white,line width=.65pt}]
coordinates {
  (600,600) 
  (600,600) 
  (0.000314,600) 
};
\node[anchor=north east,font=\normalfont\fontsize{6.5}{7.8}\selectfont,
      text=epPoint,inner sep=1pt,xshift=-11pt,yshift=-2pt]
  at (axis cs:600,600) {$\times 2$};
\node[anchor=south west,font=\normalfont\fontsize{5.8}{7}\selectfont,
      text=epPoint,inner sep=1pt,xshift=2pt,yshift=1pt]
  at (axis cs:.000204,14.186553) {\texttt{sum\_geos}};
\node[anchor=north west,font=\normalfont\fontsize{5.8}{7}\selectfont,
      text=epPoint,inner sep=1pt,xshift=2pt,yshift=-3pt]
  at (axis cs:.000314,600) {\texttt{trivial\_iid}};

\end{axis}
\end{tikzpicture}%
\endgroup%
}}%
    \par
    \caption{Lightweight ablation on 46 benchmarks reaching
  certification. TO/fail denotes failure or the 60\,s timeout;
  $\times2$ counts overlaps. Lines are as in
  Fig.~\ref{fig:runtime-comparison}.}
    \label{fig:lightweight-ablation}
  \end{minipage}

  \ifdefined\Description
    \Description{Two separately numbered scatter plots with logarithmic
      time axes. The left figure compares Epsum with the baseline on
      all fifty benchmarks. The right figure compares certification
      with lightweight checks enabled and disabled on forty-six
      benchmarks. Dashed upper and right boundaries at the TO/fail
      ticks carry the unsuccessful outcomes. There is no shaded band.}
  \fi
\end{figure}

\paragraph{Impact of lightweight checks.}
\cref{fig:lightweight-ablation} compares certification with
lightweight checks enabled against passing every query directly to
the \texttt{QF\_NRA} solver, with synthesis and template bounds
unchanged.
It covers the 46 benchmarks that reach certification and reports, for
each configuration, the median total certification time over 3 runs.
Lightweight checks are faster on all 43 benchmarks certified in
both configurations, with a median speedup of $30.6\times$.
For \texttt{diabolo/sum\_geos}, certification time drops
from 14.187\,s to 0.000204\,s.
Moreover, for \texttt{prodigy/trivial\_iid}, lightweight
certification takes 0.000314\,s, whereas the direct configuration
reaches the global 60\,s timeout.
On this suite, lightweight checks therefore reduce certification cost
substantially.
\section{Related Work}
\label{sec:related-work}

\paragraph{Semantics of probabilistic programs.}
\citet{DBLP:journals/jcss/Kozen81} interprets probabilistic programs
as bounded linear operators on finite signed measures, with loops
defined by least fixed points of functionals on these operators.
Weakest-preexpectation calculi provide the dual backward
view~\cite{kozen1985probabilistic,mciver2005abstraction}.
Other semantic accounts address
conditioning~\cite{borgstrom2011measure,olmedo2018conditioning}
and distinguish nontermination, observation failures, and runtime
errors~\cite{bichsel2018fine}.
For discrete programs, \citet{klinkenberg2020generating} instantiate
Kozen's semantics using GFs; \citet{chen2022does} identify the
\ReDiP\ fragment, whose loop-free transformers preserve rational
closed forms.
Building on occupation-based reasoning for Markov
chains~\cite{DBLP:journals/siamcomp/SharirPH84},
\citet{haase2026generating} give a compositional occupation-measure
semantics, characterizing loops through input-dependent least fixed
points over measures rather than measure transformers.
We extend their semantics to signed FPSs of finite total variation
and prove that the extension coincides with Kozen's semantics on
this space.

\paragraph{Inference of probabilistic programs.}
Approximate posterior inference includes Monte Carlo sampling and
variational methods, as in \textsc{Pyro}~\cite{bingham2019pyro}, as well as
moment-matching Gaussian mixtures for bounded
programs~\cite{randone2024inference}.
These methods generally provide approximations rather than sound
upper and lower bounds on posterior measures.
Guaranteed inference instead seeks sound bounds or exact results.
\textsc{GuBPI} derives posterior bounds using interval-based trace
semantics for recursive programs~\cite{beutner2022guaranteed}, while
\citet{wang2024static} derive bounds for Bayesian programs with
loops through polynomial solving.
For discrete loops, \textsc{Diabolo} provides bounds through loop
unrolling with residual masses, or through contraction invariants
and eventually geometric distributions~\cite{zaiser2025guaranteed}.
These approaches target certified bounds, whereas we seek exact
closed-form output measures.

Exact inference methods differ in their program fragments and
representations of distributions.
\textsc{PSI} and $\lambda$\textsc{PSI} use symbolic integration,
but their exact loop analyses rely on bounded
unfolding~\cite{gehr2016psi,gehr2020lambda}.
\textsc{SPPL} uses sum-product expressions and restricts loop bounds
to constants or finitely supported random
variables~\cite{saad2021sppl}.
The original \textsc{Dice} uses weighted model counting with
statically bounded iteration~\cite{holtzen2020scaling}.
In contrast, our analysis does not require a finite bound on the
number of loop iterations.
\textsc{Roulette} combines symbolic evaluation and weighted model
counting for surely terminating discrete programs; lazy encodings
also enable finite queries about infinite-support
distributions~\cite{moy2025roulette}.
\citet{torresruiz2024iteration} extend \textsc{Dice} with unbounded
iteration over finite state spaces, whereas our program variables
need not be bounded.
\textsc{PERPL} supports unbounded recursion by reducing inference to
finite polynomial equation systems when recursive data types can
be eliminated~\cite{chiang2023exact}; our method instead synthesizes
rational closed forms for potentially infinite-support output measures. \textsc{Genfer} answers exact posterior
queries using automatic differentiation of
PGFs~\cite{zaiser2023exact}, while
\citet{geissler2026probabilistic} represent distributions using
weighted automata; both approaches target loop-free programs.
\textsc{Geni} compiles functional programs into GF
expressions~\cite{li2025compiling}, but its unbounded iteration is
restricted to random sums of i.i.d. terms, rather than the
state-dependent while-loops considered here.
For UAST \ReDiP\ loops, \citet{chen2022does} decide whether a loop is
equivalent to a user-supplied loop-free \ReDiP\ program.
\citet{klinkenberg2024exact} extend this approach to conditioning and
synthesize parameters within a supplied parametric loop-free program
template.
In both approaches, the loop-free program must summarize the loop for
all input distributions, whereas our method synthesizes a rational
certificate for a given initial measure and requires no loop-free
summary program. Most closely related, \citet{haase2026generating} synthesize rational
occupation invariants for a given input distribution, requiring
candidates to be nonnegative and checking this condition using a
sufficient positivity heuristic.
We retain rational-template synthesis but replace the nonnegativity
requirement with finite-total-variation certification via a decidable
zero-freeness test.
Together with the fixed-point identity, this admits signed certificates
whose exit components yield the exact posterior measure.
\section{Conclusion}
\label{sec:conclusion}

We have presented a method for exact posterior inference in
probabilistic loops that replaces positivity checking with the
certification of finite total variation.
By extending occupation-measure semantics to signed power series, we
have shown that fixed points of the extended characteristic function
in $\FTV$ exist exactly when the loop is PAST and that all of them
yield the exact posterior on exit states.
For rational candidates, a decidable zero-freeness test on the reduced
denominator over the closed unit polydisc certifies membership in
$\FTV$, yielding a sound and relatively complete proof rule.
Combined with template-based synthesis, our implementation certifies
44 of 50 benchmarks, compared with 18 for the positivity-based
baseline; one of the benchmarks it certifies admits no nonnegative
rational fixed point at all.

\paragraph{Limitations.} Our proof rule applies only to loops that
are PAST on the given input: by \cref{thm:ftv-existence}, the extended
characteristic function of any other loop has no fixed point in
$\FTV$.
In return, our method needs no separate proof of PAST, since PAST
follows from a successful application of the rule.
The proof rule of~\citet[Theorem~6]{haase2026generating} is subject to
the same restriction, as its requirement of a nonnegative occupation
superinvariant with finite mass also entails PAST.

\paragraph{Future work.} A natural next step is to support Bayesian
conditioning.
The post-normalization semantics of~\citet{klinkenberg2024exact},
which infers an unnormalized posterior and normalizes it afterwards,
is a promising basis, as it should preserve the structure on which our
fixed-point theory and certification rely.
Another direction is to go beyond rational candidates.
Some loops, such as \texttt{polar/geo\_power}
(\cref{sec:experimental-results}), have no rational fixed point, and
algebraic closed forms arise naturally, e.g., as the occupation measure
in \cref{ex:coded-matching}.
Extending the proof rule to algebraic candidates requires new
certificates of finite total variation, since our zero-freeness
criterion (\cref{thm:rational-ftv}) is specific to rational closed
forms.

\begin{acks}
    %
    %
    This work has been partially funded by the NSFC under grant No.\ 62572427, by
    the ZJNSF Major Program (No.\ LD24F020013), by the Huawei Cooperation Project (No.\ TC20250422031), by the CCF-Huawei Populus Grove Fund (No.\ CCF-HuaweiSY202503), by the CASC Open Fund (No.\ LHCESET202502), by the NSFC under grant No.\ 62402038 and 62192730, and by the Fundamental Research Funds for the Central Universities of China (No.\ 226-2024-00140). The authors would like to thank Cheng Wen and Yutao Sun for their helpful discussions, Huangying Dong for specifying the SAMCODE spacecraft software, Yazhou Tang for testing the artifact, and the anonymous reviewers for their constructive feedback.
\end{acks}

\section*{Data-Availability Statement}
A public repository containing the source code of \toolname{},
the benchmark suite, the experiment scripts, and the reported results
is available at
\url{https://github.com/V-star-ai/Epsum-Exact-Posteriors-via-absolutely-SUMmable-fixed-points}.
It covers the \ReDiP{} fragment and the experiments in this paper.

\bibliography{references}

\newpage
\appendix
\crefalias{section}{appendix}
\section*{Appendix}\label{sec:appendix}

\section{Proof of Theorem~\ref{thm:syntactic-consistency}}
\label{app:syntactic-consistency}

\begin{table}[ht]
\caption{The syntactic rules for $\pmhatsymbol$ on $\FTV$,
  excluding the $\WHILESYMBOL$-loop rule.}
\label{tab:pgcl-pmhat}
\centering
\small
\setlength{\tabcolsep}{5pt}
\renewcommand{\arraystretch}{1.3}
\begin{tabular}{@{}l l@{}}
\toprule
$\cc$ & $\pmhatapply{\cc}{F}$\\
\midrule
$\SKIP$ & $F$\\
$\DIVERGE$ & $\mathbf{0}$\\
$\ASSIGN{x_i}{E}$ &
 $\displaystyle\sum\nolimits_{\pstate\in\States}
  [\pstate]_F\cdot
  X_1^{\pstate(x_1)}\cdots X_i^{E(\pstate)}
  \cdots X_k^{\pstate(x_k)}$\\
$\PASSIGN{x_i}{\mu}$ &
 $\displaystyle\sum\nolimits_{\pstate\in\States}\sum\nolimits_{n\in\Nats}
  [\pstate]_F\,\mu(\pstate)(n)\cdot
  X_1^{\pstate(x_1)}\cdots X_i^{n}
  \cdots X_k^{\pstate(x_k)}$\\
$\PCHOICE{\cc_1}{p}{\cc_2}$ &
 $p\cdot\pmhatapply{\cc_1}{F}
  +(1-p)\cdot\pmhatapply{\cc_2}{F}$\\
$\COMPOSE{\cc_1}{\cc_2}$ &
 $\pmhatapply{\cc_2}{\pmhatapply{\cc_1}{F}}$\\
$\ITE{\guard}{\cc_1}{\cc_2}$ &
 $\pmhatapply{\cc_1}{\iverson{\guard} \cdot F}
  +\pmhatapply{\cc_2}{\iverson{\neg\guard} \cdot F}$\\
\bottomrule
\end{tabular}
\end{table}

\restateSyntacticConsistency*

\begin{proof}

\Cref{tab:pgcl-pmhat} reproduces all rules of \cref{tab:pgcl-pm}
except the $\WHILESYMBOL$-loop rule, with $\pmsymbol$ replaced by
$\pmhatsymbol$ and $g$ by $F$.
We show that these rules agree with \cref{def:signed-extension}.
Fix $F\in\FTV$ and write its Jordan decomposition as $F=F_+-F_-$.

\emph{Skip and divergence.}
The two clauses follow immediately by applying the corresponding
rules of \cref{tab:pgcl-pm} to $F_+$ and $F_-$ and taking their
difference.

\emph{Assignments.}
For probabilistic assignment, each $\mu(\pstate)$ is a probability
distribution, so
\[
  \sum_{\pstate\in\States}\sum_{n\in\Nats}
    \abs{[\pstate]_F\,\mu(\pstate)(n)}
  =\sum_{\pstate\in\States}\abs{[\pstate]_F}
  =\tvnorm{F}<\infty.
\]
Each associated monomial has total variation~$1$.
Hence the sum in \cref{tab:pgcl-pmhat} converges absolutely in
$\FTV$, independently of the summation order.
Substituting
$[\pstate]_F=[\pstate]_{F_+}-[\pstate]_{F_-}$ and separating the two
absolutely summable families gives exactly
\[
  \pmapply{\PASSIGN{x_i}{\mu}}{F_+}
  -\pmapply{\PASSIGN{x_i}{\mu}}{F_-},
\]
which is $\pmhatapply{\PASSIGN{x_i}{\mu}}{F}$ by
\cref{def:signed-extension}.
The deterministic-assignment clause is the special case where
$\mu(\pstate)$ is the Dirac distribution at $E(\pstate)$.

\emph{Probabilistic choice.}
Applying the original choice rule to $F_+$ and $F_-$ and regrouping
gives
\begin{align*}
  \pmhatapply{\PCHOICE{\cc_1}{p}{\cc_2}}{F}
  &=p\cdot\bigl(\pmapply{\cc_1}{F_+}
                 -\pmapply{\cc_1}{F_-}\bigr)\\
  &\quad +(1-p)\cdot\bigl(\pmapply{\cc_2}{F_+}
                          -\pmapply{\cc_2}{F_-}\bigr)\\
  &=p\cdot\pmhatapply{\cc_1}{F}
    +(1-p)\cdot\pmhatapply{\cc_2}{F}.
\end{align*}

\emph{Sequential composition.}
Put $G_\pm=\pmapply{\cc_1}{F_\pm}$.
By \cref{lem:signed-conservativity,lem:signed-extension-well-defined},
both $G_+$ and $G_-$ belong to $\FTV\cap\GF$.
Using the original composition rule, conservativity, and linearity
(\cref{thm:signed-transformer-properties}(2)), we obtain
\begin{align*}
  \pmhatapply{\COMPOSE{\cc_1}{\cc_2}}{F}
  &=\pmapply{\cc_2}{G_+}-\pmapply{\cc_2}{G_-}\\
  &=\pmhatapply{\cc_2}{G_+}-\pmhatapply{\cc_2}{G_-}\\
  &=\pmhatapply{\cc_2}{G_+-G_-}\\
  &=\pmhatapply{\cc_2}{\pmhatapply{\cc_1}{F}}.
\end{align*}
This argument does not require $G_+-G_-$ to be the Jordan
decomposition of $\pmhatapply{\cc_1}{F}$.

\emph{Conditional branching.}
For $\psi\in\{\guard,\neg\guard\}$, restriction preserves $\FTV$ and
commutes with taking positive and negative parts:
\[
  \bigl(\iverson{\psi}\cdot F\bigr)_\pm
  =\iverson{\psi}\cdot F_\pm.
\]
Applying the original conditional rule separately to $F_+$ and
$F_-$, and grouping the terms belonging to each branch, therefore
gives
\[
  \pmhatapply{\cc_1}{\iverson{\guard}\cdot F}
  +\pmhatapply{\cc_2}{\iverson{\neg\guard}\cdot F},
\]
as required.

The subprograms $\cc_1$ and $\cc_2$ were arbitrary and may themselves
contain loops.
Thus all the displayed rules coincide with the signed extension on
$\FTV$.
\end{proof}

\section{Proof of Lemma~\ref{thm:continuation-properties}}
\label{app:continuation-properties}

\restateContinuationProperties*

\begin{proof}
Recall that
$\widehat T_L(F)=\pmhatapply{\cc}{\iverson{\guard}\cdot F}$,
where $L=\WHILEDO{\guard}{\cc}$ has a loop-free body $\cc$.

For~(1) and~(2), restriction to $\guard$ preserves $\FTV$, is
monotone in the coefficientwise order, and is linear.
Its composition with $\pmhat{\cc}$ is therefore monotone and
linear by \cref{thm:signed-transformer-properties}(1) and~(2).
For~(3), \cref{thm:signed-transformer-properties}(3) yields
\[
  \tvnorm{\widehat T_L(F)}
  =\tvnorm{\pmhatapply{\cc}{\iverson{\guard}\cdot F}}
  \le\tvnorm{\iverson{\guard}\cdot F}
  \le\tvnorm{F}.
\]

For~(4), assume that $L$ is UAST.
We first establish convergence on point-mass inputs and then extend
it to arbitrary signed inputs in $\FTV$.
For $\sigma\in\States$ and $n\in\Nats$, put
\[
  q_n(\sigma)
  =\tvnorm{\widehat T_L^{\,n}(\X^\sigma)}.
\]
By \cref{lem:signed-conservativity}, these iterates are nonnegative
and agree with those of the original guarded-body transformer
$G\mapsto\pmapply{\cc}{\iverson{\guard}\cdot G}$.
Induction on $n$ shows that $\widehat T_L^{\,n}(\X^\sigma)$ is the
subdistribution of states reached after $n$ completed loop
iterations, retaining only executions that complete at least $n$
iterations.
Indeed, the zeroth iterate is the initial point mass.
At each subsequent step, guard restriction removes the executions
that have already exited, and the loop-free body propagates the
remaining mass through one more iteration.
In particular, executions that exit immediately after their $n$th
iteration are still included in the $n$th iterate.
Let $\tau_\sigma\in\Nats\cup\{\infty\}$ be the number of loop
iterations before termination from $\sigma$, and write $\Pr_\sigma$
for the probability law of such executions.
Then
\[
  q_n(\sigma)=\Pr_\sigma(\tau_\sigma\ge n).
\]
UAST gives $\Pr_\sigma(\tau_\sigma<\infty)=1$ for every $\sigma$.
The events $\{\tau_\sigma\ge n\}$ decrease to
$\{\tau_\sigma=\infty\}$, so
\begin{equation}
\label{eq:continuation-pointwise-decay}
  0\le q_n(\sigma)\le1,
  \qquad
  \lim_{n\to\infty}q_n(\sigma)=0
  \quad(\sigma\in\States).
\end{equation}

Now fix $F\in\FTV$.
Linearity and the feasibility bound above give, for all $G,H\in\FTV$,
\[
  \tvnorm{\widehat T_L(G)-\widehat T_L(H)}
  =\tvnorm{\widehat T_L(G-H)}
  \le\tvnorm{G-H}.
\]
The same estimate holds for every iterate $\widehat T_L^{\,n}$;
in particular, these iterates are continuous in total
variation~\cite[Theorem~6.48]{axler2020measure}.
Choose increasing finite sets $S_m\subseteq\States$ whose union is
$\States$, and put
$F_m=\sum_{\sigma\in S_m}[\sigma]_F\cdot\X^\sigma$.
Absolute summability gives
\[
  \tvnorm{F-F_m}
  =\sum_{\sigma\notin S_m}\abs{[\sigma]_F}
  \longrightarrow0
  \qquad(m\to\infty).
\]
For each fixed $n$, continuity and linearity therefore yield
\[
  \widehat T_L^{\,n}(F)
  =\lim_{m\to\infty}
    \sum_{\sigma\in S_m}[\sigma]_F\cdot
      \widehat T_L^{\,n}(\X^\sigma)
  =\sum_{\sigma\in\States}[\sigma]_F\cdot
      \widehat T_L^{\,n}(\X^\sigma),
\]
where the limit is in total variation and the last sum converges
absolutely, since $q_n(\sigma)\le1$.
The triangle inequality now gives
\begin{align*}
  \tvnorm{\widehat T_L^{\,n}(F)}
  &\le\sum_{\sigma\in\States}
       \abs{[\sigma]_F}\cdot
       \tvnorm{\widehat T_L^{\,n}(\X^\sigma)}\\
  &=\sum_{\sigma\in\States}
       \abs{[\sigma]_F}\cdot q_n(\sigma).
\end{align*}
By \eqref{eq:continuation-pointwise-decay}, each summand tends to
zero and is bounded by $\abs{[\sigma]_F}$, whose sum is
$\tvnorm{F}<\infty$.
Dominated convergence on $\States$ with counting
measure~\cite[Theorem~3.31]{axler2020measure} consequently yields
\[
  \lim_{n\to\infty}
  \sum_{\sigma\in\States}\abs{[\sigma]_F}\cdot q_n(\sigma)=0.
\]
Hence $\lim_{n\to\infty}\tvnorm{\widehat T_L^{\,n}(F)}=0$, as
required.
\end{proof}

\section{Proof of Theorem~\ref{thm:rational-ftv}}
\label{app:rational-ftv}

We first isolate the fact about reduced rational functions used in
the second part of the proof.

\begin{lemma}[Denominator zeros and holomorphicity]
\label{lem:app-rational-denominator}
Let $P,Q\in\R[\X]$ be coprime, with $Q\ne0$, and let
$U\subseteq\mathbb C^k$ be open.
If a holomorphic function $G:U\to\mathbb C$ satisfies $QG=P$ on $U$,
then $Q$ has no zeros in $U$.
\end{lemma}
\begin{proof}
The polynomials $P$ and $Q$ remain coprime over $\mathbb C$.
Indeed, a common irreducible complex factor either can be rescaled
to have real coefficients or, together with its distinct conjugate
factor, yields a nonconstant real common factor.
For $k=1$, the claim follows immediately: a zero of $Q$ in $U$
would also be a zero of $P$.

Suppose now that $k\ge2$ and $Q(\vec{a})=0$ for some $\vec{a}\in U$.
After an invertible affine change of coordinates, we may assume that
$\vec{a}=\zvec$ and that $Q(\zvec,w)$ is not identically zero,
where the coordinates are written as
$(\vec{z}',w)\in\mathbb C^{k-1}\times\mathbb C$.
Such coordinates exist by choosing a line through $\vec{a}$ on
which $Q$ does not vanish identically.
By Gauss's lemma, $P$ and $Q$ are coprime in
$\mathbb C(\vec{z}')[w]$.
B\'ezout's identity over this field, followed by clearing denominators,
gives $A,B\in\mathbb C[\vec{z}',w]$ and a nonzero
$c\in\mathbb C[\vec{z}']$ such that
\begin{equation}
\label{eq:app-rational-bezout}
  AP+BQ=c(\vec{z}').
\end{equation}

Choose $\varepsilon>0$ so that
$\{\zvec\}\times\{w:|w|\le\varepsilon\}\subset U$ and
$Q(\zvec,w)\ne0$ on $|w|=\varepsilon$.
For all $\vec{z}'$ sufficiently close to $\zvec$, the corresponding
closed $w$-disc remains in $U$.
By continuity and Rouch\'e's theorem, $Q(\vec{z}',\cdot)$ has the
same positive number of zeros in $|w|<\varepsilon$, counted with
multiplicity, as $Q(\zvec,\cdot)$.
At any such zero, $QG=P$ forces $P$ to vanish as well,
so~\eqref{eq:app-rational-bezout} gives $c(\vec{z}')=0$.
Thus $c$ vanishes on a neighbourhood of $\zvec$, contradicting
$c\ne0$.
\end{proof}


\restateRationalFTV*


\begin{proof}
Write $F=\sum_{\sigma\in\N^k}f_\sigma\X^\sigma$ and
$|\sigma|=\sigma_1+\cdots+\sigma_k$.

\emph{(1)}
By Wiener's lemma for the analytic Wiener algebra on the
polydisc~\cite{sasane2014factorization}, zero-freeness of $D$ on
$\kpdisc$ implies that the Taylor coefficients of
$1/D$ are absolutely summable.
Multiplication by the polynomial $N$ preserves absolute summability,
so $F\in\FTV$.

\emph{(2)}
Suppose that $f_\sigma\ge0$ for all $\sigma$ and
$\sum_\sigma f_\sigma<\infty$.
Consider the univariate specialization
\[
  h(t)=F(t,\ldots,t)=\sum_{n\ge0}b_nt^n,
  \qquad
  b_n=\sum_{|\sigma|=n}f_\sigma.
\]
This is well defined formally because each total degree contains
only finitely many monomials.
Since $D(\zvec)\ne0$, the specialization
$h(t)=N(t,\ldots,t)/D(t,\ldots,t)$ is rational.
Its coefficients are nonnegative and satisfy
$\sum_{n\ge0}b_n=\tvnorm{F}<\infty$.
Hence its radius of convergence $R$ is at least $1$.

If $R=1$, Pringsheim's theorem would make $t=1$ a singularity of
$h$~\cite[Theorem~IV.6]{flajolet2009analytic}.
As $h$ is rational, this singularity would be a pole, contradicting
\[
  \lim_{t\uparrow1}h(t)=\sum_{n\ge0}b_n<\infty,
\]
where the equality follows from monotone convergence.
Thus $R>1$.
Choose $1<\rho<R$.
Grouping the nonnegative terms by total degree gives
\[
  \sum_{\sigma\in\N^k}f_\sigma\rho^{|\sigma|}
  =\sum_{n\ge0}b_n\rho^n<\infty.
\]
Consequently, the multivariate series converges absolutely and
uniformly on the closed polydisc of radius $\rho$, and its sum $G$
is holomorphic on
\[
  P_\rho=\{\vec{z}\in\mathbb C^k:
               |z_j|<\rho\text{ for }j=1,\ldots,k\}.
\]
Near the origin, $G$ agrees with $N/D$.
The identity theorem therefore gives $DG=N$ throughout the
connected domain $P_\rho$.
Since $N$ and $D$ are coprime,
\cref{lem:app-rational-denominator} implies that $D$ has no zeros
in $P_\rho$.
In particular, $D$ is zero-free on
$\kpdisc\subset P_\rho$.
\end{proof}

In a single indeterminate, the converse of \cref{thm:rational-ftv}(1)
holds even without nonnegativity.

\begin{proposition}[Univariate case]
\label{prop:univariate-ftv}
Let $F=\nicefrac{N}{D}\in\Reals[[X]]$ be a reduced rational closed form
in a single indeterminate~$X$.
Then $F\in\FTV$ if and only if $D$ is zero-free on $\disc$.
\end{proposition}
\begin{proof}
The ``if'' direction is \cref{thm:rational-ftv}(1).
Conversely, let $F=\sum_{n\ge0}f_nX^n\in\FTV$.
Then the power series $\tilde F(z)=\sum_{n\ge0}f_nz^n$ converges
absolutely and uniformly on $\disc$, so $\tilde F$ is continuous on
$\disc$, holomorphic in its interior, and bounded by $\tvnorm{F}$.
Since $\tilde F$ agrees with $N/D$ near~$0$, the identity theorem gives
$D\cdot\tilde F=N$ on the open unit disc, and
\cref{lem:app-rational-denominator} (with $k=1$) implies that $D$ has
no zeros there.
Suppose that $D(\zeta)=0$ for some $\zeta$ with $\abs{\zeta}=1$.
As shown in the proof of \cref{lem:app-rational-denominator}, $N$ and
$D$ remain coprime over $\mathbb C$; being univariate, they thus have
no common complex zero, so $N(\zeta)\neq0$.
Hence $\abs{\tilde F(r\zeta)}=\abs{N(r\zeta)/D(r\zeta)}\to\infty$ as
$r\to1^-$, contradicting $\abs{\tilde F}\le\tvnorm{F}$ on $\disc$.
Therefore, $D$ is zero-free on $\disc$.
\end{proof}

\begin{remark}[Several indeterminates]
The boundary argument above relies on coprime univariate polynomials
having no common zero.
This fails for $k\ge2$: coprime polynomials may vanish simultaneously
at a point on the boundary of $\kpdisc$, and
\citet{1084322} showed that such rational series can
nevertheless have absolutely summable coefficients.
Hence, for $k\ge2$, a signed series in $\FTV$ may fail the
zero-freeness test, whereas \cref{thm:rational-ftv}(2) rules this out
for nonnegative series.
\end{remark}

\section{Comparison to the Proof Rule of \citet{haase2026generating}}
\label{app:rule-comparison}

The proof rule of \citet[Theorem~6]{haase2026generating} is
formulated for occupation superinvariants.
Its premises, however, force such a superinvariant to be an
occupation invariant.
We first establish this fact and then show that our proof rule
subsumes theirs when certificates are restricted to rational
closed forms.
Throughout this section, let $L=\WHILEDO{\guard}{\cc}$ have a
loop-free body $\cc$, and let $g\in\GF$ be an initial measure.

\begin{theorem}[Superinvariants with exact exit mass]
\label{thm:superinvariant-exactness}
Let $I\in\GF$ satisfy $\charfunaked{g,L}(I)\preceq I$ and
$\abs{I}<\infty$.
Then
\[
  \charfunaked{g,L}(I)=I
  \quad\Longleftrightarrow\quad
  \abs{\iverson{\neg\guard}\cdot I}=\abs{g}.
\]
\end{theorem}
\begin{proof}
Since $g\preceq\charfunaked{g,L}(I)\preceq I$, all three measures
have finite mass.
The loop-free body $\cc$ preserves the total mass of nonnegative
inputs, as follows by structural induction from
\cref{tab:pgcl-pm}.
Consequently,
\[
  \abs{\charfunaked{g,L}(I)}
  =\abs{g}+\abs{\pmapply{\cc}{\iverson{\guard}\cdot I}}
  =\abs{g}+\abs{\iverson{\guard}\cdot I}.
\]
Let $R=I-\charfunaked{g,L}(I)$.
The superinvariant inequality ensures that $R$ is nonnegative.
Using the preceding identity and the decomposition of $I$ into
its guard and exit components, we obtain
\begin{align*}
  \abs{R}
  &=\abs{I}-\abs{\charfunaked{g,L}(I)}\\
  &=\abs{I}-\abs{g}-\abs{\iverson{\guard}\cdot I}\\
  &=\abs{\iverson{\neg\guard}\cdot I}-\abs{g}.
\end{align*}
All subtractions are between finite quantities.
Since $R$ is nonnegative, it is the zero FPS exactly when
$\abs{R}=0$, proving the equivalence.
\end{proof}

In particular, every superinvariant satisfying all premises of
\citet[Theorem~6]{haase2026generating} is a fixed point.
Conversely, if candidate synthesis already enforces
$\charfunaked{g,L}(I)=I$, then nonnegativity and finite mass suffice
to establish their exit-mass condition.
Thus no separate exit-mass check is needed in this case, as used
by the baseline in \cref{sec:experimental-setup}.

We now combine \cref{thm:superinvariant-exactness} with
\cref{thm:rational-ftv}(2) to compare the two proof rules.

\begin{theorem}[Subsumption for rational closed forms]
\label{thm:rational-rule-subsumption}
Let $I=\nicefrac{N}{D}\in\PosReals[[\X]]$ be in reduced rational
closed form and satisfy
\[
  \charfunaked{g,L}(I)\preceq I,
  \qquad
  \abs{I}<\infty,
  \qquad
  \abs{\iverson{\neg\guard}\cdot I}=\abs{g}.
\]
Then $I$ satisfies both conditions of
\cref{thm:rational-proof-rule}.
\end{theorem}
\begin{proof}
Nonnegativity and finite mass give
$\tvnorm{I}=\abs{I}<\infty$, so $I\in\FTV$.
Likewise, $g\in\FTV$ because $g\preceq I$.
By \cref{thm:rational-ftv}(2), the reduced denominator $D$ is
zero-free on $\kpdisc$, establishing Condition~(1).

Moreover, \cref{thm:superinvariant-exactness} gives
$\charfunaked{g,L}(I)=I$.
Since $\iverson{\guard}\cdot I\in\FTV\cap\GF$,
\cref{lem:signed-conservativity} yields
\begin{align*}
  \widehat\Phi_{g,L}(I)
  &=g+\pmhatapply{\cc}{\iverson{\guard}\cdot I}\\
  &=g+\pmapply{\cc}{\iverson{\guard}\cdot I}\\
  &=\charfunaked{g,L}(I)=I,
\end{align*}
which establishes Condition~(2).
\end{proof}

Consequently, every exact-posterior inference obtained from a
rational certificate by \citet[Theorem~6]{haase2026generating}
can also be obtained by our proof rule.
The inclusion is strict: for \examplename{}
(\cref{ex:coded-matching}), our rule recovers the exact posterior
from a signed rational fixed point, whereas no nonnegative
rational fixed point exists
(\cref{app:absence-nonnegative-fixed-points}).
By \cref{thm:superinvariant-exactness}, any rational superinvariant
satisfying all premises of their rule would have to be such a
fixed point.
Hence their rule admits no rational certificate for this loop
and input, while ours does.
Our proof rule therefore strictly subsumes
\citet[Theorem~6]{haase2026generating} on rational certificates.

\section{Absence of Nonnegative Rational Fixed Points in \cref{ex:coded-matching}}
\label{app:absence-nonnegative-fixed-points}

We first compute the occupation measure of \examplename{} and then
establish the absence of nonnegative rational fixed points claimed in
\cref{ex:coded-matching}.
Throughout this section, let $L$ be the loop in
\cref{fig:coded-matching}, with body $\cc$, guard
$\guard\equiv y>0\lor a=0$, and initial measure $g=2X/(3-X)$.

\begin{theorem}[Occupation measure of \examplename{}]
\label{thm:coded-matching-occupation}
The occupation measure of $L$ on $g$ is
\[
  \OM_{g,L}
  =\frac{2X}{3-X}
   +\frac{4AX}{3+3\sqrt{1-4XY/9}-2X},
\]
where the square root denotes the FPS with constant coefficient~$1$.
This measure belongs to $\FTV$ but is not rational.
\end{theorem}
\begin{proof}
\emph{One-step transformation.}
At counter values $(x,y)=(i,j)$, put $n=i+j$.
Exactly one or two nonzero samples give $0<a<9$, whereas $a=7$
requires exactly one nonzero sample from each population.
Thus the probabilities of jointly incrementing and jointly
decrementing the counters are, respectively,
\[
  p_{i,j}=\frac{n+\binom{n}{2}}{19\cdot2^n}
         =\frac{n(n+1)}{38\cdot2^n},
  \qquad
  q_{i,j}=\frac{18ij}{19\cdot2^n}.
\]
The remaining probability leaves both counters unchanged.
Since $q_{i,j}=0$ on either axis, decrementing never requires
truncation at zero.
Let $\mathcal S$ denote this transition on counter FPSs, omitting $A$,
and define
\begin{equation}
\label{eq:cm-differential-operator}
  \mathcal L
  =(9-2XY)\partial_X\partial_Y
   -X^2\partial_X^2-Y^2\partial_Y^2
   -2X\partial_X-2Y\partial_Y.
\end{equation}
Applying the transitions to each monomial gives
\begin{equation}
\label{eq:cm-counter-transform}
  \mathcal S(F)(X,Y)
  =F(X,Y)+\frac{1-XY}{38}(\mathcal L F)(X/2,Y/2).
\end{equation}
This identity is valid coefficientwise for every
$F\in\Reals[[X,Y]]$: each output coefficient receives contributions
from only finitely many counter states.
In particular, it requires no finite-mass assumption.

\emph{A nonnegative fixed point of finite mass.}
Let
\[
  H_*(X,Y)=\frac{4X}{3+3\sqrt{1-4XY/9}-2X},
  \qquad
  M=g+AH_*.
\]
To see that $H_*$ is nonnegative, put
$R(Z)=(1-\sqrt{1-4Z})/2$.
The identities $R(0)=0$ and $R=Z+R^2$ determine its coefficients
recursively and show that they are nonnegative.
Consequently, the formal geometric expansion
\[
  H_*(X,Y)
  =\frac{2X}{3}\sum_{k\ge0}
       \left(\frac{X}{3}+R(XY/9)\right)^k
\]
has nonnegative coefficients.
Moreover, the binomial series defining $R$ converges at $1/9$, and
$1/3+R(1/9)<1$.
Hence the preceding nonnegative expansion gives
\[
  \abs{M}
  =1+\frac{2/3}{1-1/3-R(1/9)}
  =\sqrt5<\infty.
\]
Thus $M\in\FTV\cap\GF$.
Direct differentiation and evaluation on the axes give
\begin{equation}
\label{eq:cm-algebraic-boundary}
  \mathcal L H_*=0,
  \qquad
  H_*(X,0)=g(X),
  \qquad
  H_*(0,Y)=0.
\end{equation}
Restricting $M$ to the guard and executing $a:=0$ yields
$g+H_*-H_*(X,0)=H_*$.
By \eqref{eq:cm-counter-transform}, the counter transition leaves
$H_*$ unchanged, and the final assignment $a:=1$ therefore gives
\[
  \charfunaked{g,L}(M)
  =g+A\mathcal S(H_*)
  =g+AH_*=M.
\]

\emph{Identifying the least fixed point.}
By leastness of the occupation measure
(\cref{sec:om-semantics}),
$\mathbf{0}\preceq\OM_{g,L}\preceq M$.
In particular, $\OM_{g,L}\in\FTV$.
By \cref{lem:signed-conservativity}, both $M$ and $\OM_{g,L}$ are
fixed points of $\widehat\Phi_{g,L}$.
Exit uniqueness (\cref{thm:ftv-uniqueness}(1)) therefore gives
\[
  \iverson{\neg\guard}\cdot\OM_{g,L}
  =\iverson{\neg\guard}\cdot M=Ag.
\]
Every execution of $\cc$ ends with $a=1$, so write
$\OM_{g,L}=g+AG$, where $\mathbf{0}\preceq G\preceq H_*$.
The exit equality gives $G(X,0)=g(X)$, and the bound by $H_*$
gives $G(0,Y)=0$.
The fixed-point equation and \eqref{eq:cm-counter-transform} now
yield $\mathcal L G=0$.
For any $F=\sum_{i,j\ge0}f_{i,j}X^iY^j$, the equation
$\mathcal L F=0$ is equivalent to
\[
  9(i+1)(j+1)f_{i+1,j+1}
  =(i+j)(i+j+1)f_{i,j}
  \qquad(i,j\in\Nats).
\]
Thus its coefficients are uniquely determined by the two axis
restrictions, by induction on $\min\{i,j\}$.
Since $G$ and $H_*$ have the same axis restrictions and both satisfy
this equation, $G=H_*$ and hence $\OM_{g,L}=M$.

Finally, if $M$ were rational, then $H_*$ would be rational, and
its displayed closed form would imply
\[
  \sqrt{1-4XY/9}
  =\frac{4X}{3H_*}+\frac{2X}{3}-1
  \in\Reals(X,Y).
\]
This is impossible: viewed as a rational function of $Y$ over
$\Reals(X)$, $1-4XY/9$ has a simple zero at $Y=9/(4X)$, whereas
every zero of a square has even multiplicity.
\end{proof}

Nonrationality of the occupation measure alone does not exclude
other nonnegative rational fixed points.
We next rule out this possibility for both characteristic functions.

\begin{theorem}[Absence of nonnegative rational fixed points]
\label{thm:coded-matching-no-nonnegative-rational-fp}
There is no nonnegative rational FPS $J$ satisfying
$\charfunaked{g,L}(J)=J$.
Consequently, $\widehat\Phi_{g,L}$ has no nonnegative rational fixed
point in $\FTV$.
\end{theorem}
\begin{proof}
Suppose, towards a contradiction, that such a rational $J$ exists.
Every execution of $\cc$ ends with $a=1$, whereas $g$ is supported
on states with $y=a=0$.
The fixed-point equation therefore forces
\[
  J(X,Y,A)=g(X)+AH(X,Y)
\]
for a nonnegative rational FPS $H$.
After restricting $J$ to the guard and executing $a:=0$, the
resulting counter FPS is
\[
  B(X,Y)=g(X)+H(X,Y)-H(X,0).
\]
Write $E(X)=H(X,0)-g(X)$, so that $H=B+E$.
Both $B$ and $E$ are rational.
Since the fixed-point equation gives $H=\mathcal S(B)$,
\eqref{eq:cm-counter-transform} yields
\[
  E(X)=\frac{1-XY}{38}(\mathcal L B)(X/2,Y/2).
\]
Replacing $(X,Y)$ by $(2X,2Y)$ gives
\begin{equation}
\label{eq:cm-rational-balance}
  \mathcal L B=\frac{38E(2X)}{1-4XY}.
\end{equation}
All these identities hold coefficientwise; no finite-mass
assumption on $J$ has been made.

\emph{Eliminating the exit discrepancy.}
View $B$ as a rational function of $Y$ over $\Reals(X)$, and put
$Q=1-4XY$.
Suppose that $B$ has a pole of order $m\ge1$ at $Y=1/(4X)$.
Write $B=Q^{-m}W$, where $W$ is regular and nonzero there, and put
$W_0(X)=W(X,1/(4X))$.
The second-order terms of $\mathcal L$ give
\[
  (9-2XY)(\partial_XQ)(\partial_YQ)
  -X^2(\partial_XQ)^2-Y^2(\partial_YQ)^2
  =16XY(9-4XY),
\]
whose value at $Y=1/(4X)$ is $32$.
Hence the coefficient of $Q^{-m-2}$ in $\mathcal L B$ is
$32m(m+1)W_0(X)\ne0$.
Thus $\mathcal L B$ has a pole of order $m+2\ge3$ there,
contradicting \eqref{eq:cm-rational-balance}, whose right-hand side
has at most a simple pole.
Consequently, $B$ is regular there.
Since $\mathcal L$ has polynomial coefficients, $\mathcal L B$ is
also regular there, so \eqref{eq:cm-rational-balance} forces $E=0$.
It follows that
\begin{equation}
\label{eq:cm-homogeneous-balance}
  B=H,
  \qquad
  \mathcal L H=0,
  \qquad
  H(X,0)=\frac{2X}{3-X}.
\end{equation}

\emph{Rationality forces a negative coefficient.}
Introduce indeterminates $U,V$ and define
\[
  \widetilde H(U,V)
  =H\!\left(\frac{3U}{1+UV},\frac{3V}{1+UV}\right).
\]
Both substituted expressions have zero constant term, so this is a
well-defined rational FPS.
By the chain rule and \eqref{eq:cm-homogeneous-balance},
\[
  \partial_U\partial_V\widetilde H(U,V)
  =\frac{1}{(1+UV)^2}
    (\mathcal L H)\!\left(
      \frac{3U}{1+UV},\frac{3V}{1+UV}\right)
  =0.
\]
Thus all coefficients involving positive powers of both $U$ and $V$
vanish.
Since $H(0,0)=0$, we obtain
\[
  \widetilde H(U,V)=f(U)+h(V),
  \qquad
  f(U)=\frac{2U}{1-U},
  \qquad
  h(V)=H(0,3V),
\]
where $h$ is rational and $h(0)=0$.
As a rational function, $\widetilde H$ is unchanged by
$(U,V)\mapsto(1/V,1/U)$, which leaves both arguments of $H$
unchanged.
Consequently,
\[
  f(U)+h(V)=f(1/V)+h(1/U),
\]
and hence
\[
  f(U)-h(1/U)=f(1/V)-h(V).
\]
The left-hand side depends only on $U$ and the right-hand side only
on $V$, so both are constant.
Since $f(1/V)=2/(V-1)$ and $h(0)=0$, this constant is $-2$.
Therefore,
\[
  h(V)=f(1/V)+2=-\frac{2V}{1-V},
  \qquad
  H(0,Y)=-\frac{2Y}{3-Y}.
\]
The coefficient of $YA$ in $J=g+AH$ is thus $-2/3$, contradicting
nonnegativity.
This proves the claim for $\charfunaked{g,L}$.

Finally, any nonnegative fixed point of $\widehat\Phi_{g,L}$ lies
in $\FTV\cap\GF$ and is also a fixed point of
$\charfunaked{g,L}$ by \cref{lem:signed-conservativity}.
The first claim therefore excludes nonnegative rational fixed
points of the signed extension as well.
\end{proof}

It follows that \citet[Theorem~6]{haase2026generating} admits no
rational certificate for this loop and input.
Indeed, by \cref{thm:superinvariant-exactness}, any nonnegative
rational superinvariant satisfying all premises of that rule would
have to be a fixed point of $\charfunaked{g,L}$, contrary to
\cref{thm:coded-matching-no-nonnegative-rational-fp}.
In contrast, the signed rational candidate from
\cref{ex:coded-matching} satisfies \cref{thm:rational-proof-rule}
and yields the exact posterior $2AX/(3-X)$.

\section{Correctness of \ReDiP\ Transformations in \cref{tab:redip-pmhat}}
\label{app:correctness-ReDiP-Transformations}

\begin{theorem}[Correctness of the \ReDiP\ transformations]
\label{thm:redip-transformations-correctness}
For every loop-free \ReDiP\ program $P$ and every $F\in\FTV$,
recursive application of the transformations in
\cref{tab:redip-pmhat}, interpreted as operations on FPSs, is
well defined and yields $\pmhatapply{P}{F}\in\FTV$.
\end{theorem}
\begin{proof}
We proceed by structural induction on $P$, using
\cref{thm:syntactic-consistency} in the form of
\cref{tab:pgcl-pmhat}.
Fix $F\in\FTV$.
For each indeterminate $X_i$, group the terms of $F$ as
\begin{equation}
\label{eq:redip-coefficient-slices}
  F=\sum_{m\ge0}X_i^m F_{i,m},
  \qquad
  \sum_{m\ge0}\tvnorm{F_{i,m}}=\tvnorm{F}<\infty,
\end{equation}
where each $F_{i,m}$ is independent of $X_i$ and is regarded as an
element of $\Reals[[\X]]$.
In particular, $F_{i,m}\in\FTV$.

\emph{Guard restrictions.}
Formal differentiation and extraction of the constant term in $X_i$
give
\[
  \bigl(\partial_{X_i}^{\,r}F\bigr)\subst{X_i}{0}
  =r!\,F_{i,r}
  \qquad(r\in\Nats).
\]
Consequently,
\begin{align*}
  \sum_{r=0}^{n-1}\frac{X_i^r}{r!}
    \bigl(\partial_{X_i}^{\,r}F\bigr)\subst{X_i}{0}
  &=\sum_{r=0}^{n-1}X_i^r F_{i,r}
    =\iverson{x_i<n}\cdot F,\\
  F-\iverson{x_i<n}\cdot F
  &=\iverson{x_i\ge n}\cdot F.
\end{align*}
The sum is empty when $n=0$.
Both restrictions belong to $\FTV$, since they retain subsets of the
coefficients of $F$.
The derivatives are taken in $\Reals[[\X]]$; they need not themselves
belong to $\FTV$.
Only their displayed coefficient extractions are used.

\emph{Constant assignment.}
By \eqref{eq:redip-coefficient-slices}, the sum
$\sum_{m\ge0}F_{i,m}$ converges absolutely in $\FTV$.
It defines the substitution $F\subst{X_i}{1}$, with each coefficient
obtained by summing over all input values of $x_i$.
The deterministic-assignment rule in \cref{tab:pgcl-pmhat} therefore
gives
\[
  \pmhatapply{\ASSIGN{x_i}{n}}{F}
  =\sum_{m\ge0}X_i^n F_{i,m}
  =F\subst{X_i}{1}\cdot X_i^n.
\]
Absolute convergence justifies the regrouping and ensures that the
result belongs to $\FTV$.

\emph{Decrement.}
Applying the same assignment rule to
$\ASSIGN{x_i}{\max\{x_i-1,0\}}$ gives
\begin{align*}
  \pmhatapply{x_i\mathord{-}\mathord{-}}{F}
  &=F_{i,0}+\sum_{m\ge1}X_i^{m-1}F_{i,m}\\
  &=(\iverson{x_i\ge1}\cdot F)\cdot X_i^{-1}
    +F\subst{X_i}{0}.
\end{align*}
Again, \eqref{eq:redip-coefficient-slices} guarantees absolute
convergence in $\FTV$.
The factor $X_i^{-1}$ denotes a downward shift of the terms with
positive $X_i$-degree and introduces no negative exponents.

\emph{I.i.d. increment.}
Interpret the sampling PGF as its FPS and put
\[
  K_i=\llbracket\mu\rrbracket\subst{T}{X_i}
     =\sum_{\ell\ge0}\mu(\ell)X_i^\ell.
\]
For $m\in\Nats$, write
$K_i^m=\sum_{\ell\ge0}b_{m,\ell}X_i^\ell$.
The coefficient $b_{m,\ell}$ is the probability that the sum of $m$
independent samples from $\mu$ equals $\ell$; in particular,
$b_{m,\ell}\ge0$ and $\sum_{\ell\ge0}b_{m,\ell}=1$.
For $m=0$, this uses $K_i^0=1$.
In input state $\pstate$, the statement adds such a sum with
$m=\pstate(x_j)$ to $x_i$.
Hence the probabilistic-assignment rule in \cref{tab:pgcl-pmhat}
gives
\begin{align*}
  \pmhatapply{x_i\mathrel{+{=}}\ttsymbol{iid}(\mu,x_j)}{F}
  &=\sum_{\pstate\in\States}\sum_{\ell\ge0}
       [\pstate]_F\,b_{\pstate(x_j),\ell}\,
       \X^{\pstate}X_i^\ell\\
  &=\sum_{\pstate\in\States}
       [\pstate]_F\,\X^{\pstate}K_i^{\pstate(x_j)}\\
  &=F\subst{X_j}{X_j\cdot K_i}.
\end{align*}
The substitution in the last line is well defined formally because
$X_jK_i$ has zero constant term.
Moreover,
\[
  \sum_{\pstate\in\States}\sum_{\ell\ge0}
    \abs{[\pstate]_F}\,b_{\pstate(x_j),\ell}
  =\sum_{\pstate\in\States}\abs{[\pstate]_F}
  =\tvnorm{F}<\infty.
\]
Since each output monomial has total variation~$1$, this proves
absolute convergence in $\FTV$ and justifies the regrouping above.
The calculation also covers $i=j$: the sample count is determined by
the input value $\pstate(x_j)$.

\emph{Sequential composition and conditional branching.}
For $P=\COMPOSE{P_1}{P_2}$, the induction hypothesis shows that the
transformations first yield $G=\pmhatapply{P_1}{F}\in\FTV$ and then
$\pmhatapply{P_2}{G}$.
The composition rule in \cref{tab:pgcl-pmhat} identifies the result
with $\pmhatapply{P}{F}$.
For $P=\ITE{x_i<n}{P_1}{P_2}$, the guard identities proved above
produce the inputs $\iverson{x_i<n}\cdot F$ and
$\iverson{x_i\ge n}\cdot F$, both in $\FTV$.
The induction hypothesis applies to both branches, and the
conditional rule in \cref{tab:pgcl-pmhat} gives exactly the sum shown
in \cref{tab:redip-pmhat}.
This completes the induction.
\end{proof}

The derived transformations used in \cref{sec:redip-fragment} are
valid on $\FTV$ as well.
The deterministic-assignment rule in \cref{tab:pgcl-pmhat} gives
\[
  \pmhatapply{\ASSIGN{x_i}{x_i+n}}{F}=X_i^n\cdot F,
\]
since the assignment shifts the $X_i$-exponent of each monomial by
$n$.
For arbitrary guards $\varphi$ and $\psi$, the coefficientwise
identity
\[
  \iverson{\varphi\lor\psi}\cdot F
  =\iverson{\varphi}\cdot F
   +\iverson{\psi}\cdot
      \bigl(F-\iverson{\varphi}\cdot F\bigr)
\]
follows by partitioning the satisfying states into those satisfying
$\varphi$ and those satisfying $\psi\land\neg\varphi$.
Negation is handled by
$\iverson{\neg\varphi}\cdot F=F-\iverson{\varphi}\cdot F$, and
conjunction by successive restrictions.
These guard operations retain the appropriate coefficients and preserve
$\FTV$.

\section{Proof of Theorem~\ref{thm:redip-closed-form}}
\label{app:redip-closed-form}

\restateReDiPClosedForm*

\begin{proof}
By \cref{thm:redip-transformations-correctness}, the transformations
in \cref{tab:redip-pmhat} are well defined on $\FTV$ and agree with
$\pmhatsymbol$.
It remains to show that they can be performed on rational closed
forms without expanding the input into an infinite series.
We proceed by structural induction on $P$, cancelling common
polynomial factors whenever needed.
Write the current input as $F=N/D$ in reduced form, with
$D(\zvec)\ne0$.

\emph{Constant assignment.}
Let $H=F\subst{X_i}{1}\in\FTV$ denote the marginal defined by
coefficient summation, and put
\[
  N_1=N\subst{X_i}{1},
  \qquad
  D_1=D\subst{X_i}{1}.
\]
Absolute summability allows the coefficient sums defining this
substitution to be regrouped.
In particular, substitution by $1$ commutes with multiplication by
any polynomial.
Applying it to the FPS identity $DF=N$ therefore gives
\begin{equation}
\label{eq:redip-rational-marginal}
  D_1H=N_1.
\end{equation}
If $D_1$ were the zero polynomial, this identity would also give
$N_1=0$.
Then $X_i-1$ would divide both $N$ and $D$, contradicting reducedness.
Thus $N_1/D_1$ is a well-defined rational function.
Cancel its common polynomial factors and write the result as
$\widetilde N/\widetilde D$.
Since the FPS ring has no zero divisors,
\eqref{eq:redip-rational-marginal} implies
$\widetilde D H=\widetilde N$.
The absolutely convergent series $H$ defines a holomorphic function
on the open unit polydisc.
By \cref{lem:app-rational-denominator}, its reduced denominator
$\widetilde D$ has no zeros there; in particular,
$\widetilde D(\zvec)\ne0$.
Hence $\widetilde N/\widetilde D$ is a rational closed form of the
FPS $H$.
Multiplying it by $X_i^n$ computes the required rational closed form
for $\pmhatapply{\ASSIGN{x_i}{n}}{F}$.

\emph{Guard restrictions.}
Formal differentiation of a rational closed form is computed by
the usual quotient rule.
For every $r\in\Nats$, the resulting denominator can be taken to be
$D^{r+1}$, so setting $X_i=0$ leaves its constant coefficient
nonzero.
Consequently, each expression
\[
  \frac{X_i^r}{r!}
  \bigl(\partial_{X_i}^{\,r}(N/D)\bigr)\subst{X_i}{0}
\]
is a computable rational closed form of the corresponding FPS.
Finite summation yields a rational closed form of
$\iverson{x_i<n}\cdot F$, and subtraction from $F$ yields one of
$\iverson{x_i\ge n}\cdot F$.
Both restrictions belong to $\FTV$.
This argument does not require the intermediate derivatives to
belong to $\FTV$.

\emph{Decrement.}
Put $N_0=N\subst{X_i}{0}$ and $D_0=D\subst{X_i}{0}$.
Since $D_0(\zvec)=D(\zvec)\ne0$, the fraction $N_0/D_0$ represents
$F\subst{X_i}{0}$.
Moreover,
\[
  F-F\subst{X_i}{0}
  =\frac{ND_0-N_0D}{DD_0}.
\]
The numerator vanishes at $X_i=0$ and is therefore divisible by
$X_i$.
Thus the downward shift in \cref{tab:redip-pmhat} is computed by
exact polynomial division of this numerator by $X_i$.
The resulting denominator $DD_0$ still has nonzero constant
coefficient.
Adding $N_0/D_0$ gives the required rational closed form for the
decrement, with no negative powers of $X_i$.

\emph{I.i.d. increment.}
The sampling PGF
$K_i=\llbracket\mu\rrbracket\subst{T}{X_i}$ is rational by the
\ReDiP\ syntax, and its denominator has nonzero constant
coefficient.
Since $X_jK_i$ has zero constant term, replacing $X_j$ by $X_jK_i$
defines a ring homomorphism on FPSs.
Applying this homomorphism to $DF=N$ gives
\[
  F\subst{X_j}{X_jK_i}
  =\frac{N\subst{X_j}{X_jK_i}}
         {D\subst{X_j}{X_jK_i}}.
\]
The numerator and denominator on the right are rational expressions
obtained by finitely many arithmetic operations.
The denominator has constant coefficient $D(\zvec)\ne0$.
Clearing the polynomial denominators contributed by $K_i$ therefore
yields a rational closed form with nonzero constant denominator
coefficient.
The FPS represented by it is exactly the result of the i.i.d.
increment in \cref{tab:redip-pmhat}.
The argument also applies when $i=j$.

\emph{Sequential composition and conditional branching.}
For $P=\COMPOSE{P_1}{P_2}$, the induction hypothesis computes a
rational closed form of $\pmhatapply{P_1}{F}\in\FTV$.
After reduction, the induction hypothesis applies again to $P_2$.
For $P=\ITE{x_i<n}{P_1}{P_2}$, the guard construction above computes
rational closed forms of both restricted inputs, which belong to
$\FTV$.
Apply the induction hypothesis to the two branches and add their
outputs.
A finite sum of rational closed forms is again a rational closed
form, and its represented FPS belongs to $\FTV$.
In both cases, correctness follows from
\cref{thm:redip-transformations-correctness}.
All constructions use only finitely many polynomial arithmetic
operations, differentiations, substitutions, and cancellations,
which completes the proof.
\end{proof}

\section{Harmlessness of the Validity Constraints}
\label{app:validity-constraints}

The validity constraints $\Gamma$ may exclude parameter valuations
that represent fixed-point candidates in unreduced form.
We show that they preserve the reduced representation of every
certificate admitted by \cref{thm:rational-proof-rule}.
Cancelling common factors cannot increase the degree in any
indeterminate, so any dense template containing an unreduced
representation also contains its normalized reduced representation.
Thus $\Gamma$ may exclude some representations of a certificate,
but never the certificate itself.

\begin{theorem}[Preservation of reduced certificates]
\label{thm:gamma-preserves-certificates}
Let $L_{\mathrm R}$ and $g$ be as in
\cref{sec:synthesis-certification}, and let $I=N/D$ be in reduced
rational closed form with $D(\zvec)=1$ and satisfy the premises of
\cref{thm:rational-proof-rule} for this loop and input.
For every template of the form introduced in
\cref{sec:synthesis-certification} whose degree bounds
satisfy
\[
  \deg_{X_i}N\le(d_N)_i,
  \qquad
  \deg_{X_i}D\le(d_D)_i
  \qquad(1\le i\le k),
\]
the coefficient valuation $\theta_0$ determined by
$N_\theta[\theta_0]=N$ and $D_\theta[\theta_0]=D$
satisfies $\Gamma(\theta_0)$.
\end{theorem}
\begin{proof}
By \cref{thm:rational-proof-rule}(1), $D$ is zero-free on $\kpdisc$.
We show that this property is preserved by the polynomial
numerator--denominator computations used in symbolic execution.
More precisely, for every current expression $U_\theta/V_\theta$
encountered when propagating $\iverson{\guard}\cdot I_\theta$
through the loop body, the specialized denominator
$V=V_\theta[\theta_0]$ is zero-free on $\kpdisc$.
In particular, we establish this property before the cancellation
following each constant assignment, where the conditions in
$\Gamma$ are recorded.

Initially, the property holds because $D_\theta[\theta_0]=D$.
Cancellation of common polynomial factors preserves it:
if $V_\theta=C_\theta\widetilde V_\theta$, then
$V=C_\theta[\theta_0]\widetilde V_\theta[\theta_0]$.
Since $V$ is zero-free on $\kpdisc$, both factors are zero-free there.
This argument does not require reduction to commute with parameter
instantiation.
We verify preservation for the transformations in
\cref{tab:redip-pmhat}.

\emph{Arithmetic, guard restrictions, and decrement.}
Addition and subtraction use products of denominators, multiplication
by a polynomial leaves the denominator unchanged, and differentiation
introduces only positive powers of the current denominator.
These operations preserve zero-freeness.
Substitution of $X_i=0$ also preserves it, since it restricts the
argument to a subset of $\kpdisc$.
Thus finite Taylor extraction and the arithmetic operations used for
Boolean guard restrictions preserve the property.
For a decrement, subtracting the $X_i^0$-slice makes the numerator
divisible by $X_i$ identically in the template parameters.
As in the proof of \cref{thm:redip-closed-form}, the downward shift
is performed by exact polynomial division of that numerator.
It therefore introduces no denominator factor $X_i$.
Adding back the $X_i^0$-slice again uses a product of zero-free
denominators.

\emph{I.i.d. increments.}
Write the fixed sampling PGF in reduced form as
$K(T)=P_\mu(T)/Q_\mu(T)$.
It is nonnegative and has total mass~$1$, so
\cref{thm:rational-ftv}(2) implies that $Q_\mu$ is zero-free on
$\disc$.
Moreover, for every $z\in\disc$,
\[
  \abs{K(z)}
  \le\sum_{n\ge0}\mu(n)\abs{z}^n
  \le1.
\]
Hence the substitution $X_j\mapsto X_jK(X_i)$ induces a map
$\tau:\kpdisc\to\kpdisc$, replacing the $j$th coordinate $z_j$
by $z_jK(z_i)$ and leaving the others unchanged.
This also holds when $i=j$.
After clearing the denominators introduced by $K$, a polynomial
denominator for the transformed expression is
\[
  \overline V_\theta
  =Q_\mu(X_i)^s\cdot
    V_\theta\subst{X_j}{X_jK(X_i)},
\]
where $s$ is large enough to clear the denominators of both the
transformed numerator and denominator.
For every $\vec z\in\kpdisc$, specialization gives
\[
  \overline V_\theta[\theta_0](\vec z)
  =Q_\mu(z_i)^s\,V(\tau(\vec z))\ne0.
\]
Thus clearing denominators, and any subsequent cancellation,
preserve the property.

\emph{Constant assignments and composition.}
For $\ASSIGN{x_i}{n}$, the denominator before cancellation is
$V_\theta\subst{X_i}{1}$.
Its specialization is zero-free on $\kpdisc$, because replacing a
coordinate by~$1$ maps $\kpdisc$ into itself.
Multiplication of the numerator by $X_i^n$ does not affect this
conclusion.
Sequential composition repeats these transformations, while
conditional branching combines the two transformed restrictions by
addition.
Consequently, the property holds throughout symbolic execution.

Now consider any recorded condition $q_j(\theta)\ne0$, generated
at an assignment to $x_i$ with current denominator $V_\theta$.
Let $\vec e_i\in\kpdisc$ have $i$th coordinate~$1$ and all other
coordinates~$0$.
By the established property,
\[
  q_j(\theta_0)
  =\bigl(V\subst{X_i}{1}\bigr)(\zvec)
  =V(\vec e_i)\ne0.
\]
Every conjunct of $\Gamma$ therefore holds at $\theta_0$.
\end{proof}

Together with \cref{thm:redip-transformations-correctness,thm:redip-closed-form},
the fixed-point identity for $I$ also gives $E(\theta_0)$.
Thus the reduced certificate remains available to the combined
constraints $E\land\Gamma$, not merely to the template alone.

\begin{example}[Cancellation after instantiation]
\label{ex:gamma-cancellation}
Consider $L_{\mathrm R}=\WHILEDO{x>0}{\ASSIGN{x}{0}}$ with input
$g=X$.
The loop visits state~$1$ and then state~$0$, so
$\OM_{g,L_{\mathrm R}}=1+X$.
For the univariate degree bounds $d_N=d_D=2$, the template is
\[
  I_\theta
  =\frac{a_0+a_1X+a_2X^2}{1+b_1X+b_2X^2},
  \qquad
  \theta=(a_0,a_1,a_2,b_1,b_2).
\]
Immediately before executing $\ASSIGN{x}{0}$, symbolic execution
gives
\[
  \iverson{x>0}\cdot I_\theta
  =\frac{(a_1-a_0b_1)X+(a_2-a_0b_2)X^2}
         {1+b_1X+b_2X^2}.
\]
The assignment substitutes $X=1$, so the only recorded condition is
\[
  \Gamma(\theta)\equiv 1+b_1+b_2\ne0.
\]
The valuation $\theta_{\mathrm u}=(1,0,-1,-1,0)$ represents the
occupation measure in unreduced form:
\[
  I_\theta[\theta_{\mathrm u}]
  =\frac{1-X^2}{1-X}=1+X,
  \qquad
  (\iverson{x>0}\cdot I_\theta)[\theta_{\mathrm u}]
  =\frac{X-X^2}{1-X}=X.
\]
After cancellation, the assignment is well defined and maps $X$
to~$1$.
Nevertheless, $\theta_{\mathrm u}$ violates $\Gamma$, since
$1+b_1+b_2=0$.
In contrast, $\theta_{\mathrm r}=(1,1,0,0,0)$ represents the same
certificate in reduced form, $(1+X)/1$, and satisfies $\Gamma$.
Thus the unreduced representation is excluded, but the certificate
remains available within the same template.
\end{example}

\section{An End-to-End Inference Example}
\label{app:end-to-end-inference}

The following example traces the complete inference procedure of
\cref{sec:synthesis-certification}.

\begin{example}[End-to-end inference]
\label{ex:end-to-end-inference}
We revisit the loop from \cref{ex:applying-proof-rule},
\[
  L \eeq
  \WHILEDO{x=0\lor y=0}{
    \PCHOICE{\ASSIGN{x}{1}}{\nicefrac{1}{2}}{\ASSIGN{y}{y+1}}
  }~,
\]
with input measure $g=X^0Y^0=1$, where $X$ and $Y$ correspond to
$x$ and $y$, respectively.

\emph{Template and symbolic execution.}
For the per-variable degree bounds $d_N=(1,2)$ and $d_D=(0,1)$,
we use the normalized rational template
\[
  I_\theta=\frac{N_\theta}{D_\theta}
  =\frac{a_{00}+a_{10}X+a_{01}Y+a_{11}XY+a_{02}Y^2+a_{12}XY^2}
         {1+b_{01}Y}.
\]
Here $\theta=(a_{00},a_{10},a_{01},a_{11},a_{02},a_{12},b_{01})$
collects seven unknown real coefficients, and $D_\theta(0,0)=1$.
Put $P_\theta(Y)=a_{00}+a_{01}Y+a_{02}Y^2$.
Restricting the template to the guard gives
\begin{align*}
  H_\theta
  &=\iverson{x=0\lor y=0}\cdot I_\theta\\
  &=I_\theta(0,Y)+I_\theta(X,0)-I_\theta(0,0)\\
  &=\frac{P_\theta(Y)}{D_\theta}+a_{10}X.
\end{align*}
The assignment $\ASSIGN{x}{1}$ maps $H_\theta$ to
$XH_\theta(1,Y)$, whereas $\ASSIGN{y}{y+1}$ maps it to
$YH_\theta(X,Y)$.
Thus symbolic execution of the guarded body and addition of the
input yield
\begin{align*}
  \widehat\Phi^{\mathrm{alg}}_{g,L}(I_\theta)
  &=1+\frac{X}{2}H_\theta(1,Y)+\frac{Y}{2}H_\theta(X,Y)\\
  &=\frac{2D_\theta+(X+Y)P_\theta(Y)
           +a_{10}X(1+Y)D_\theta}{2D_\theta}.
\end{align*}

\emph{Fixed-point and validity constraints.}
Equating this expression with $I_\theta$ and clearing the common
denominator gives the polynomial identity
\[
  2N_\theta-2D_\theta-(X+Y)P_\theta(Y)
  -a_{10}X(1+Y)D_\theta=0.
\]
Since $D_\theta(0,0)=1$, no valuation makes the cleared denominator
the zero polynomial.
Matching the coefficients of $1,X,Y,Y^2,Y^3,XY,XY^2$, respectively,
yields
\[
  E(\theta)\equiv
  \left\{
\begin{aligned}
  &2a_{00}-2=0,\\
  &a_{10}-a_{00}=0,\\
  &2a_{01}-a_{00}-2b_{01}=0,\\
  &2a_{02}-a_{01}=0,\\
  &a_{02}=0,\\
  &2a_{11}-a_{01}-a_{10}(1+b_{01})=0,\\
  &2a_{12}-a_{02}-a_{10}b_{01}=0.
\end{aligned}
  \right.
\]

The only constant assignment in the body is $\ASSIGN{x}{1}$.
Immediately after substituting $X=1$ and multiplying by $X$, its
branch result is
\[
  XH_\theta(1,Y)
  =\frac{X\bigl(P_\theta(Y)+a_{10}D_\theta\bigr)}{D_\theta}.
\]
Before cancellation, the denominator is $D_\theta=1+b_{01}Y$.
Its constant coefficient in the remaining variable $Y$ is always
$1$, so the recorded validity constraint is
\[
  \Gamma(\theta)\equiv
  \bigl(D_\theta\subst{X}{1}\bigr)(0,0)\ne0
  \quad\equiv\quad 1\ne0.
\]
Thus $\Gamma$ is identically true for this template; the increment
branch introduces no further validity condition.

The equations for $Y^3$ and $Y^2$ force $a_{02}=a_{01}=0$.
The constant and $X$ equations give $a_{00}=a_{10}=1$, and the
remaining equations then determine $b_{01},a_{11},a_{12}$ uniquely.
Consequently, $S(\theta)=E(\theta)\land\Gamma(\theta)$ has exactly
one real parameter valuation,
\[
  \theta_0=\left(1,1,0,\frac14,0,-\frac14,-\frac12\right).
\]
Instantiation and reduction yield
\[
  I
  =\frac{1+X+\tfrac14XY-\tfrac14XY^2}{1-\tfrac12Y}
  =\frac{XY-XY^2+4X+4}{4-2Y}.
\]

\emph{Certification and posterior extraction.}
The reduced denominator $D=4-2Y$ satisfies coefficient dominance,
since $4>2$.
It is therefore zero-free on $\disc$ in $Y$ and, being independent
of $X$, on $\disc^2$ in $(X,Y)$.
By \cref{thm:rational-ftv}(1), the checker certifies $I\in\FTV$.
On this space, the algebraic transformations agree with the signed
semantics by \cref{thm:redip-closed-form}, so the solved constraints
give $\widehat\Phi_{g,L}(I)=I$.
The unique candidate is accepted, so no blocking clause or further
synthesis iteration is needed.

The procedure returns $I$ together with its exit restriction,
\begin{align*}
  \iverson{x\ne0\land y\ne0}\cdot I
  &=I-I(0,Y)-I(X,0)+I(0,0)\\
  &=\frac{3XY-XY^2}{4-2Y}.
\end{align*}
By \cref{thm:rational-proof-rule}, this is the exact posterior
measure of $L$ on $g$, and $L$ is PAST on $g$.
No nonnegativity check is performed.
\qedT
\end{example}

\end{document}